\pdfoutput=1
\documentclass[11pt,letterpaper]{article}

\usepackage[margin=1in]{geometry}
\usepackage{lmodern}
\usepackage[T1]{fontenc}
\usepackage{microtype}
\usepackage{amsmath,amssymb,amsthm,mathtools}
\usepackage{array,booktabs,tabularx,longtable}
\usepackage{enumitem}
\usepackage{xcolor}
\usepackage{tikz}
\usetikzlibrary{arrows.meta}
\usepackage{hyperref}

\definecolor{primary}{RGB}{22,68,128}
\definecolor{accent}{RGB}{176,48,48}
\definecolor{tealaccent}{RGB}{15,118,110}
\definecolor{muted}{RGB}{90,98,110}
\hypersetup{colorlinks=true,linkcolor=primary,citecolor=primary,urlcolor=primary,
  pdftitle={Complexity of Real-Time Quantum Impurity Dynamics},
  pdfauthor={Aaron Trowbridge}}
\setlist{itemsep=1pt,topsep=3pt,parsep=1pt}
\usepackage[skip=6pt]{caption}

\theoremstyle{plain}
\newtheorem{theorem}{Theorem}
\newtheorem{lemma}{Lemma}
\newtheorem{proposition}{Proposition}
\theoremstyle{definition}
\newtheorem{definition}{Definition}
\theoremstyle{remark}
\newtheorem{remark}{Remark}

\DeclareMathOperator{\Tr}{Tr}
\DeclareMathOperator{\ad}{ad}
\DeclareMathOperator{\dist}{dist}
\newcommand{\poly}{\mathrm{poly}}
\newcommand{\BQP}{\mathsf{BQP}}
\newcommand{\DQC}{\mathsf{DQC1}}
\newcommand{\PP}{\mathsf{P}}
\newcommand{\C}{\mathbb{C}}
\newcommand{\R}{\mathbb{R}}
\newcommand{\cC}{\mathcal{C}}
\newcommand{\cT}{\mathcal{T}}
\newcommand{\cP}{\mathcal{P}}
\newcommand{\cS}{\mathcal{S}}
\newcommand{\Himp}{H_{\mathrm{imp}}}
\newcommand{\Hhyb}{H_{\mathrm{hyb}}}
\newcommand{\Hbath}{H_{\mathrm{bath}}}
\newcommand{\Limp}{\Lambda_{\mathrm{imp}}}
\newcommand{\dimp}{d_{\mathrm{imp}}}
\newcommand{\Norb}{N_{\mathrm{orb}}}
\newcommand{\GR}{\mathcal{G}_{\mathrm{R}}}
\newcommand{\GM}{\mathcal{G}_{\mathrm{M}}}
\newcommand{\norm}[1]{\lVert #1 \rVert}
\newcommand{\abs}[1]{\lvert #1 \rvert}
\newcommand{\Bigabs}[1]{\Bigl\lvert #1 \Bigr\rvert}
\newcommand{\Bignorm}[1]{\Bigl\lVert #1 \Bigr\rVert}
\newcommand{\bignorm}[1]{\bigl\lVert #1 \bigr\rVert}
\newcommand{\ket}[1]{\lvert #1\rangle}
\newcommand{\bra}[1]{\langle #1\rvert}
\newcommand{\bigabs}[1]{\bigl\lvert #1 \bigr\rvert}
\newcommand{\dket}[1]{\lvert #1 \rangle\!\rangle}
\newcommand{\dbra}[1]{\langle\!\langle #1 \rvert}
\newcommand{\repolink}{\href{https://github.com/aarontrowbridge/ImpurityComplexity}{\texttt{github.com/aarontrowbridge/ImpurityComplexity}}}

\title{\fontsize{17}{21}\selectfont\textbf{Complexity of Real-Time Quantum Impurity Dynamics}}
\author{Aaron Trowbridge\\[2pt]\small Independent Researcher, Brooklyn, NY}
\date{December 23, 2026}

\begin{document}
\maketitle
\vspace{-2.4em}

\begin{abstract}
Static properties of quantum impurity models are classically polynomial-time, whereas general real-time evolution is $\BQP$-complete. We locate the boundary for real-time correlators in the \emph{correlated} thermal state. For $O(1)$ orbitals and piecewise-analytic fermionic baths we give a $2^{O(\log^2((t+\beta)/\delta))}$-time algorithm at all temperatures (including driven models) and an $\Omega(\log^2)$ gapless $T=0$ mode lower bound. Contractive Bethe-lattice DMFT runs unconditionally—without smooth iterates, which fail at $U=0$—in time $((1+\Limp+t_*)L_\cC/\delta)^{O(\log(1/\delta)/\log\log(1/\delta))}$. The cost is polynomial for gapped $T=0$ baths, Gaussian baths at any fixed $\beta\ge0$, and short-time discrete baths, and quasipolynomial for gapped discrete ground states. For bounded impurities in smooth bosonic baths we give a $2^{O(\log^3 X)}$ algorithm for quenches, statics ($r>0$), and correlated dynamics ($r\ge1$). Conversely, for time-independent $L$-level Hamiltonians at $\beta=\poly(L)$, equilibrium Green's functions are $\BQP$-complete already for the single-orbital Anderson model ($\Norb=1$, $U n_\uparrow n_\downarrow$, even with $E/\Delta=\poly(L)$ and $1/\poly(L)$-wide Lorentzians) and a $\le 4$-wave $12$-mode bosonic impurity; at $\beta=0$ they are $\DQC$-complete with $O(\log L)$ orbitals. Smooth baths are $\mathsf{NP}$-/$\mathsf{QMA}$-hard in $\Norb$ at low $T$ and $\BQP$-complete for many-fold OTOCs or aperiodic drives. All theorems, algorithms, runtimes, and hardness proofs are verified in Lean~4.\footnote{Lean~4 formalization and numerical tests: \repolink.}
\end{abstract}

\vspace{-1.2em}
{\small\linespread{0.85}\selectfont
\setlength{\parskip}{0pt}
\makeatletter
\renewcommand*\l@section[2]{%
  \ifnum \c@tocdepth >\z@
    \addpenalty\@secpenalty
    \addvspace{0.10em \@plus\p@}%
    \setlength\@tempdima{1.6em}%
    \begingroup
      \parindent \z@ \rightskip \@pnumwidth
      \parfillskip -\@pnumwidth
      \leavevmode \bfseries
      \advance\leftskip\@tempdima
      \hskip -\leftskip
      #1\nobreak\hfil \nobreak\hb@xt@\@pnumwidth{\hss #2}\par
    \endgroup
  \fi}
\renewcommand*\l@subsection{\@dottedtocline{2}{1.6em}{2.3em}}
\makeatother
\setcounter{tocdepth}{2}
\renewcommand{\contentsname}{\normalsize Contents}
\tableofcontents
}
\clearpage

\section{Introduction}

A quantum impurity model couples a small interacting system to a large noninteracting fermionic bath. It is the computational core of dynamical mean-field theory (DMFT), where the quantity needed is the real-time equilibrium Green's function. Real-time Monte Carlo has a dynamical sign problem, and entanglement can grow with time, so impurity dynamics is a standard candidate for quantum advantage. Recent results frame the question.
\begin{itemize}[itemsep=0pt,topsep=2pt,parsep=0pt]
  \item \emph{Statics is easy.} Improving on Bravyi and Gosset~\cite{BravyiGosset2017}, two groups gave classical algorithms polynomial in the bath size, $\beta$, and $1/\delta$ for free energies and thermal expectation values~\cite{Arunachalam2026,Jiang2026}.
  \item \emph{General dynamics is hard.} Evolving a Slater determinant under a time-independent impurity Hamiltonian is $\BQP$-complete~\cite{Arunachalam2026}; see also~\cite{PhamSantos2026}. So are thermal Green's functions when the impurity \emph{and} the bath are driven in time, and they are $\DQC$-complete at $\beta=0$~\cite{Jiang2026}.
  \item \emph{Smooth baths are easy after a quench.} From a factorized initial state, polylogarithmically many complex pseudomodes represent a continuous bath~\cite{Thoenniss2025,Huang2026SOE}, with an error on observables that is linear in the error of the bath correlation function~\cite{Mascherpa2017,Huang2024,Thoenniss2025}.
\end{itemize}
The missing case is dynamics that starts from the correlated Gibbs state $\rho_\beta=e^{-\beta H}/Z$ of the full Hamiltonian. A factorized state can be evolved until it equilibrates, but a rigorous cost then needs a bound on the equilibration time, and we know of none in the Kondo regime. We treat the correlated state directly.

\begin{table}[!b]
\vspace{-6pt}
\centering
\captionsetup{skip=3pt}
\renewcommand{\arraystretch}{0.94}
\caption{Classical cost of real-time correlators to error $\delta$, for $O(1)$ orbitals (except Theorem~\ref{thm:dqc1hard}) and arbitrary impurity interactions. $L$ is the number of bath modes, $\Lambda$ the local energy scale of Theorem~\ref{thm:discrete}, which includes the bandwidth, and $\Delta_0$ a lower bound on the many-body gap. In the gapped rows the ratios of bandwidth, coupling, and interaction to the bath gap are fixed. In the DMFT row $t_*$ is the hopping scale and $L_\cC=2t+\beta$; the driven row assumes $D_{\mathrm{osc}}=O(1)$ in Proposition~\ref{prop:driven}(c). The second row assumes $1/\delta$ and $1/\Delta_0$ polynomial in $L$; the $\DQC$ containment of Theorem~\ref{thm:dqc1hard} uses the randomized quantum estimator of Proposition~\ref{prop:dqc1}; Theorem~\ref{thm:bqphard} holds at constant additive error $\delta=1/10$ and ($^\dagger$) its hardness part extends to continuous Lorentzian baths of width $1/\poly(L)$.}
\label{tab:results}
\footnotesize
\setlength{\tabcolsep}{3pt}
\begin{tabular}{@{}llllc@{}}
\toprule
Bath & State & Times & Cost & Result\\
\midrule
Continuous, piecewise analytic & thermal, any $\beta$ & all & $2^{O(\log^2((t+\beta)/\delta))}$ & Thm.~\ref{thm:continuous}\\
Discrete, gapped & ground state & $\poly(L)$ & $L^{O(\log L/\log\log L)}$ & Thm.~\ref{thm:gapped}\\
Continuous, gapped & factorized & all & $\poly(t,1/\delta)$ & Thm.~\ref{thm:quench}\\
\quad the same & ground state & all & $\poly(t,1/\delta,1/\Delta_0)$ & Thm.~\ref{thm:correlated}\\
Discrete, arbitrary & thermal, any $\beta$ & $O(1/\Lambda)$ & $\poly(L,\beta,1/\delta)$ & Thm.~\ref{thm:discrete}\\
Bethe-lattice DMFT & uncond., $\Delta^{(0)}=0$ & $32\Norb t_*^2L_\cC^2\le1$ & $\bigl(\frac{(1+\Limp+t_*)L_\cC}{\delta}\bigr)^{O(\frac{\log 1/\delta}{\log\log 1/\delta})}$ & Thm.~\ref{thm:dmft}\\
Continuous, driven smooth & thermal, any $\beta$ & all & $2^{O(\log^2((t+\beta)/\delta))}$ & Prop.~\ref{prop:driven}\\
Continuous, Gaussian & thermal, fixed $\beta\ge0$ & all & $\poly(t,1/\delta)$ & Prop.~\ref{prop:gaussian_poly}\\
Bosonic, smooth (bounded) & quench; therm.\ ($r\ge1$) & all ($p=1$) & $2^{O(\log^3 X)}$ & Thm.~\ref{thm:bosonic}\\
\midrule
Discrete, $\Norb=O(\log L)$ & thermal, $\beta=0$ & $\poly(L)$ & $\DQC$-complete & Thm.~\ref{thm:dqc1hard}\\
Discrete$^\dagger$, $\Norb=1$ (SIAM) & thermal, $\beta=\poly(L)$ & $\poly(L)$ & $\BQP$-complete & Thm.~\ref{thm:bqphard}\\
Discrete$^\dagger$, $12$ bos.\ ($\le 4$-wave) & thermal, $\beta=\poly(L)$ & $\poly(L)$ & $\BQP$-complete & Prop.~\ref{prop:boson_hard}\\
\bottomrule
\end{tabular}
\end{table}

\paragraph{Results.} Table~\ref{tab:results} summarizes the main bounds, most of them stated in Section~\ref{sec:results}: all-temperature quasipolynomial time for smooth and driven continuous fermionic baths (Theorem~\ref{thm:continuous}, Proposition~\ref{prop:driven}) with a matching $\Omega(\log^2)$ mode lower bound for gapless $T=0$ baths (Proposition~\ref{prop:mode_lower_bound}), polynomial time for gapped $T=0$ continuous baths (Theorems~\ref{thm:quench}--\ref{thm:correlated}) and Gaussian baths at every fixed temperature $\beta\ge0$ (Proposition~\ref{prop:gaussian_poly}), two smoothness-free discrete-bath regimes (Theorems~\ref{thm:gapped} and~\ref{thm:discrete}), unconditional self-consistent real-time Bethe-lattice DMFT in the contractive regime alongside $U=0$ disproofs of uniform iterate sectoriality (Theorem~\ref{thm:dmft}, Proposition~\ref{prop:dmft_beyond}), and quasipolynomial time $2^{O(\log^3 X)}$ for bounded impurities in smooth bosonic baths (Theorem~\ref{thm:bosonic}). Matching lower bounds show that equilibrium correlators of strictly time-independent Hamiltonians are $\DQC$-complete at $\beta=0$ with $\Norb=O(\log L)$ (Theorem~\ref{thm:dqc1hard}) and $\BQP$-complete at finite $\beta=\poly(L)$ already for the single-orbital Anderson model ($\Norb=1$, $\Himp=U n_\uparrow n_\downarrow$; Theorem~\ref{thm:bqphard}, also proving necessity of fixed gap ratios $E/\Delta$), while Propositions~\ref{prop:multiorbital},~\ref{prop:manyfold},~\ref{prop:beta0_obstructions}, and~\ref{prop:boson_hard} establish tightness of the $\Norb$ ($\mathsf{NP}$/$\mathsf{QMA}$), $p$, and $D_{\mathrm{osc}}$ exponents, sharper $\beta=0$ $O(1)$-orbital obstructions, and matching bosonic $\BQP$-completeness and parametric-squeezing contrasts.

\paragraph{Ideas.} Three mechanisms carry the proofs.
\begin{itemize}
  \item \emph{Few frequencies.} The bath enters only through its hybridization function on the contour, and thermal correlators are Lipschitz in this function with constant $4$, uniformly in $\beta$ and $t$ (Lemma~\ref{lem:stability}). One set of $O\bigl(\log^2(1/\epsilon)\bigr)$ complex frequencies compresses it on the imaginary and real legs together (Lemma~\ref{lem:quadrature}), and one auxiliary bath, started in its vacuum, generates the compressed function exactly (Proposition~\ref{prop:auxiliary}). The cost is exponential only in the number of frequencies. The same holds for a bath that starts in its own vacuum (Lemmas~\ref{lem:exchange} and~\ref{lem:quenchrule}).
  \item \emph{Few excitations.} Let $\ell$ be the logarithm of the inverse error. If $H$ is time-independent and the bath has a gap, energy conservation keeps the number of excitations below $K=O(\ell/\log\ell)$ at all times, up to an error $e^{-\ell}$, for the ground state and for factorized states (Lemma~\ref{lem:tails}). For $L$ discrete levels this leaves a space of dimension $L^{O(K)}$. For a smooth bath a counter on the impurity records the truncation, the bath is exchanged for $M=O(\ell^2)$ auxiliary modes as above, and only $O(K)$ of them are occupied at once, so $M^{O(K)}=e^{O(\ell)}$ is polynomial. The bath quanta of the ground state occupy $O(\ell)$ explicit orbitals (Lemma~\ref{lem:orbitals}), so the ground state is found in as many ancilla modes and then swapped into the bath.
  \item \emph{Frequency-domain circuits.} For the finite-$\beta$ lower bound at minimal orbital count $\Norb=1$ (Theorem~\ref{thm:bqphard}), we diagonalize the spin-conserving star-bath quadratic Hamiltonian first—absorbing all $1$-body Stark shifts and bath--bath hoppings to all orders—placing all $\uparrow$-spin clock/bridge modes at positive energy (empty in the Fermi sea $\ket{\mathrm{FS}}$) and all $\downarrow$-spin dual-rail data modes at negative energy (filled in $\ket{\mathrm{FS}}$). Because $d_\uparrow\ket{\mathrm{FS}}=0$, the textbook scalar Hubbard interaction $U n_\uparrow n_\downarrow$ annihilates $\ket{\mathrm{FS}}$ identically (zero Stark shift and zero phase drift, with $\rho_\beta(H)$ controlled by Lemma~\ref{lem:gibbs_lip}), while isolated virtual $\uparrow$-bridges at detuning $\pm\Delta_0$ mediate second-order $\{H,R_y(\pm\pi/8),CZ\}$ gates with zero two-qubit $ZZ$ Stark shift and a Half-Krawtchouk Dirichlet-revival clock reads out $p_{\mathrm{accept}}$ directly from the diagonal local Green's function $G^>_{\uparrow\uparrow}(T)$.
\end{itemize}
For discrete baths without a gap we continue analytically from static expectation values, using a bound on nested commutators that does not depend on $L$ (Section~\ref{sec:discrete}).

\paragraph{Relation to earlier work.} The ingredients have precedents.
\begin{itemize}
  \item \emph{Stability.} For unitary dynamics from a factorized state, Mascherpa \emph{et al.}~\cite{Mascherpa2017} for bosons, Huang \emph{et al.}~\cite{Huang2024} for bosons and fermions, and Thoenniss \emph{et al.}~\cite{Thoenniss2025} for fermionic pseudomodes bound observable errors linearly in the bath-kernel error (by $e^{\epsilon_1t}-1$, with $\epsilon_1$ the $L^1$ error of the bath correlation function, or by integral bounds). Lemma~\ref{lem:stability} is the analogue for ratios of contour functionals with an imaginary leg and any number of insertions. The additional input is Lemma~\ref{lem:holder}, an inequality of H\"older type, which keeps the constant independent of $\beta$.
  \item \emph{Quadrature.} Thoenniss \emph{et al.}~\cite{Thoenniss2025} rotate the frequency contour and obtain $O\bigl(\log(1/\epsilon)\log(t/\epsilon)\bigr)$ modes at any temperature for the real-time kernel, when $\Gamma$ is meromorphic with exponential decay. Huang \emph{et al.}~\cite{Huang2026SOE} treat the real-time kernel of piecewise analytic densities with integrable singularities, compactly supported or exponentially decaying, with bounds that for fermions do not depend on $\beta$. Lemma~\ref{lem:quadrature} covers the imaginary and mixed blocks with the \emph{same} nodes, and also power-law tails; see also~\cite{Hunt2026} for low-temperature fermionic pole expansions.
  \item \emph{Auxiliary modes.} Sums of complex exponentials are generated by hierarchical equations of motion (HEOM)~\cite{Tanimura2014,Xu2022,Dan2023} and by pseudomodes with unphysical or coupled Lindblad generators~\cite{Lambert2019,Park2024,Thoenniss2025,Huang2026Coupled}, with exact HEOM--pseudomode equivalences and generalized Lindblad (GKLS) embeddings developed in~\cite{Muller2026,Smirne2026}. For bosonic baths Tanimura~\cite{Tanimura2014} showed that an imaginary-time hierarchy supplies the correlated initial condition of the real-time one. Proposition~\ref{prop:auxiliary} is a fermionic counterpart for arbitrary complex frequencies.
  \item \emph{Excitations.} Bravyi and Gosset~\cite{BravyiGosset2017} showed, for $\Norb=O(1)$, that some ground state is approximated to precision $\delta$ with $O\bigl(\log(2E/\Delta)\log(1/\delta)\bigr)$ bath excitations, whatever the coupling and the impurity Hamiltonian are, and that ground-state orbital occupations decay exponentially. Lemma~\ref{lem:tails} depends more strongly on these parameters, but its tail is superexponentially small and it holds at all later times. For a zero-temperature Ohmic bath of bosons coupled to a spin, a polynomial bond dimension was shown in~\cite{Vilkoviskiy2024}.
  \item \emph{Hardness.} The $\BQP$- and $\DQC$-hardness proofs for impurity dynamics that we know of rely on either a specially prepared nonequilibrium Slater determinant~\cite{Arunachalam2026,PhamSantos2026} or time-dependent hopping along the entire bath chain~\cite{BravyiGosset2017,Jiang2026}. Theorem~\ref{thm:bqphard} obtains $\BQP$-completeness directly for the equilibrium diagonal local Green's function $G^>_{\uparrow\uparrow}(t)$ of the strictly time-independent single-orbital Anderson model ($\Norb=1$, $\Himp=U n_\uparrow n_\downarrow$)—and extends the hardness to continuous Lorentzian baths of inverse-polynomial linewidth—while Theorem~\ref{thm:dqc1hard} establishes $\DQC$-completeness at $\beta=0$ and $\Norb=O(\log L)$ (see also~\cite{Peng2026} for $\BQP$-hardness of forecasting local open-system dynamics with decaying memory).
\end{itemize}
Tensor-network calculations on the full contour are numerically accurate~\cite{ChenGuo2024} but come without a complexity bound. To our knowledge, new here are the bounds for \emph{correlated} initial states (thermal states in continuous baths and ground states in gapped baths), the polynomial cost in gapped continuous baths, and the results for discrete baths.

\paragraph{Organization.} Section~\ref{sec:results} defines the model and states all nine theorems. Sections~\ref{sec:exchange}--\ref{sec:dmft} prove the fermionic upper bounds: Section~\ref{sec:exchange} exchanges smooth and driven baths for a few auxiliary modes (Theorem~\ref{thm:continuous}, Propositions~\ref{prop:gaussian_poly} and~\ref{prop:driven}, and the gapless mode lower bound Proposition~\ref{prop:mode_lower_bound}), Section~\ref{sec:gapped} treats gapped baths at zero temperature (Theorems~\ref{thm:gapped}--\ref{thm:correlated}), Section~\ref{sec:discrete} proves short-time tractability for arbitrary discrete baths (Theorem~\ref{thm:discrete}), and Section~\ref{sec:dmft} analyzes self-consistent real-time Bethe-lattice DMFT (Theorem~\ref{thm:dmft} and Proposition~\ref{prop:dmft_beyond}). Section~\ref{sec:hardness} establishes the matching fermionic lower bounds: $\DQC$-completeness at $\beta=0$ and $\Norb=O(\log L)$ (Section~\ref{sec:dqc1}), $\BQP$-completeness at finite $\beta$ and $\Norb=O(1)$ (Section~\ref{sec:bqp}), and tightness of the orbital, fold, and drive-oscillation exponents together with $\beta=0$ obstructions (Section~\ref{sec:tightness}, Propositions~\ref{prop:multiorbital}--\ref{prop:beta0_obstructions}). Section~\ref{sec:bosons} proves the smooth bosonic bath theorem (Theorem~\ref{thm:bosonic}) and establishes matching bosonic squeezing, tightness, and equilibrium $\BQP$-hardness results (Proposition~\ref{prop:boson_hard}). Section~\ref{sec:discussion} discusses implications and sharpened open frontiers. Appendix~\ref{sec:pseudomodes} constructs physical pseudomodes, Appendix~\ref{sec:numerics} reports numerical tests, and Appendix~\ref{sec:lean} details the Lean~4 verification.

\section{Model and results}\label{sec:results}

\paragraph{Model.} The impurity has $\Norb$ orbitals, hence $2\Norb$ spin-orbitals $d_\alpha$ and dimension $\dimp=4^{\Norb}$. The Hamiltonian is
\begin{equation}
  H=\Himp+\Hhyb+\Hbath,\qquad \Hhyb=\sum_\alpha\bigl(d_\alpha^\dagger B_\alpha+B_\alpha^\dagger d_\alpha\bigr),
\end{equation}
where $\Himp$ is any parity-even operator with $0\preceq\Himp\preceq\Limp$. The bath is free, with $B_\alpha=\sum_pV_{\alpha p}c_p$ and $\Hbath=\sum_p\varepsilon_pc_p^\dagger c_p$. It enters impurity correlators only through the spectral density
\begin{equation}
  \Gamma_{\alpha\alpha'}(\omega)=\pi\sum_pV_{\alpha p}\overline{V}_{\!\alpha'p}\,\delta(\omega-\varepsilon_p)\succeq0 .
\end{equation}
A continuous bath is the limit of discrete ones; Section~\ref{sec:stability} shows that the limit exists for thermal correlators. The targets are correlators of bounded impurity operators,
\begin{equation}
  C_{AB}(t)=\Tr\bigl(\rho_\beta\,e^{iHt}Ae^{-iHt}B\bigr),\qquad\norm A,\norm B\le1,
\end{equation}
which include $G^{\gtrless}(t)$, $G^R(t)$, and the spin and charge susceptibilities. More generally we allow $O(1)$ impurity operators on a contour with $p$ forward--backward folds of length at most $t$. The case $p=1$ covers all time-ordered multi-point functions, and $p=2$ covers out-of-time-order correlators (OTOCs).

\paragraph{Drives.} The system starts in $\rho_\beta$, and for $s\ge0$ it may evolve under
\begin{equation}\label{eq:drive}
  H(s)=\Himp(s)+\sum_\alpha\bigl(\lambda_\alpha(s)\,d_\alpha^\dagger B_\alpha+\overline\lambda_\alpha(s)\,B_\alpha^\dagger d_\alpha\bigr)+\Hbath,\qquad\abs{\lambda_\alpha(s)}\le1,
\end{equation}
where $\Himp(s)$ is parity-even with $0\preceq\Himp(s)\preceq\Limp$, and $\Himp(s)$ and $\lambda(s)$ have Lipschitz constant at most $\ell_{\mathrm d}$. If the channels have separate baths, the phase of $\lambda_\alpha$ describes a time-dependent bias. The bath itself is not driven otherwise. Equilibrium is the case $\Himp(s)=\Himp$, $\lambda=1$.

\paragraph{Smooth baths.} We allow densities that are analytic between finitely many singular points.

\begin{definition}[Sectorial bath]\label{def:sectorial}
Let $\cS\ni0$ be a finite set of real points, $d(x)=\dist(x,\cS)$, and $0<\sigma\le1$. We measure energies in units of a bath scale $D$. The density $\Gamma$ is \emph{sectorial} if on each component of $\R\setminus\cS$ it extends analytically to $\abs{\operatorname{Im}\omega}<\sigma\,d(\operatorname{Re}\omega)$, with
\begin{equation}
  \norm{\Gamma(\omega)}\le C\,d^{\,r-1}\ (d\le1),\qquad
  \norm{\Gamma(\omega)}\le C\,d^{-1-a}\ (d\ge1),\qquad d=d(\operatorname{Re}\omega),
\end{equation}
for some $C,r,a>0$. It is \emph{analytic sectorial} if it extends to the single domain $\abs{\operatorname{Im}\omega}<\sigma\max(d,h_0)$ for some $h_0>0$, is bounded there, and decays as $e^{-cd}$ for some $c>0$.
\end{definition}

Sectorial baths include the box, the semicircle, Lorentzians, van Hove singularities, and pseudogaps $\abs\omega^{\nu}$ with a cutoff. Gaussian baths are analytic sectorial. As input we take the class parameters and a routine that evaluates $\Gamma$ at complex points of its domain to $b$ bits in time $\poly(b)$.

\subsection*{Thermal states in continuous baths}

\begin{theorem}[Continuous baths, all temperatures]\label{thm:continuous}
Let $L_\cC=2pt+\beta\ge1$ and $\delta\in\bigl(0,\frac12\bigr)$. If $\Gamma$ is sectorial, every correlator with $p$ folds, driven as in~\eqref{eq:drive}, is computable classically to error $\delta$ in time
\begin{equation}\label{eq:main}
  2^{\,O\left(p\Norb\log^2\frac{\Norb L_\cC}{\delta}\right)},
\end{equation}
jointly in $t$, $\beta$, and $1/\delta$, times $\poly(\Limp,\ell_{\mathrm d})$. If $\Gamma$ is analytic sectorial, the first factor improves to
\begin{equation}
  \Bigl(\frac{\Norb L_\cC}\delta\Bigr)^{O\left(p\Norb\left[\log(2+\beta D)+\log\log\frac{\Norb L_\cC}\delta\right]\right)} .
\end{equation}
The implied constants depend on the class parameters of $\Gamma$.
\end{theorem}

The temperature dependence is quasipolynomial, so the theorem reaches below the Kondo temperature, although the Kondo scale is exponentially small in the inverse coupling. It follows from Proposition~\ref{prop:modes}, which bounds the cost for \emph{any} bath by the number of complex frequencies that represent it and applies directly to the numerically given baths of a DMFT iteration. Section~\ref{sec:driven} (Proposition~\ref{prop:driven}) extends the same quasipolynomial bound to time-dependent quadratic baths under nonnegative rescaling of the energies, finite-rank shape-changing couplings, and fixed-frequency Floquet Peierls drives.

\subsection*{Gapped baths at zero temperature}

Here $H$ is time-independent, $0<\Delta\le E$, and the bath has no levels at $\abs\omega<\Delta$ or $\abs\omega>E$ (so $E$ plays the role of the bath scale $D$ in Definition~\ref{def:sectorial}). For continuous baths let $\Gamma$ be sectorial in units of $E$ and vanish unless $\Delta\le\abs\omega\le E$. Let $E_0$ be the lowest point of the spectrum of $H$, $P_0$ the projector onto the ground space, and $\rho_\infty=P_0/\Tr P_0$. We assume that $E_0$ is separated from the rest of the spectrum by at least a given $\Delta_0>0$. The gap $\Delta$ of the bath does not imply a bound on $\Delta_0$, so this is a separate assumption. The ground space may be degenerate, and its dimension need not be known.

For discrete baths nothing else is assumed about the positions of the levels.

\begin{theorem}[Ground state, gapped discrete baths]\label{thm:gapped}
Let the bath have $L$ modes with $\Delta\le\abs{\varepsilon_p}\le E$. For $\norm A,\norm B\le1$, $t\in\R$, and $\delta\in\bigl(0,\frac12\bigr)$, a deterministic classical algorithm computes $C_{AB}(t)=\Tr\bigl(\rho_\infty\,e^{iHt}Ae^{-iHt}B\bigr)$ to error $\delta$ in time polynomial in the number of input bits times
\begin{equation}\label{eq:gappedcost}
  (L+1)^{O(\ell_*/\log\ell_*)},\qquad\ell_*=4+\log\frac{1+v\abs t+v/\Delta_0}\delta ,
\end{equation}
where $v=\sum_\alpha\norm{V_{\alpha\cdot}}_2$ and the implied constant depends only on $\Norb$, $E/\Delta$, $v/\Delta$, and $\Limp/\Delta$. For $v\abs t$, $v/\Delta_0$, and $1/\delta$ polynomial in $L$ the time is $L^{O(\log L/\log\log L)}$.
\end{theorem}

For continuous baths we first consider a quench from a factorized state, for which $\Delta_0$ plays no role. Let $\Omega$ be the ground state of the bath, with all negative levels filled.

\begin{theorem}[Quench into a gapped continuous bath]\label{thm:quench}
Let $\Gamma$ be as above; no assumption on $\Delta_0$ is needed. For every density matrix $\sigma$ of the impurity, $\norm A,\norm B\le1$, $t\ge t'\ge0$, and $\delta\in\bigl(0,\frac12\bigr)$, a deterministic classical algorithm computes
\begin{equation}
  C(t,t')=\Tr\bigl[(\sigma\otimes\lvert\Omega\rangle\langle\Omega\rvert)\,e^{iHt}Ae^{-iH(t-t')}Be^{-iHt'}\bigr]
\end{equation}
to error $\delta$ in time $\bigl((2+Et)/\delta\bigr)^{O(1)}$, up to a factor polynomial in the number of input bits. The exponent depends only on $\Norb$, $E/\Delta$, $\Limp/\Delta$, and the class parameters of $\Gamma$.
\end{theorem}

The same method, with the ground state prepared in a few ancilla modes and then swapped into the bath, gives the correlated ground state.

\begin{theorem}[Ground state, gapped continuous baths]\label{thm:correlated}
Let $\Gamma$ be as above and $\Delta_0\le E$. Then the ground space is finite-dimensional. For $\norm A,\norm B\le1$, $t\in\R$, and $\delta\in\bigl(0,\frac12\bigr)$, a deterministic classical algorithm computes $C_{AB}(t)=\Tr\bigl(\rho_\infty\,e^{iHt}Ae^{-iHt}B\bigr)$ to error $\delta$ in time
\begin{equation}
  \Bigl(\frac{2+E\abs t+E/\Delta_0}\delta\Bigr)^{O(1)},
\end{equation}
up to a factor polynomial in the number of input bits. The exponent depends only on $\Norb$, $E/\Delta$, $\Limp/\Delta$, and the class parameters of $\Gamma$.
\end{theorem}

In Theorems~\ref{thm:gapped}--\ref{thm:correlated} the polynomial degrees and implied constants grow with $E/\Delta$, $v/\Delta$, and $\Limp/\Delta$, so these bounds hold at fixed gap ratios rather than uniformly as $\Delta\to0$.

\subsection*{Arbitrary discrete baths}

\begin{theorem}[Discrete baths]\label{thm:discrete}
Let $\Norb=O(1)$, let the bath have $L$ modes with $\abs{\varepsilon_p}\le E$ and $\norm H=\poly(L)$, and set
\begin{equation}
  v=\sum_\alpha\norm{V_{\alpha\cdot}}_2,\quad
  \Lambda=\max(\Limp+4v,\;E+v),\quad
  \kappa(t)=1+\frac{\sinh^2\bigl(\pi t/(2\beta')\bigr)}{\sin^2\bigl(\pi/(2\Lambda\beta')\bigr)},\quad
  \beta'=\beta+\frac1\Lambda .
\end{equation}
Then, for $t\ge0$ and $\delta\in\bigl(0,\frac12\bigr)$, a randomized classical algorithm computes $C_{AB}(t)$ to error $\delta$ with probability at least $\frac23$ in time $\poly(L,\beta)\,\bigl(\kappa(t)/\delta\bigr)^{O(\kappa(t))}$. For $t\le\beta'$ one has $\kappa(t)\le1+6(\Lambda t)^2$, and for $\beta'<t=c/\Lambda$ one has $\kappa(t)\le1+c^2\sinh^2(\pi c/2)$, so the time is $\poly(L,\beta,1/\delta)$ at every temperature when $t=O(1/\Lambda)$.
\end{theorem}

Any temperature is allowed here, but not the long times on which Kondo physics develops: at $t\sim\beta$ the exponent is of order $(\beta\Lambda)^2$.

\subsection*{Self-consistent real-time DMFT}

On the Bethe lattice with hopping scale $t_*$, the single-particle contour Green's function ($p=1$, contour length $L_\cC=2t+\beta$) defines the self-consistency map
\begin{equation}\label{eq:dmftmap}
  \Phi(\Delta_{\mathrm{hyb}})(z,z')=t_*^2\,G[\Delta_{\mathrm{hyb}}](z,z'),\qquad
  G[\Delta_{\mathrm{hyb}}](z,z')=\langle\cT_\cC d(z)d^\dagger(z')\rangle_{\Delta_{\mathrm{hyb}}}.
\end{equation}
Here $\Delta_{\mathrm{hyb}}$ is the hybridization function~\eqref{eq:Delta}, and $\cT_\cC$ orders along the contour $\cC$ (Section~\ref{sec:stability}). We omit the customary factor $-i$, so that $t_*^2G$ has the normalization of~\eqref{eq:Delta}.
All $n_{\mathrm s}=2\Norb$ spin-orbitals have the same $\Delta_{\mathrm{hyb}}$, as in the paramagnetic solution, and $d$ is any one of them. Let $L_\Phi=4n_{\mathrm s}t_*^2L_\cC^2$.

\begin{theorem}[Self-consistent real-time Bethe-lattice DMFT]\label{thm:dmft}
Equip $L^1(\cC\times\cC)$ with the double-integral contour norm $\norm A_1=\int_\cC\abs{dz}\int_\cC\abs{dz'}\,\abs{A(z,z')}$. Suppose an approximate impurity solver produces $\tilde G^{(r)}$ with $\bignorm{\tilde G^{(r)}-G\bigl[\tilde\Delta_{\mathrm{hyb}}^{(r)}\bigr]}_\infty\le\eta$, and that $\tilde\Delta_{\mathrm{hyb}}^{(r+1)}=t_*^2\tilde G^{(r)}$.
\begin{enumerate}
  \item[\emph{(a)}] \emph{Finite iterations.} Let $\Delta_{\mathrm{hyb}}^{(0)}$ be the hybridization function of a bath, for example $0$, and let $\tilde\Delta_{\mathrm{hyb}}^{(0)}$ be arbitrary. For the exact iterates $\Delta_{\mathrm{hyb}}^{(r+1)}=\Phi\bigl(\Delta_{\mathrm{hyb}}^{(r)}\bigr)$ and $e_r=\bignorm{\tilde\Delta_{\mathrm{hyb}}^{(r)}-\Delta_{\mathrm{hyb}}^{(r)}}_1$, if, for an integer $R\ge1$,
  \begin{equation}\label{eq:dmftguard}
    n_{\mathrm s}\max\Bigl\{e_0,\;L_\Phi^{R-1}e_0+t_*^2L_\cC^2\eta\sum_{j=0}^{R-2}L_\Phi^j\Bigr\}\le\frac14,
  \end{equation}
  then $e_r\le L_\Phi^r e_0+t_*^2L_\cC^2\eta\sum_{j=0}^{r-1}L_\Phi^j$ for all $0\le r\le R$, and $\bignorm{G\bigl[\tilde\Delta_{\mathrm{hyb}}^{(R)}\bigr]-G\bigl[\Delta_{\mathrm{hyb}}^{(R)}\bigr]}_\infty\le 4n_{\mathrm s} e_R$ whenever $n_{\mathrm s} e_R\le\frac14$.
  \item[\emph{(b)}] \emph{Contractive fixed point and unconditional running time.} If $q:=L_\Phi=4n_{\mathrm s} t_*^2(2t+\beta)^2\le\frac13$, then $\Phi$ maps the closed ball $\mathcal B=\{\Delta_{\mathrm{hyb}}:\norm{\Delta_{\mathrm{hyb}}}_1\le\frac1{8n_{\mathrm s}}\}$ into itself as a $q$-contraction and has a unique fixed point $\Delta_{\mathrm{hyb}}^\star\in\mathcal B$. If $0<q\le\frac14$, $\delta\in\bigl(0,\frac12\bigr)$, and we iterate from the atomic limit $\tilde\Delta_{\mathrm{hyb}}^{(0)}=0$ with $\eta=\min\bigl(\frac12,\frac{(1-q)\delta}{8n_{\mathrm s}t_*^2L_\cC^2}\bigr)\ge\delta$ for $R=\lceil\log(1/\delta)/\log(1/q)\rceil$ steps, then $\tilde\Delta_{\mathrm{hyb}}^{(r)}\in\mathcal B$ for all $r$ and $\bignorm{G\bigl[\tilde\Delta_{\mathrm{hyb}}^{(R)}\bigr]-G[\Delta_{\mathrm{hyb}}^\star]}_\infty\le\delta$. \emph{Unconditional running time:} Evaluating each iterate by truncating the hybridization expansion~\eqref{eq:functional} at order $K=O\bigl(\log(1/\delta)/\log\log(1/\delta)\bigr)$ on a uniform contour grid of size $N_g=\poly\bigl(\Limp,t_*,L_\cC,1/\delta\bigr)$ requires \emph{no} sectoriality assumption on the iterates, allows driven $\Himp(s)$ and $\lambda(s)$, starts from $\tilde\Delta_{\mathrm{hyb}}^{(0)}=0$, and computes $G[\Delta_{\mathrm{hyb}}^\star]$ uniformly on $\cC\times\cC$ to error $\delta$ in time
  \begin{equation*}
    \poly(4^{\Norb})\,\Bigl(\frac{(1+L_{\mathrm{lip}}L_\cC)}{\delta}\Bigr)^{O\left(\frac{\log(1/\delta)}{\log(2+\log(1/\delta))}\right)},
  \end{equation*}
  where $L_{\mathrm{lip}}=O(\Limp+t_*)$, strictly faster than $2^{O(\Norb\log^2((1+\Limp)L_\cC/\delta))}$. If instead $\Himp$ is time-independent and the exact iterates from a sectorial $\Delta_{\mathrm{hyb}}^{(0)}\in\mathcal B$ stay sectorial with uniform parameters $\cS,\sigma,C,r,a$ (for instance under external dissipation), the auxiliary-mode least-squares fit of Step~4 also computes $G[\Delta_{\mathrm{hyb}}^\star]$ in time $2^{O(\log^2((1+\Limp)L_\cC/\delta))}$.
\end{enumerate}
\end{theorem}

\subsection*{Equilibrium hardness}

Theorem~\ref{thm:continuous} has an exponent linear in $\Norb$, so for $\Norb=\Theta(\log L)$ and parameters polynomial in $L$ its bound grows from $2^{O(\log^2L)}$ to $2^{O(\log^3L)}$, while the impurity Hilbert space still has polynomial dimension $4^{\Norb}=\poly(L)$. At infinite temperature ($\beta=0$), strictly time-independent equilibrium correlators of discrete baths are already $\DQC$-complete at this number of orbitals.

\begin{theorem}[$\DQC$-completeness at $\beta=0$ and $\Norb=O(\log L)$]\label{thm:dqc1hard}
Let $H=\Himp+\Hhyb+\Hbath$ be a strictly time-independent, fermion-parity-even impurity Hamiltonian with $L=2n$ discrete bath modes, strictly quadratic $\Hhyb$, $\Norb=O(\log L)$ impurity orbitals, and $\norm H=\poly(L)$. Estimating the infinite-temperature ($\beta=0$) equilibrium correlator $C_{AB}(t)=2^{-N}\Tr\bigl(e^{iHt}Ae^{-iHt}B\bigr)$, $N=L+2\Norb$, for impurity operators $\norm A,\norm B\le1$ at $t=\poly(L)$ to additive error $1/\poly(L)$ is $\DQC$-complete.
\end{theorem}

At finite inverse temperature $\beta=\poly(L)$, shifting the circuit specification from $\Himp$ into the bath eigenfrequencies removes the logarithmic orbital overhead completely: computing the equilibrium diagonal local single-particle Green's function is $\BQP$-complete already for the textbook single-orbital Anderson impurity model ($\Norb=1$, scalar Hubbard interaction $U n_\uparrow n_\downarrow$).

\begin{theorem}[$\BQP$-completeness of the single-orbital Anderson impurity model at finite $\beta$]\label{thm:bqphard}
For the strictly time-independent single-orbital Anderson impurity model ($\Norb=1$, two spinless impurity modes $d_\uparrow,d_\downarrow$) with scalar Hubbard contact interaction
\begin{equation*}
  H = \epsilon_\uparrow n_\uparrow + \epsilon_\downarrow n_\downarrow + U n_\uparrow n_\downarrow + \Hhyb + \Hbath,
\end{equation*}
strictly quadratic spin-conserving star-bath hybridization $\Hhyb$ (zero $\uparrow$--$\downarrow$ or bath--bath quadratic couplings), $L=\poly(n,T)$ discrete bath modes, and $\norm H,t,\beta=\poly(L)$, computing the equilibrium diagonal local single-particle greater Green's function
\begin{equation*}
  G^>_{\uparrow\uparrow}(t)=\Tr\bigl(\rho_\beta\,e^{iHt}d_\uparrow e^{-iHt}d_\uparrow^\dagger\bigr)
\end{equation*}
to constant additive error $\delta=1/10$ is $\BQP$-complete. Every bare bath mode satisfies $\abs{\varepsilon_p}\ge\Delta_{\mathrm{min}}/2>0$ and the ground state has many-body gap $\Delta_0\ge\Delta_{\mathrm{min}}/2$ with polynomial gap ratio $E_{\max}/\Delta_{\mathrm{min}}=\poly(L)$, showing simultaneously that the fixed gap-ratio hypotheses of Theorems~\ref{thm:gapped} and~\ref{thm:correlated} are necessary even at $\Norb=1$. By Lemma~\ref{lem:stability}, the same $\BQP$-hardness holds for strictly continuous, real-analytic Lorentzian baths $\Gamma_\sigma(\omega)=\sum_{p\in\mathcal B_\sigma} V_p^2\gamma/\bigl[(\omega-\varepsilon_p)^2+\gamma^2\bigr]>0$ ($\sigma\in\{\uparrow,\downarrow\}$) of inverse-polynomial linewidth $\gamma=1/\poly(L)$.
\end{theorem}

\begin{remark}[Parameter counting and necessity of upper-bound hypotheses]
In Theorem~\ref{thm:dqc1hard}, $\Himp$ is $O(1)$-sparse in the computational basis and $2$-body across the bus--bath interface, while the binary clock uses $O(\log L)$-body terms; non-constant interaction order is information-theoretically unavoidable whenever the circuit is encoded inside $\Himp$, since a $k$-body Hamiltonian on $\Norb=O(\log L)$ orbitals has only $O(\log^{2k}L)$ parameters. Theorem~\ref{thm:bqphard} bypasses this barrier at finite $\beta$ by encoding the entire $T$-gate circuit into $L=\poly(n,T)$ non-resonant bath frequencies, keeping the impurity completely fixed as the single-orbital Hubbard atom ($\Norb=1$, $U n_\uparrow n_\downarrow$) independent of the circuit; a companion first-order RWA construction at $\Norb=7$ with a fixed $3$-body interaction (also formalized in Lean~4) achieves a lower polynomial evolution time. Together with Theorems~\ref{thm:continuous},~\ref{thm:gapped}, and~\ref{thm:discrete} and Propositions~\ref{prop:multiorbital}--\ref{prop:manyfold}, this proves that every structural hypothesis of our upper bounds—smoothness of $\Gamma$, fixed gap and interaction ratios, short times $t=O(1/\Lambda)$, fixed orbital count $\Norb$, fixed fold count $p$, and bounded drive oscillation $D_{\mathrm{osc}}=O(\operatorname{polylog} t)$—is necessary under standard complexity assumptions.
\end{remark}

\subsection*{Smooth bosonic baths}

The same smoothness boundary extends to bosonic environments once the impurity coupling operator is bounded ($\norm S\le1$, $\dimp=O(1)$, e.g., a spin-boson or multi-level impurity linearly coupled via $H_{\mathrm{int}}=\lambda(s)S\otimes B$, $B=\sum_k g_k(b_k+b_k^\dagger)$, with spectral density $J(\omega)=\pi\sum_k g_k^2\delta(\omega-\omega_k)\ge0$ on $(0,\infty)$ satisfying Definition~\ref{def:sectorial} with $J(\omega)\le C\omega^r$ near $0$, integrable singularities $d_+^{r_s-1}$ at $s\in\cS_+\setminus\{0\}$, and decay $d_+^{-1-a}$). Although each bosonic auxiliary mode has an infinite-dimensional Fock space, combining balanced positive rational densities on $\R$, CPTP Lindblad pseudomodes, an exponential moment bound, and a $\beta$-independent real--imaginary cross-kernel expansion yields quasipolynomial classical simulation—and matching bosonic lower bounds appear in Section~\ref{sec:bosons} (Proposition~\ref{prop:boson_hard}).

\begin{theorem}[Bounded impurities in smooth bosonic baths]\label{thm:bosonic}
Let $H(s)=\Himp(s)+\lambda(s)S\otimes B+\Hbath$ with $\norm{\Himp(s)}\le\Limp$, $\norm S\le1$, $\abs{\lambda(s)}\le1$ (Lipschitz constant $\ell_{\mathrm d}$), fixed $\dimp=O(1)$, and a sectorial bosonic bath $J(\omega)\ge0$ on $(0,\infty)$ with exponent $r>0$ near $0$ and decay $a>0$. For any $O(1)$-point single-fold ($p=1$) Keldysh correlator to error $\delta\in(0,\frac12)$:
\begin{enumerate}
  \item[\emph{(a)}] \emph{Factorized thermal quench ($\rho_{\mathrm{imp}}(0)\otimes\rho_{\mathrm{bath},\beta}$, all $r>0$):} For every sub-Ohmic, Ohmic, or super-Ohmic sectorial bath ($r>0$) and every $\beta\in(0,\infty]$, the correlator is computable classically in time $2^{O(\log^3 X)}\cdot\poly(\Limp,\ell_{\mathrm d})$ with $X=(1+1/\beta)(1+t)/\delta$ (uniform as $\beta\to\infty$).
  \item[\emph{(b)}] \emph{Correlated thermal statics ($t=0$, all $r>0$):} For $\rho_\beta=Z^{-1}e^{-\beta H}$ and every $r>0$, all imaginary-time correlators on $[0,\beta]$ are computable in time $2^{O(\log^3 X_{\mathrm{eq}})}$ with $X_{\mathrm{eq}}=(1+\beta+1/\beta)(1+\Limp)/\delta$.
  \item[\emph{(c)}] \emph{Correlated thermal real-time dynamics ($t>0$, Ohmic and super-Ohmic $r\ge1$):} If $r\ge1$ near $0$ and $r_s\ge1$ at every $s\in\cS_+\setminus\{0\}$ (bounded $J$), then every driven $p=1$ real-time correlator starting from $\rho_\beta=Z^{-1}e^{-\beta H}$ is computable classically in time $2^{O(\log^3 X)}\cdot\poly(\Limp,\ell_{\mathrm d})$ with $X=(1+\beta+1/\beta)(1+t)(1+\Limp)/\delta$.
\end{enumerate}
Moreover, for gapped $T=0$ sectorial bosonic baths ($\Delta\le\omega\le E$) the cost drops to $\poly((2+Et+E/\Delta_0)/\delta)$.
\end{theorem}

\begin{figure}[htb]
\centering
\resizebox{\textwidth}{!}{%
\begin{tikzpicture}[>=Stealth, font=\small]
  \begin{scope}
    \node[anchor=west,font=\small\bfseries] at (-0.4,5.45) {(a) Bath smoothness vs.\ temperature};
    \fill[tealaccent!14,rounded corners=2pt] (0.08,3.45) rectangle (5.15,4.72);
    \fill[primary!11,rounded corners=2pt] (0.08,0.52) rectangle (5.15,3.33);
    \fill[tealaccent!16,rounded corners=2pt] (0.26,0.66) rectangle (4.97,1.48);
    \fill[primary!11,rounded corners=2pt] (5.38,3.45) rectangle (9.35,4.72);
    \fill[accent!12,rounded corners=2pt] (5.38,0.52) rectangle (9.35,3.33);
    \draw[->,muted,thick] (-0.1,0.52) -- (9.65,0.52);
    \draw[->,muted,thick] (0.08,0.38) -- (0.08,5.18);
    \node[muted,font=\scriptsize,anchor=west] at (0.22,5.14) {$\beta$ (inverse temp.)};
    \draw[dashed,muted] (5.26,0.52) -- (5.26,4.82);
    \node[muted,font=\scriptsize] at (2.62,0.22) {smooth / sectorial};
    \node[muted,font=\scriptsize] at (7.36,0.22) {discrete / $\gamma=1/\poly(L)$};
    \node[muted,font=\scriptsize] at (4.85,-0.16) {bath spectral resolution $\longrightarrow$};
    \node[muted,font=\scriptsize,rotate=90] at (-0.28,1.05) {$\beta=0$};
    \node[muted,font=\scriptsize,rotate=90] at (-0.28,4.08) {$T=0$ gapped};
    \node[tealaccent,font=\footnotesize\bfseries] at (2.62,4.42) {$\PP$ (gapped $T=0$)};
    \node[muted,font=\scriptsize,align=center] at (2.62,3.84) {Thms.~\ref{thm:quench}--\ref{thm:correlated} (ferm.)\\Thm.~\ref{thm:bosonic} (bos.)};
    \node[primary,font=\footnotesize\bfseries] at (2.62,3.02) {Quasipolynomial};
    \node[muted,font=\scriptsize,align=center] at (2.62,2.24) {$2^{O(\log^2)}$ ferm.\ (Thm.~\ref{thm:continuous}, Prop.~\ref{prop:driven})\\$2^{O(\log^3)}$ bos.\ (Thm.~\ref{thm:bosonic})};
    \node[tealaccent,font=\scriptsize\bfseries,align=center] at (2.62,1.07) {$\PP$: Gaussian bath, any fixed\\[-1pt]$\beta\ge0$ (Prop.~\ref{prop:gaussian_poly})};
    \node[primary,font=\footnotesize\bfseries,align=center] at (7.36,4.38) {$L^{O(\log L/\log\log L)}$};
    \node[muted,font=\scriptsize,align=center] at (7.36,3.80) {fixed $E/\Delta$ (Thm.~\ref{thm:gapped})};
    \node[accent,font=\footnotesize\bfseries] at (7.36,2.98) {$\BQP$-complete};
    \node[muted,font=\scriptsize,align=center] at (7.36,2.24) {$\Norb=1$ SIAM (Thm.~\ref{thm:bqphard})\\$\le 4$-wave bos.\ (Prop.~\ref{prop:boson_hard}c)};
    \node[accent,font=\scriptsize,align=center] at (7.36,1.10) {$\beta=0$: $\DQC$-complete\\[-1pt]at $\Norb=O(\log L)$ (Thm.~\ref{thm:dqc1hard})};
  \end{scope}
  \begin{scope}[shift={(10.25,0)}]
    \node[anchor=west,font=\small\bfseries] at (-0.1,5.45) {(b) Tightness: four routes to hardness};
    \node[draw=primary,thick,fill=primary!8,rounded corners=3pt,align=center,font=\scriptsize,minimum width=2.45cm,minimum height=1.55cm] (core) at (1.28,3.15) {\textbf{Tractable core}\\smooth bath\\fixed $\Norb$, $p=1$\\$D_{\mathrm{osc}}=O(1)$};
    \node[draw=accent,fill=accent!10,rounded corners=2pt,align=left,font=\scriptsize,anchor=west,minimum width=4.35cm] (r1) at (3.30,4.55) {\textbf{Grow $\Norb$ at low $T$}\\$\mathsf{NP}$/$\mathsf{QMA}$-hard (Prop.~\ref{prop:multiorbital})};
    \node[draw=accent,fill=accent!10,rounded corners=2pt,align=left,font=\scriptsize,anchor=west,minimum width=4.35cm] (r2) at (3.30,3.35) {\textbf{Grow folds $p=\poly(n)$}\\$\BQP$-complete OTOCs (Props.~\ref{prop:manyfold},~\ref{prop:boson_hard}b)};
    \node[draw=accent,fill=accent!10,rounded corners=2pt,align=left,font=\scriptsize,anchor=west,minimum width=4.35cm] (r3) at (3.30,2.15) {\textbf{Aperiodic drive $D_{\mathrm{osc}}=\Theta(n)$}\\$\BQP$-complete (Props.~\ref{prop:manyfold},~\ref{prop:boson_hard}b)};
    \node[draw=accent,fill=accent!10,rounded corners=2pt,align=left,font=\scriptsize,anchor=west,minimum width=4.35cm] (r4) at (3.30,0.95) {\textbf{Sharp bath $\gamma=1/\poly(L)$}\\$\BQP$-complete (Thm.~\ref{thm:bqphard}, Prop.~\ref{prop:boson_hard}c)};
    \draw[->,accent,thick] (core.east) -- (r1.west);
    \draw[->,accent,thick] (core.east) -- (r2.west);
    \draw[->,accent,thick] (core.east) -- (r3.west);
    \draw[->,accent,thick] (core.east) -- (r4.west);
    \node[draw=tealaccent,fill=tealaccent!10,rounded corners=2pt,align=center,font=\scriptsize,minimum width=2.45cm] (st) at (1.28,1.15) {\textbf{Short time $O(1/\Lambda)$}\\$\PP$ any discrete\\(Thm.~\ref{thm:discrete})};
    \draw[->,tealaccent,thick,dashed] (st.north) -- (core.south);
  \end{scope}
\end{tikzpicture}%
}
\caption{Summary of the equilibrium real-time complexity landscape. (a) At fixed $\Norb=O(1)$ and $p=1$, bath smoothness separates classical tractability ($\PP$ or quasipolynomial time) from $\BQP$- and $\DQC$-hardness. (b) Relaxing any single structural hypothesis of the smooth-bath upper bounds restores hardness.}
\label{fig:landscape}
\end{figure}
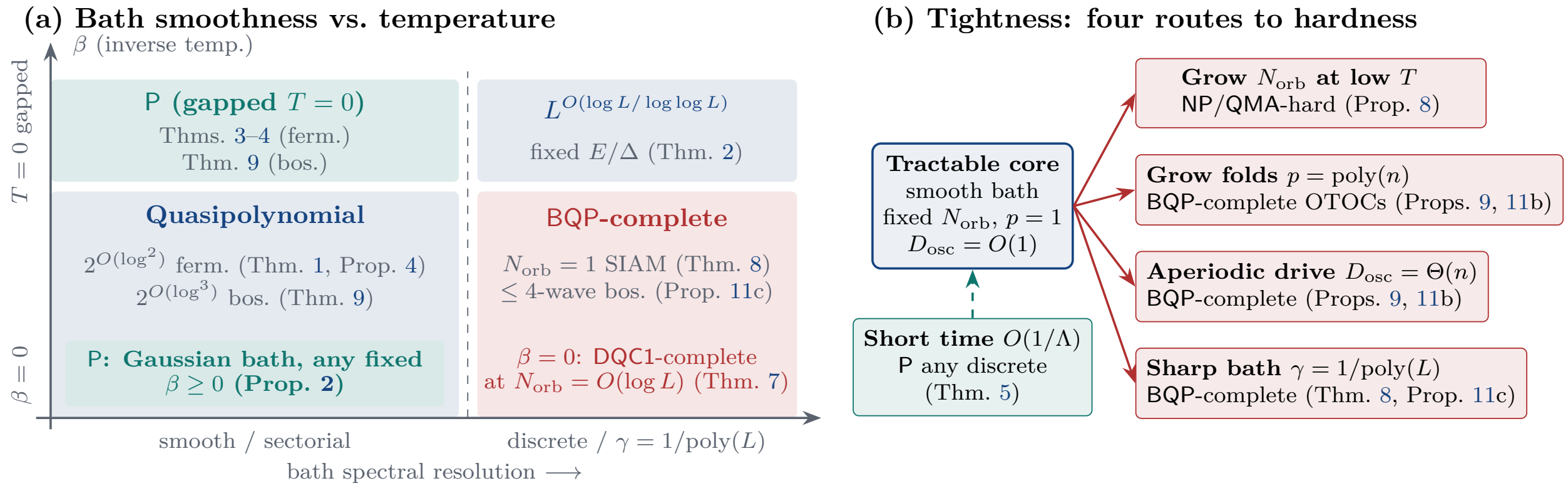

Figure~\ref{fig:landscape} summarizes the resulting equilibrium complexity phase diagram and the four tightness routes out of the smooth-bath tractable core.

\section{Exchanging a bath for a few auxiliary modes}\label{sec:exchange}

Two baths whose hybridization functions on the contour are close give close correlators. Sections~\ref{sec:complexity}--\ref{sec:auxiliary} use this in the thermal state: polylogarithmically many complex frequencies compress the hybridization function of a smooth bath, and an auxiliary bath reproduces the compressed function exactly, which proves Theorem~\ref{thm:continuous}. Section~\ref{sec:driven} extends this to drives of the bath, and Section~\ref{sec:vacuum} does the same for a bath that starts in its vacuum, as Section~\ref{sec:gapped} needs.

\subsection{Bath complexity}\label{sec:complexity}

All blocks of the bath's correlation function come from one family of integrals,
\begin{equation}\label{eq:family}
  J(s,u)=\int\frac{d\omega}\pi\,\Gamma(\omega)\,g_u(\omega)\,e^{-i\omega s},\qquad
  g_u(\omega)=\frac{e^{u\omega}}{1+e^{\beta\omega}},\qquad s\ge0,\ 0\le u\le\beta .
\end{equation}
We call nodes $\omega_m$ with $\operatorname{Im}\omega_m\le0$ and matrices $W_m$, $m=1,\dots,M$, an \emph{$\epsilon$-quadrature} for $\Gamma$ up to time $t$ if
\begin{equation}\label{eq:quadrature}
  \sup_{0\le s\le t,\;0\le u\le\beta}\Bigl\lVert J(s,u)-\sum_{m=1}^MW_m\,g_u(\omega_m)e^{-i\omega_ms}\Bigr\rVert\le\epsilon .
\end{equation}
The energies and couplings of a discrete bath with $L$ modes are a quadrature with $\epsilon=0$ and $M=L$.

\begin{proposition}[Cost in the number of modes]\label{prop:modes}
Let $L_\cC=2pt+\beta\ge1$ and $\delta\in\bigl(0,\frac12\bigr)$. Given an $\epsilon$-quadrature with $M$ nodes for $\epsilon=\delta/(128\Norb^2 L_\cC^2)$, every correlator with $p$ folds, driven as in~\eqref{eq:drive}, is computable classically to error $\delta$ with bit complexity
\begin{equation}\label{eq:modes}
  4^{\Norb}\,16^{\,p\Norb(M+1)}\,\poly(p,L_\cC,\Norb,\Limp,\ell_{\mathrm d},C_Q,1/\delta),
\end{equation}
where $C_Q$ bounds $M$, $\int\norm\Gamma$, and all $\abs{\omega_m}$, $\norm{W_m}$, and $\abs{n(\omega_m)}$, with $n(\omega)=1/(1+e^{\beta\omega})$. The leading factor $4^{\Norb}$ accounts for applying a general dense $\Himp(s)$ on $\dimp=4^{\Norb}$ states and drops out if $\Himp(s)$ and the inserted operators are sums of $\poly(\Norb)$ sparse terms.
\end{proposition}

The number $M$ can be found by compression, and the error bound is explicit. The next three subsections prove this proposition and show that $M=O\bigl(\log^2(1/\epsilon)\bigr)$ for sectorial baths.

The integral $J(s,u)$ is the bath's correlation function at a difference $s$ of physical times and at imaginary time $u$.

\subsection{Thermal correlators are Lipschitz in the kernel}\label{sec:stability}

Traverse the contour $\cC$ from $z=i\beta$ to $0$ along the imaginary axis and then along the $p$ real-time folds, and write $\cT_\cC$ for the ordering, with later points to the left. Integrating out the bath gives
\begin{equation}\label{eq:functional}
  C=\frac{N_K[X]}{N_K[1]},\qquad
  N_K[X]=\Tr_{\mathrm{imp}}\cT_\cC\Bigl\{X\,e^{-i\int_\cC\Himp dz}\exp\Bigl(-\!\iint_{\cC^2}\!dz\,dz'\,d^\dagger_\alpha(z)K_{\alpha\alpha'}(z,z')d_{\alpha'}(z')\Bigr)\Bigr\},
\end{equation}
where $X$ contains the external operators, $K_{\alpha\alpha'}(z,z')=\lambda_\alpha(z)\Delta_{\mathrm{hyb},\alpha\alpha'}(z,z')\overline\lambda_{\alpha'}(z')$ with $\lambda=1$ on the imaginary leg, and $\Delta_{\mathrm{hyb}}$ is the hybridization function
\begin{equation}\label{eq:Delta}
  \Delta_{\mathrm{hyb}}(z,z')=\int\frac{d\omega}\pi\,\Gamma(\omega)\,e^{-i\omega(z-z')}\bigl[\theta_\cC(z,z')-n(\omega)\bigr],\qquad n(\omega)=\frac1{1+e^{\beta\omega}},
\end{equation}
and $Z_K:=N_K[1]$ is the partition function relative to that of the bath. We use $\norm K_1=\sum_{\alpha\alpha'}\iint\abs{K_{\alpha\alpha'}}\abs{dz}\abs{dz'}$. Since $\Himp\succeq0$ on the imaginary leg and all other factors are contractions,
\begin{equation}\label{eq:entire}
  \abs{N_K[X]}\le\dimp\,e^{\norm K_1}
\end{equation}
for every product $X$ of contractions, so $N_K$ is an entire functional of \emph{any} integrable kernel, physical or not.

\begin{lemma}[Thermal correlators are bounded by one]\label{lem:holder}
Let $H$ be Hermitian on a finite-dimensional space, $B_1,\dots,B_m$ contractions, and $u_j\ge0$. Then
\begin{equation}
  \bigabs{\Tr\bigl(e^{-u_1H}B_1\cdots e^{-u_mH}B_m\bigr)}\le\Tr e^{-(u_1+\cdots+u_m)H}.
\end{equation}
\end{lemma}
\begin{proof}
For $m=1$, write $\Tr(e^{-uH}B)=\Tr(SBS)$ with $S=e^{-uH/2}$ and use $\abs{\langle Se_i,BSe_i\rangle}\le\norm{Se_i}^2$. For $m\ge2$ let $s=u_1+u_2$ and let $f(z)$ be the trace with $u_1,u_2$ replaced by $zs,(1-z)s$. This is entire and bounded on $0\le\operatorname{Re}z\le1$. On each edge of the strip one of the two exponentials is unitary and can be absorbed into the neighboring contractions, leaving a trace with $m-1$ thermal factors and the same total $\sum_ju_j$. By induction the claimed bound holds on both edges, and by the three-lines theorem it holds inside.
\end{proof}

\begin{lemma}[Contour stability]\label{lem:stability}
Let $K$ be the exact kernel and $\tilde K$ any kernel with $\norm{K-\tilde K}_1\le\frac14$. Then $Z_{\tilde K}\ne0$ and
\begin{equation}
  \bigabs{C_K-C_{\tilde K}}\le4\norm{K-\tilde K}_1,
\end{equation}
uniformly in $t$, $\beta$, $p$, $\Himp$, the drive, and the number of external operators.
\end{lemma}
\begin{proof}
First let the bath be discrete. Expand around the \emph{exact} point, with $\delta K=K-\tilde K$:
\begin{equation}\label{eq:expansion}
  \frac{N_{\tilde K}[X]}{Z_K}=\sum_{n\ge0}\frac1{n!}\int\prod_{j=1}^ndz_jdz_j'\,\delta K(z_j,z_j')\;
  \frac{N_K\bigl[X\prod_jd^\dagger(z_j)d(z_j')\bigr]}{Z_K}.
\end{equation}
The last factor is a correlator of the true dynamics in the true thermal state. Real-time propagators are unitary, driven or not, so Lemma~\ref{lem:holder} bounds it by $1$. With $\epsilon=\norm{\delta K}_1$, both $\abs{N_{\tilde K}[X]-N_K[X]}$ and $\abs{Z_{\tilde K}-Z_K}$ are then at most $(e^\epsilon-1)Z_K\le\frac43\epsilon Z_K\le\frac13Z_K$. Since $\abs{N_K[X]}\le Z_K$, the ratio moves by at most $2\cdot\frac43\epsilon/\bigl(1-\frac13\bigr)=4\epsilon$.

For a continuous bath choose discrete densities converging weakly to $\Gamma$ with converging total weight. The kernels converge boundedly and pointwise, hence in $\norm\cdot_1$, and by~\eqref{eq:entire} so do all $N_K$. Evaluating the Gibbs variational principle in the state $\mathbf 1/\dimp\otimes\rho_{\mathrm{bath}}$, where $\Hhyb$ averages to zero, gives
\begin{equation}\label{eq:Zlower}
  Z_K\ge\dimp\,e^{-\beta\Limp}
\end{equation}
for every bath. The correlators therefore converge, and the bound by $1$ passes to the limit.
\end{proof}

As in~\cite{Mascherpa2017,Huang2024}, expanding around the exact point is what removes exponential growth in $t$: only correlators of the true, unitary dynamics appear in~\eqref{eq:expansion}, while $\tilde K$ may be unphysical.

\subsection{One quadrature for the whole contour}\label{sec:quadrature}

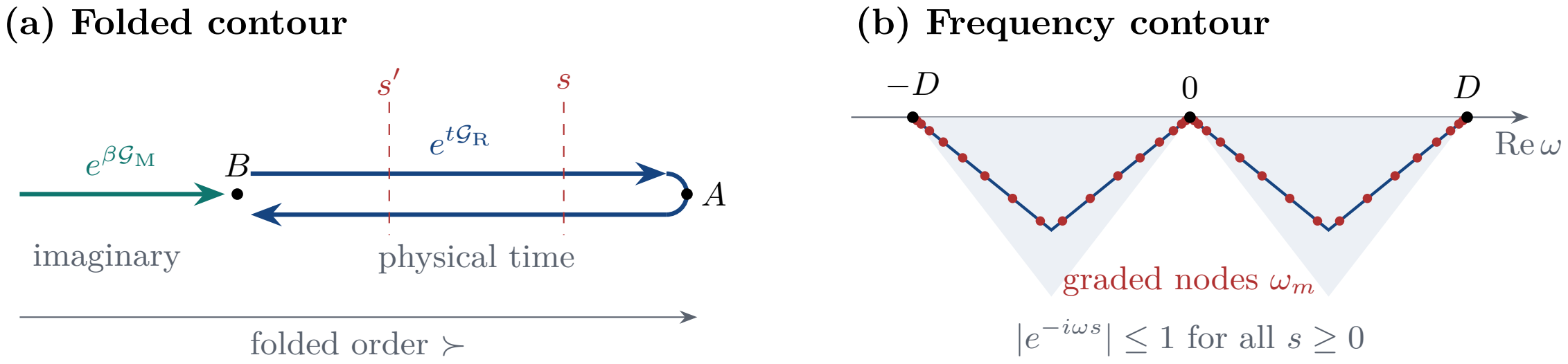
\begin{figure}[htb]
\centering
\begin{tikzpicture}[>=Stealth, font=\small, scale=0.98]
  \begin{scope}
    \node[anchor=west,font=\small\bfseries] at (-0.3,3.0) {(a) Folded contour};
    \draw[very thick,tealaccent,->] (0,1.35) -- (2.0,1.35);
    \node[tealaccent,font=\footnotesize] at (1.0,1.68) {$e^{\beta\GM}$};
    \node[muted,font=\footnotesize] at (0.85,0.72) {imaginary};
    \draw[very thick,primary,->] (2.25,1.55) -- (6.3,1.55);
    \draw[very thick,primary,->] (6.3,1.15) -- (2.25,1.15);
    \draw[very thick,primary] (6.3,1.55) arc (90:-90:0.2);
    \node[primary,font=\footnotesize] at (4.3,1.88) {$e^{t\GR}$};
    \node[muted,font=\footnotesize] at (4.45,0.72) {physical time};
    \draw[dashed,accent] (3.6,2.25) -- (3.6,0.95);
    \draw[dashed,accent] (5.3,2.25) -- (5.3,0.95);
    \node[accent,font=\footnotesize] at (3.6,2.45) {$s'$};
    \node[accent,font=\footnotesize] at (5.3,2.45) {$s$};
    \draw[->,muted] (0,0.15) -- (6.6,0.15) node[midway,below,font=\footnotesize] {folded order $\succ$};
    \fill (2.12,1.35) circle (1.6pt) node[above=1pt,font=\footnotesize] {$B$};
    \fill (6.5,1.35) circle (1.6pt) node[right,font=\footnotesize] {$A$};
  \end{scope}
  \begin{scope}[shift={(8.3,0)}]
    \node[anchor=west,font=\small\bfseries] at (-0.3,3.0) {(b) Frequency contour};
    \draw[->,muted] (-0.2,2.1) -- (6.4,2.1) node[below,font=\footnotesize] {$\operatorname{Re}\omega$};
    \fill[primary!8] (0.4,2.1) -- (1.75,0.35) -- (3.1,2.1) -- cycle;
    \fill[primary!8] (3.1,2.1) -- (4.45,0.35) -- (5.8,2.1) -- cycle;
    \draw[thick,primary] (0.4,2.1) -- (1.75,1.0) -- (3.1,2.1) -- (4.45,1.0) -- (5.8,2.1);
    \foreach \q in {0.03,0.06,0.12,0.22,0.36,0.52,0.72,0.92} {
      \fill[accent] ({0.4+1.35*\q},{2.1-1.1*\q}) circle (1.3pt);
      \fill[accent] ({3.1-1.35*\q},{2.1-1.1*\q}) circle (1.3pt);
      \fill[accent] ({3.1+1.35*\q},{2.1-1.1*\q}) circle (1.3pt);
      \fill[accent] ({5.8-1.35*\q},{2.1-1.1*\q}) circle (1.3pt);}
    \foreach \x/\l in {0.4/{-D},3.1/0,5.8/D} {\fill (\x,2.1) circle (1.6pt); \node[above,font=\footnotesize] at (\x,2.15) {$\l$};}
    \node[muted,font=\footnotesize] at (3.1,-0.05) {$\abs{e^{-i\omega s}}\le1$ for all $s\ge0$};
    \node[accent,font=\footnotesize] at (3.1,0.5) {graded nodes $\omega_m$};
  \end{scope}
\end{tikzpicture}
\caption{(a) The contour is ordered by imaginary time and then by \emph{physical} time, with both real-time branches advanced together. For $s>s'$ the kernel depends on the branch at $s'$ only. (b) On a contour in the lower half plane, graded toward the singular points of $\Gamma$, one set of $O\bigl(\log^2(1/\epsilon)\bigr)$ nodes serves the whole kernel at all times.}
\label{fig:overview}
\end{figure}

The family~\eqref{eq:family} can be compressed uniformly in time and temperature. Figure~\ref{fig:overview} illustrates both the folded time contour and the deformed complex-frequency contour used in this subsection and Section~\ref{sec:auxiliary}.

\begin{lemma}[Quadrature]\label{lem:quadrature}
Let $\Gamma$ be sectorial and $0<\epsilon<\frac12$. There is an $\epsilon$-quadrature, valid for all $s\ge0$ and uniform in $\beta$, with $M=O\bigl(\log^2(1/\epsilon)\bigr)$ nodes, $\operatorname{Im}\omega_m<0$, $W_m=w_m\Gamma(\omega_m)/\pi$, and $\sum_m\norm{W_m}=O(1)$. The nodes $\omega_m$, the numbers $w_m$, and the implied constants depend only on $\epsilon$ and on the class parameters $\cS$, $\sigma$, $C$, $r$, and $a$, not on $\Gamma$. If $\Gamma$ is analytic sectorial, $M=O\bigl(\bigl[\log(2+\beta D)+\log\log(1/\epsilon)\bigr]\log(1/\epsilon)\bigr)$.
\end{lemma}
\begin{proof}
\emph{The integrand is bounded.} On $\abs{\operatorname{Im}\omega}\le\abs{\operatorname{Re}\omega}$, and on $\beta\abs{\operatorname{Im}\omega}\le\pi/2$, one has $\abs{g_u}\le2$ for all $u\in[0,\beta]$. Indeed, let $z=\beta\omega$; then $\abs{e^{u\omega}}\le\max(1,\abs{e^z})$. If $\abs{\operatorname{Im}z}\le\pi/2$, then $\operatorname{Re}e^z\ge0$ and $\abs{1+e^z}\ge\max(1,\abs{e^z})$. Otherwise $\abs{\operatorname{Re}z}\ge\pi/2$ and $\abs{1+e^z}\ge\bigabs{\abs{e^z}-1}\ge\frac12\max(1,\abs{e^z})$. Since $0\in\cS$ and $\sigma\le1$, the sectors of Definition~\ref{def:sectorial} lie in the first region. In the lower half plane also $\abs{e^{-i\omega s}}\le1$ for every $s\ge0$.

\emph{Deformation.} On each component of $\R\setminus\cS$ move the contour to $\omega(x)=x-\frac{i\sigma}2d(x)$ (Figure~\ref{fig:overview}b). The endpoint singularities are integrable and the arcs at infinity vanish, so the integral is unchanged. Discard the parts with $d<h$ and $d>R$. This costs $O(h^r+R^{-a})\le\epsilon/2$ for $h=c\,\epsilon^{1/r}$ and $R=c^{-1}\epsilon^{-1/a}$.

\emph{Panels.} Divide the rest dyadically into $O\bigl(\log(R/h)\bigr)$ straight panels on which $d$ varies by a factor of at most $2$. A panel at distance $d$ from $\cS$ has length $O(d)$, and its distance to the boundary of the region of analyticity in the lower half plane is bounded below by a multiple of $\sigma d$. It is therefore the focal segment of a Bernstein ellipse of fixed parameter $\rho>1$ inside that region, and $k$-point Gauss--Legendre quadrature has error $O(\ell_P\sup\norm\Gamma\,\rho^{-2k})$ on a panel of length $\ell_P$~\cite{Trefethen2008}, uniformly in $s$ and $u$. Summed over panels, $\sum_P\ell_P\sup_P\norm\Gamma$ is bounded by the integral of the majorant in Definition~\ref{def:sectorial}, so $k=O\bigl(\log(1/\epsilon)\bigr)$ suffices. The same sum bounds $\sum_m\norm{W_m}$. The total is $M=O\bigl(\log(R/h)\log(1/\epsilon)\bigr)$, and only the values $\Gamma(\omega_m)$ depend on the bath.

\emph{Analytic case.} Use $\omega(x)=x-\frac{i\sigma}2\max\bigl(d(x),h\bigr)$ with $h=\min\bigl(h_0,\pi/(2\beta)\bigr)$ and $R=O\bigl(\log(1/\epsilon)\bigr)$. Nothing near $\cS$ is discarded. Then $\log(R/h)=O\bigl(\log(2+\beta D)+\log\log(1/\epsilon)\bigr)$.
\end{proof}

\begin{figure}[htb]
\centering
\begin{tikzpicture}[>=Stealth, font=\small, scale=0.95]
  \fill[tealaccent!8] (-4.4,2.2) rectangle (4.5,3.55);
  \fill[accent!7] (-4.4,0.85) rectangle (4.5,2.2);
  \draw[->,muted,thick] (-4.6,3.55) -- (4.85,3.55) node[right,font=\footnotesize] {$\operatorname{Re}\omega$};
  \draw[->,muted,thick] (0,0.12) -- (0,4.05) node[above,font=\footnotesize] {$\operatorname{Im}\omega$};
  \draw[very thick,primary] (-4.4,2.2) -- (4.5,2.2);
  \node[primary,font=\footnotesize,anchor=west] at (4.62,2.2) {$\R-i\alpha W$};
  \draw[thick,dashed,tealaccent] (-4.4,0.85) -- (4.5,0.85);
  \node[tealaccent,font=\footnotesize,anchor=west] at (4.62,0.85) {$\R-i\nu_* W$};
  \foreach \x in {-3.6,-2.7,-1.8,-0.9,0.0,0.9,1.8,2.7,3.6} {
    \fill[primary] (\x,2.2) circle (2.0pt);
  }
  \draw[<->,primary] (2.7,2.45) -- (3.6,2.45) node[midway,above,font=\scriptsize] {$hW$};
  \node[primary,font=\scriptsize,anchor=south] at (-1.15,2.30) {$\abs m\le M_0$};
  \foreach \y in {3.18,2.65} {
    \draw[very thick,tealaccent] (-0.09,\y-0.09) -- (0.09,\y+0.09) (-0.09,\y+0.09) -- (0.09,\y-0.09);
  }
  \foreach \y in {1.78,1.28} {
    \draw[very thick,accent] (-0.09,\y-0.09) -- (0.09,\y+0.09) (-0.09,\y+0.09) -- (0.09,\y-0.09);
  }
  \draw[thick,muted] (-0.08,0.42-0.08) -- (0.08,0.42+0.08) (-0.08,0.42+0.08) -- (0.08,0.42-0.08);
  \draw[->,tealaccent,thick] (-2.25,2.30) -- (-2.25,3.45);
  \node[tealaccent,font=\scriptsize,anchor=east,align=right] at (-2.38,2.92) {$k\le0$ shift\\up to $\R$};
  \draw[->,accent,thick] (-2.25,2.10) -- (-2.25,0.95);
  \node[accent,font=\scriptsize,anchor=east,align=right] at (-2.38,1.50) {$k\ge1$ shift\\down to $\R-i\nu_*W$};
  \node[tealaccent,font=\scriptsize,anchor=west] at (0.24,2.96) {upper poles ($0<\nu_j<\alpha$): $+c_j$};
  \node[accent,font=\scriptsize,anchor=west] at (0.24,1.52) {lower poles ($\alpha<\nu_j<\nu_*$): $-c_j$};
  \node[muted,font=\scriptsize,anchor=west] at (0.24,0.42) {uncrossed poles ($\nu_j>\nu_*$)};
  \node[draw=muted!60,fill=white,rounded corners=2pt,font=\scriptsize,align=left,anchor=west] at (6.35,2.20) {
    \textbf{Finite-$\beta$ Gaussian rule:}\\
    $M_{\mathrm{trap}}=O(\ln(1/\epsilon))$\\
    $M_{\mathrm{pole}}=O(\beta W\sqrt{\ln(1/\epsilon)})$\\
    uniform error $\le 2\Gamma_0 W\epsilon$\\
    no $\log\log(1/\epsilon)$ factor
  };
\end{tikzpicture}
\caption{Pole-corrected shifted trapezoidal rule for a Gaussian bath at finite $\beta>0$ (Proposition~\ref{prop:gaussian_poly}(b)). Shifting the Poisson-summation contour past the imaginary-axis Matsubara poles $\omega_j^{\mathrm{pole}}=-i(2j+1)\pi/\beta$ inside the strip $(-\nu_*W,0)$ and retaining their exact residues $c_j$ achieves error $2\Gamma_0 W\epsilon$ with $O(\ln(1/\epsilon)+\beta W\sqrt{\ln(1/\epsilon)})$ total modes and polynomial time at every fixed $\beta\ge0$.}
\label{fig:gaussian_poles}
\end{figure}
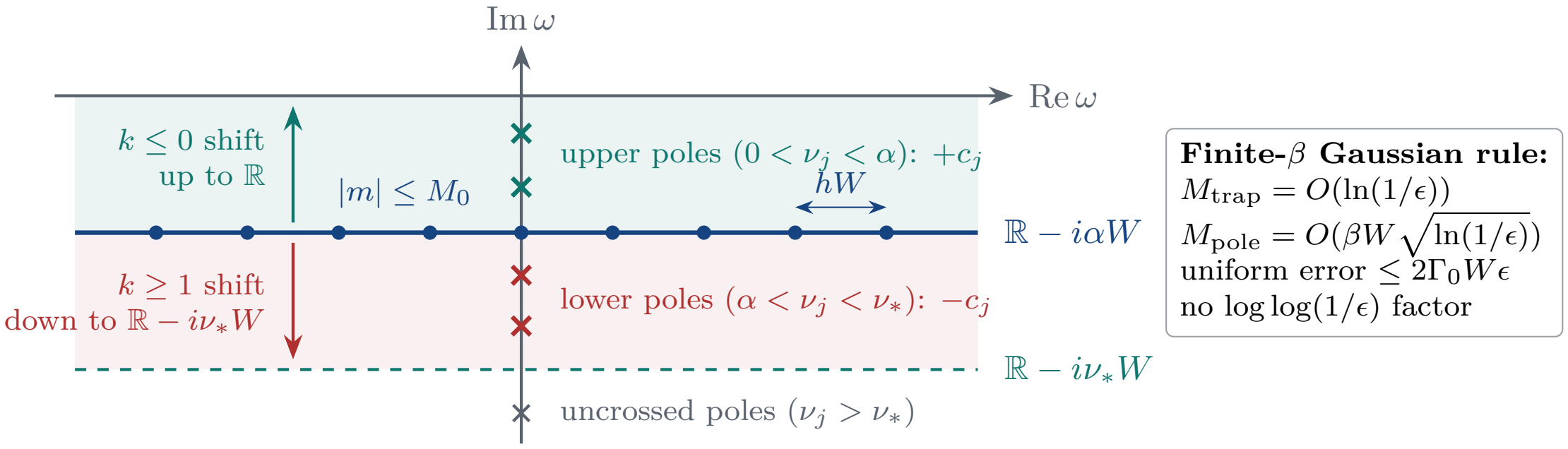

For a Gaussian bath, a shifted trapezoidal rule—augmented at $\beta>0$ by exact residue-corrected Matsubara pole modes (Figure~\ref{fig:gaussian_poles})—removes the $\log\log(1/\epsilon)$ factor of Lemma~\ref{lem:quadrature} completely and places driven $p$-fold correlators in $\PP$ at every fixed temperature $\beta\ge0$.

\begin{proposition}[Gapless Gaussian baths at all temperatures $\beta\ge0$]\label{prop:gaussian_poly}
Let $\Gamma(\omega)=\Gamma_0 e^{-\omega^2/W^2}\mathbf 1$ with $\Gamma_0,W>0$ and $\epsilon\in\bigl(0,\frac14\bigr]$, and set $L=\ln(1/\epsilon)$.
\begin{enumerate}
  \item[\emph{(a)}] \emph{Infinite temperature ($\beta=0$):} Set $h=\pi W/\sqrt{2L}$, $\alpha=\pi W^2/(4h)$, and $M_0=\lceil\sqrt{9L/8}\,W/h\rceil$. Then the $M=2M_0+1\le\frac{3}{\pi}\ln(1/\epsilon)+3$ complex modes $\omega_m=mh-i\alpha$ with weights $W_m=\frac{\Gamma_0 h}{2\pi}\,e^{-\omega_m^2/W^2}$ ($\abs{m}\le M_0$) satisfy
  \begin{equation}
    \sup_{s\ge0}\,\Bigl\lvert K(s)-\sum_{m=-M_0}^{M_0}W_m e^{-i\omega_m s}\Bigr\rvert\le \frac{5\Gamma_0 W}{2\sqrt\pi}\,\epsilon,
  \end{equation}
  where $K(s)=\frac{\Gamma_0 W}{2\sqrt\pi}\,e^{-W^2s^2/4}$.
  \item[\emph{(b)}] \emph{Finite temperature ($\beta>0$, pole-corrected rule):} Let $\tilde\beta=\beta W$ and $\alpha_{\mathrm t}=\sqrt{3L/32}$. Round $\tilde\beta\alpha_{\mathrm t}$ down to the nearest point in $\{\cos\ge0\}$ (defining $\alpha\in(\frac13\alpha_{\mathrm t},\alpha_{\mathrm t}]$ with $\cos(\tilde\beta\alpha)\ge0$), set $h=2\pi\alpha/L$, $\nu_{\mathrm{opt}}=\pi/h=L/(2\alpha)$, round $\tilde\beta\nu_{\mathrm{opt}}$ to the nearest point in $\{\cos\ge0\}$ (defining $\nu_*$ with $\cos(\tilde\beta\nu_*)\ge0$), and set $M_0=\lceil\sqrt{L+\alpha^2}/h\rceil$. With trapezoidal modes $\omega_m=(mh-i\alpha)W$, $W_m=\frac{\Gamma_0 Wh}{\pi}e^{-(mh-i\alpha)^2}$ ($\abs{m}\le M_0$) and Matsubara pole modes $\omega_j^{\mathrm{pole}}=-i\nu_j W$ ($\nu_j=(2j+1)\pi/\tilde\beta\in(0,\nu_*)$) carrying residue weights
  \begin{equation*}
    c_j = \begin{cases}
      +\dfrac{2i\Gamma_0 W}{\tilde\beta}\dfrac{e^{\nu_j^2}}{1-e^{-2\pi(\alpha-\nu_j)/h}}, & 0<\nu_j<\alpha,\\[9pt]
      -\dfrac{2i\Gamma_0 W}{\tilde\beta}\dfrac{e^{\nu_j^2}}{e^{2\pi(\nu_j-\alpha)/h}-1}, & \alpha<\nu_j<\nu_*,
    \end{cases}
  \end{equation*}
  the approximant $\tilde J(s,u)=\sum_{\abs m\le M_0}W_m g_u(\omega_m)e^{-i\omega_m s}+\sum_{0<\nu_j<\nu_*}c_j e^{-iu\nu_j W}e^{-\nu_j Ws}$ satisfies
  \begin{equation}
    \sup_{s\ge0,\;u\in[0,\beta]}\,\bigabs{J(s,u)-\tilde J(s,u)} \le 2\Gamma_0 W\epsilon,
  \end{equation}
  with $M_{\mathrm{trap}}+M_{\mathrm{pole}}\le 3.27\ln(1/\epsilon)+1.17\,\beta W\sqrt{\ln(1/\epsilon)}+4$ total modes and all weights bounded uniformly in $\beta>0$ by $6\Gamma_0 W\sqrt{L}\,\epsilon^{-3/32}$.
\end{enumerate}
Consequently, for fixed $\Norb$ and $p$, any parity-even $\Himp(s)$, and any Lipschitz drive as in~\eqref{eq:drive}, every $p$-fold thermal correlator at any fixed temperature $\beta\ge0$ (and up to $\beta W=O(\sqrt{\log(L_\cC/\delta)})$) is computable classically to error $\delta$ in polynomial time $\poly(t,1/\delta,\Limp,\ell_{\mathrm d})$. Combining part~(b) (for $\beta W\le\sqrt L$) with Lemma~\ref{lem:quadrature} (for $\beta W>\sqrt L$) removes the $\log\log(1/\epsilon)$ factor unconditionally across all $\beta\ge0$: $M=O\bigl(\log(2+\beta W)\log(1/\epsilon)\bigr)$.
\end{proposition}
\begin{proof}
\emph{Part~(a).} Rescale $W=1$ and $\Gamma_0=2\sqrt\pi$, so $K(s)=e^{-s^2/4}$. By Poisson summation (Jacobi's theta transformation) on the shifted line $\omega_m=mh-i\alpha$,
\begin{equation*}
  \frac{h}{\sqrt\pi}\sum_{m\in\mathbb{Z}}e^{-(mh-i\alpha)^2-i(mh-i\alpha)s}
  =\sum_{k\in\mathbb{Z}}\exp\!\Bigl(-\frac{(s+2\pi k/h)^2}{4}+\frac{2\pi k\alpha}{h}\Bigr).
\end{equation*}
The $k=0$ term is $e^{-s^2/4}$. With $\alpha=\pi/(4h)$ and $L=\pi^2/(2h^2)$, every $k<0$ term is bounded by $e^{-2\pi\abs k\alpha/h}=e^{-\abs k L}=\epsilon^{\abs k}$, and for $s\ge0$ every $k>0$ term has exponent at most $-\frac{\pi^2k^2}{h^2}+\frac{2\pi k\alpha}{h}=-(2k^2-k)L\le -kL$, so the $k\ne0$ aliasing sum is at most $2\epsilon/(1-\epsilon)\le4\epsilon$. For $\abs m>M_0$, writing $\abs m h\ge\sqrt{9L/8}+(\abs m-M_0)h$ and using $\alpha^2=L/8$ and $2\sqrt{9L/8}\,h=\frac32\pi>4$ gives $\frac{h}{\sqrt\pi}\sum_{\abs m>M_0}\abs{e^{-\omega_m^2-i\omega_m s}}\le\frac{2h}{\sqrt\pi}\epsilon\sum_{j\ge1}e^{-4j}\le\epsilon$. Summing both errors yields $5\epsilon$, and $M=2M_0+1\le\frac{3}{\pi}L+3$. With $L_\cC=\max(2pt,1)$, choose $\epsilon=\Theta\bigl(\delta/\bigl((1+\Gamma_0W)(\Norb L_\cC)^2\bigr)\bigr)$ and insert these $M=O\bigl(\log(\Norb L_\cC/\delta)\bigr)$ modes into Proposition~\ref{prop:modes}, with weights $2W_m$ because $g_u=\frac12$ at $\beta=0$. Since $\abs{e^{-\omega_m^2/W^2}}\le e^{\alpha^2/W^2}=\epsilon^{-1/8}$, the constant $C_Q$ is $\poly(1/\epsilon)$, giving $\poly(t,1/\delta,\Limp,\ell_{\mathrm d})$ runtime.

\emph{Part~(b).} Rescale $W=1,\Gamma_0=1$ and write $F_{s,u}(\omega)=\frac{1}{\pi}e^{-\omega^2}g_u(\omega)e^{-i\omega s}$, with simple poles at $\omega_j=-i\nu_j$ of $-2\pi i\,\mathrm{Res}_{\omega_j}F_{s,u}=r_j(s,u):=\frac{2i}{\tilde\beta}e^{\nu_j^2}e^{-iu\nu_j}e^{-\nu_j s}$. Whenever $\cos(\tilde\beta y)\ge0$, writing $r=e^{\tilde\beta x}$ gives $\abs{1+re^{-i\tilde\beta y}}^2=1+r^2+2r\cos(\tilde\beta y)\ge\max(1,r)^2\ge e^{2ux}$, so $\abs{g_u(x-iy)}\le1$ uniformly in $x\in\R,u\in[0,\tilde\beta]$ and $\abs{y-\nu_j}\ge\pi/(2\tilde\beta)$. Applying real-line Poisson summation to $f(x)=F_{s,u}(x-i\alpha)$ yields $h\sum_{m\in\mathbb{Z}}f(mh)=\sum_{k\in\mathbb{Z}}\hat f(2\pi k/h)$. Shifting the contour of $\hat f(2\pi k/h)$ upward from $\R-i\alpha$ to $\R$ for $k\le0$ picks up the residues at $0<\nu_j<\alpha$ with geometric sum $-(1+\sum_{n\ge1}e^{-2\pi n(\alpha-\nu_j)/h})r_j=-r_j/(1-e^{-2\pi(\alpha-\nu_j)/h})$ plus an upper-aliasing integral bounded by $\frac{1}{\sqrt\pi}\frac{e^{-L}}{1-e^{-L}}\le\frac{4}{3\sqrt\pi}\epsilon$. Shifting downward from $\R-i\alpha$ to $\R-i\nu_*$ for $k\ge1$ picks up the residues at $\alpha<\nu_j<\nu_*$ with geometric sum $+\sum_{k\ge1}e^{-2\pi k(\nu_j-\alpha)/h}r_j=r_j/(e^{2\pi(\nu_j-\alpha)/h}-1)$ plus a lower-aliasing integral bounded by $\frac{1}{\sqrt\pi}e^{\Phi(\nu_*)}/(1-e^{-2\pi(\nu_*-\alpha)/h})$, where $\Phi(\nu_*)=\nu_*^2-2\pi(\nu_*-\alpha)/h=(\nu_*-\nu_{\mathrm{opt}})^2-\nu_{\mathrm{opt}}^2+L\le-\frac34\nu_{\mathrm{opt}}^2+L\le-L$ (since $\nu_{\mathrm{opt}}\ge\sqrt{8L/3}$ and $\abs{\nu_*-\nu_{\mathrm{opt}}}\le\frac12\nu_{\mathrm{opt}}$), giving at most $\frac{4}{3\sqrt\pi}\epsilon$. Truncating $\abs{m}>M_0$ adds at most $\frac{1}{\pi\sqrt{\ln 4}}\epsilon$, so the total uniform error is at most $\bigl(\frac{8}{3\sqrt\pi}+\frac{1}{\pi\sqrt{\ln 4}}\bigr)\epsilon<1.78\epsilon<2\epsilon$. The pole weights satisfy $\abs{c_j}\le6\sqrt L\,\epsilon^{-3/32}$ uniformly in $\tilde\beta>0$ by $(1-e^{-X})^{-1}\le1+X^{-1}$ and convexity of $\nu^2-2\pi(\nu-\alpha)/h$ on $[\alpha,\nu_*]$; the mode counts follow from $\alpha>\frac13\sqrt{3L/32}$ and $\nu_*\le\frac32\nu_{\mathrm{opt}}<3\sqrt{6L}$. Inserting the modes into Proposition~\ref{prop:auxiliary} (via Remark~\ref{rem:polemodes}) gives runtime $4^{O(p\Norb(L+\beta W\sqrt L))}\poly(\Limp,\ell_{\mathrm d},1/\epsilon)$, which is $\poly(t,1/\delta,\Limp,\ell_{\mathrm d})$ for fixed $\beta W$. Finally, for $\tilde\beta>\sqrt L$ we have $\log L<2\log(2+\tilde\beta)$, so the minimum of $O(L+\tilde\beta\sqrt L)$ and Lemma~\ref{lem:quadrature}'s $O([\log(2+\tilde\beta)+\log L]L)$ is $O(\log(2+\tilde\beta)L)$.
\end{proof}

\begin{remark}[Auxiliary-bath adjustment for Matsubara pole modes]\label{rem:polemodes}
In Proposition~\ref{prop:auxiliary} (\eqref{eq:GR}--\eqref{eq:GM} and its $p$-fold generalization), $W_m$ and $n_m$ enter only through the products $A_m=W_m(1-n_m)$ and $B_m=W_m n_m$. A Matsubara pole mode $\omega_j=-i\nu_j$ ($e^{\beta\omega_j}=-1$) of Proposition~\ref{prop:gaussian_poly}(b) is realized cleanly as the exact limit $\omega_\delta=-i\nu_j+\delta$, $W_\delta=-c_j\beta\delta$ ($\delta\to0$), which yields $A_j=-c_j$ and $B_j=+c_j$. Substituting $(A_j,B_j)=(-c_j,+c_j)$ into~\eqref{eq:GR}--\eqref{eq:GM} replaces $W_j[(1-n_j)d_++n_j d_-]$ by $-c_j(d_+-d_-)$ in $\GR(s)$ (and $-c_j\sum_{k=1}^p(D_{k+}-D_{k-})$ on $p$ folds, independent of $\theta_\cC$ since $g_\beta+g_0=1$ has zero residue) and $iW_j(1-n_j)f_j^\dagger d_+$ by $-ic_j f_j^\dagger d_+$ in $\GM$. Conservation $\dbra{1,0}\GR(s)=0$ and the Wick-contraction proof of Proposition~\ref{prop:auxiliary} hold verbatim on all four contour blocks.
\end{remark}

\paragraph{Folded order.} Order the contour points as follows: imaginary time first, then \emph{physical} time $s$, regardless of the branch (Figure~\ref{fig:overview}a). Write $x\succ x'$ when $x$ is later in this order. For real points with $s>s'$, contour order is decided by $x'$ and the fold of $x$ alone:
\begin{equation}\label{eq:branch}
  \theta_\cC(x,x')=
  \begin{cases}1,&\text{$x$ is on a later fold than $x'$, or on the same fold with $x'$ on the forward branch,}\\0,&\text{otherwise,}\end{cases}
\end{equation}
because the last operator in physical time can be moved across the turning point. Real points always follow imaginary ones. In~\eqref{eq:Delta} the factor $\theta_\cC-n$ equals $1-n=g_\beta$ or $-n=-g_0$, and multiplying by the imaginary-time part of $e^{-i\omega(z-z')}$ gives $\pm g_u$ with $u\in[0,\beta]$. Hence
\begin{equation}\label{eq:blocks}
  \Delta_{\mathrm{hyb}}(x,x')=\pm J(s,u)\quad(x\succ x'),\qquad\Delta_{\mathrm{hyb}}(x,x')=\pm J(s,u)^\dagger\quad(x\prec x'),
\end{equation}
where $s\ge0$ is the difference of physical times. Replacing $\int\frac{d\omega}\pi\Gamma(\omega)(\cdots)$ by $\sum_mW_m(\cdots)$ for $x\succ x'$ and by its adjoint for $x\prec x'$ defines a kernel $\tilde\Delta_{\mathrm{hyb}}$ with $\norm{\tilde\Delta_{\mathrm{hyb}}-\Delta_{\mathrm{hyb}}}_{\infty}\le\epsilon$ on the \emph{entire} contour. This holds for any $\epsilon$-quadrature. We set $\tilde K=\lambda\tilde\Delta_{\mathrm{hyb}}\overline\lambda$.

\begin{remark}[The order matters]
Along the contour itself, forward branch and then backward branch, the block between the branches depends only on $s-s'$, for all $s,s'\in[0,t]$. Its numerical rank is the time--bandwidth product $\approx Dt/\pi$. For a box bath at $\beta D=10$, $Dt=400$, and singular values counted above $10^{-6}$ times the matrix size times the largest entry, the rank is $129$ in contour order. Across the whole folded cut, with both branches and the imaginary leg, it is $15$. In contour order the construction below would need dimension $2^{\Theta(Dt)}$.
\end{remark}

\subsection{The auxiliary bath}\label{sec:auxiliary}

The kernel $\tilde K$ is a sum of exponentials in folded order, and such a kernel is generated by fermionic modes that start and end in their \emph{vacuum}. We write the result for $p=1$ and one channel. With several channels the modes carry the channel index of the operator they emit, and $W_m$ is a matrix: $f_{m\alpha}^\dagger$ is sourced by $\sum_{\alpha'}W_{m,\alpha\alpha'}d_{\alpha'}$ and $g_{m\alpha'}^\dagger$ by $\sum_\alpha\overline W_{\!m,\alpha'\alpha}d_\alpha^\dagger$.

Let $\mathcal V=\mathcal B(\mathcal H_{\mathrm{imp}})\otimes\mathcal F$, where $\mathcal F$ is the Fock space of $2M$ auxiliary modes $f_m,g_m$. The two branches act on an impurity operator $X$ from the left and from the right,
\begin{equation}
  d_+X=dX,\qquad d_-X=\cP(Xd),\qquad\cP(X)=(-1)^FX(-1)^F,
\end{equation}
and likewise for $d^\dagger$. The twist $\cP$ makes $d_\pm,d^\dagger_\pm$ anticommute across branches, and the auxiliary modes are taken to anticommute with them. With $n_m=n(\omega_m)$ define
\begin{align}
  \GR(s)&=-i\bigl[\Himp(s),\,\cdot\,\bigr]
  +\sum_m\Bigl\{-i\omega_mf_m^\dagger f_m+\lambda(d_+^\dagger-d_-^\dagger)f_m-\overline\lambda W_mf_m^\dagger\bigl[(1-n_m)d_++n_md_-\bigr]\Bigr\}\nonumber\\
  &\hspace{24mm}+\sum_m\Bigl\{\,i\bar\omega_mg_m^\dagger g_m+\overline\lambda(d_+-d_-)g_m-\lambda\overline W_{\!m}g_m^\dagger\bigl[\bar n_md^\dagger_++(1-\bar n_m)d^\dagger_-\bigr]\Bigr\},\label{eq:GR}\\
  \GM&=-\Himp
  +\sum_m\Bigl\{-\omega_mf_m^\dagger f_m-i\,d_+^\dagger f_m+iW_m(1-n_m)f_m^\dagger d_+\Bigr\}\nonumber\\
  &\hspace{24mm}+\sum_m\Bigl\{\,\bar\omega_mg_m^\dagger g_m-i\,d_+g_m+i\overline W_{\!m}\bar n_mg_m^\dagger d_+^\dagger\Bigr\},\label{eq:GM}
\end{align}
where $\lambda=\lambda(s)$ and $\Himp$ in $\GM$ acts from the left. Let $\dket{1,0}$ be the impurity identity times the auxiliary vacuum, with pairing $\dbra{1,0}Y\rangle\!\rangle=\Tr\langle0|Y$.

\begin{proposition}[Exact auxiliary representation]\label{prop:auxiliary}
The correlator with kernel $\tilde K$ is
\begin{equation}\label{eq:algorithm}
  \boxed{\;\tilde C_{AB}(t)=\frac{\dbra{1,0}A\,e^{t\GR}\,B\,e^{\beta\GM}\dket{1,0}}{\dbra{1,0}e^{\beta\GM}\dket{1,0}}\;}
\end{equation}
with $A$, $B$ acting from the left. With a drive, the ordered exponential $\cT e^{\int_0^t\GR(s)ds}$ replaces $e^{t\GR}$, and further operators are inserted at their times. Moreover $\dbra{1,0}\GR(s)=0$, so the denominator is conserved in real time.
\end{proposition}
\begin{proof}
Expand the exponentials in the auxiliary couplings and take the vacuum expectation value. Wick's theorem applies with the single contraction $\langle0|f_m(x)f_m^\dagger(x')|0\rangle=e^{-i\omega_m(z-z')}$ for $x\succ x'$ and zero otherwise, so the modes $f_m$ contribute
\begin{equation}
  \exp\Bigl(-\sum_m\iint_{x\succ x'}\!d^\dagger(x)\,\lambda(x)W_me^{-i\omega_m(z-z')}\bigl[\theta_\cC(x,x')-n_m\bigr]\overline\lambda(x')d(x')\,dz\,dz'\Bigr).
\end{equation}
The coefficients in~\eqref{eq:GR} are those of~\eqref{eq:branch} with $dz=\pm ds$ on the two branches, and those in~\eqref{eq:GM} have $dz=-i\,d\tau$. The $g_m$ give the part $x\prec x'$ in the same way. Products of $d_\pm$ in folded order equal contour-ordered products under the trace: both change sign when two odd insertions are exchanged, and they agree when all are in order. This is~\eqref{eq:functional} with $K=\tilde K$. Finally $\Tr\bigl[(d_+^\dagger-d_-^\dagger)X\bigr]=\Tr(d^\dagger X)-\Tr(Xd^\dagger)=0$, similarly for $d$, and $\langle0|f_m^\dagger=\langle0|g_m^\dagger=0$.
\end{proof}

For real $\omega_m$ and $W_m\ge0$, \eqref{eq:algorithm} is an exact thermofield representation of a discrete bath. Lemma~\ref{lem:quadrature} says that $O\bigl(\log^2(1/\epsilon)\bigr)$ \emph{complex} energies replace a continuum. The generators are non-Hermitian and need not be of Lindblad form; Lemma~\ref{lem:stability} is what makes this harmless. The numbers $1-n_m$ in~\eqref{eq:GM} are where the thermal correlations between impurity and bath enter. The time-slice version of the vacuum identity, $\langle0|T_N\cdots T_1|0\rangle=\exp\bigl(-\sum_{b<a}\bar x_a\alpha_a\lambda^{a-b}\beta_by_b\bigr)$ in a Grassmann algebra with $T_a=\lambda^{f^\dagger f}e^{-\beta_af^\dagger y_a}e^{\alpha_a\bar x_af}$, has an elementary proof by induction on $N$, which we verified in Lean.

\paragraph{Several folds and sign conventions.} On $p$ folds the impurity space is $\mathcal B(\mathcal H_{\mathrm{imp}})^{\otimes p}\cong\mathcal H_{\mathrm{imp}}^{\otimes2p}$, with one operator copy per fold $j\in\{1,\dots,p\}$. Let $\cP_k(X_k)=(-1)^FX_k(-1)^F$ be the super-parity on fold $k$. On fold $j$, define $d_{j+}X_j=dX_j$ and $d_{j-}X_j=\cP_j(X_jd)$ as for $p=1$, and dress them with a Jordan--Wigner fold-parity string
\begin{equation}
  D_{j\pm}:=\Bigl(\prod_{k=1}^{j-1}\cP_k\Bigr)d_{j\pm},
\end{equation}
and similarly $D^\dagger_{j\pm}$, while dressing all $2pM$ auxiliary modes $f^{(j)}_m,g^{(j)}_m$ by the total impurity super-parity $\cP_{\mathrm{tot}}=\prod_{k=1}^p\cP_k$; all $D_{j\pm},D^\dagger_{j\pm},f^{(j)}_m,g^{(j)}_m$ then mutually anticommute across folds and branches. At $s=0$ (before imaginary-time evolution) the $p$ folds are joined cyclically by $\dket{\mathrm{init}}=\sum_{a_1,\dots,a_p}\lvert a_1\rangle\langle a_2\rvert\otimes\cdots\otimes\lvert a_p\rangle\langle a_1\rvert\otimes\lvert0\rangle$, and at $s=t$ each fold closes independently via $\dbra{\mathrm{end}}=\dbra{1}^{\otimes p}\otimes\langle0\rvert$. By~\eqref{eq:branch}, $\theta_\cC(x,x')$ depends on $x$ through its fold $j$ alone: on the real-time legs, $f^{(j)}_m$ is emitted by $\lambda(D^\dagger_{j+}-D^\dagger_{j-})$ and sourced by $-\overline\lambda W_m\bigl(f^{(j)}_m\bigr)^\dagger\sum_{k=1}^p\bigl[(\theta_{j,k+}-n_m)D_{k+}-(\theta_{j,k-}-n_m)D_{k-}\bigr]$ (where $\theta_{j,k+}=\mathbf 1_{k\le j}$ and $\theta_{j,k-}=\mathbf 1_{k<j}$), while $g^{(j)}_m$ is emitted by $\overline\lambda(D_{j+}-D_{j-})$ and sourced by $-\lambda\overline W_{\!m}\bigl(g^{(j)}_m\bigr)^\dagger\sum_{k=1}^p\bigl[(\bar n_m-\tilde\theta_{k+,j})D^\dagger_{k+}+(\tilde\theta_{k-,j}-\bar n_m)D^\dagger_{k-}\bigr]$ (where $\tilde\theta_{k+,j}=\mathbf 1_{k>j}$ and $\tilde\theta_{k-,j}=\mathbf 1_{k\ge j}$), with $\dbra{\mathrm{end}}\GR(s)=0$ identically. On the imaginary leg, $\GM$ acts on fold~$1$ from the left ($-\Himp$ on fold~$1$), sources all $p$ modes with $iW_m(1-n_m)\sum_j\bigl(f^{(j)}_m\bigr)^\dagger D_{1+}$ and $i\overline W_{\!m}\bar n_m\sum_j\bigl(g^{(j)}_m\bigr)^\dagger D^\dagger_{1+}$, and emits only $f^{(1)}_m$ and $g^{(1)}_m$ via $-iD^\dagger_{1+}f^{(1)}_m-iD_{1+}g^{(1)}_m$. Finally, because the dressed operators $D_{j\pm}$ anticommute across folds, inserting odd external operators $O_r$ in folded physical-time order yields the contour-ordered correlator~\eqref{eq:functional} up to the sign of the permutation that brings the odd external insertions from folded order into contour order $\cT_\cC$.

\begin{proof}[Proof of Proposition~\ref{prop:modes}]
\emph{Drive.} Replace $\Himp(s)$ by a piecewise constant function. The exact correlator contains $2p$ propagators of length $t$, so by Duhamel's formula it changes by at most $2pt\sup_s\norm{\delta\Himp(s)}\le\delta/4$ when the number of pieces is $\poly(p,L_\cC,\ell_{\mathrm d},1/\delta)$. Replacing $\lambda$ in the same way changes $K$ by at most $2\sup_s\abs{\delta\lambda}\,\norm{\Delta_{\mathrm{hyb}}}_1\le\delta/32$ in $\norm\cdot_1$, again with $\poly(p,L_\cC,\Norb,\ell_{\mathrm d},C_Q,1/\delta)$ pieces.

\emph{Kernel.} The quadrature changes $K$ by at most $(2\Norb)^2 L_\cC^2\epsilon=\delta/32$. So $\norm{\delta K}_1\le\delta/16$ in total, and Lemma~\ref{lem:stability} bounds the resulting error by $\delta/4$.

\emph{Linear algebra.} The space $\mathcal V$ has dimension
\begin{equation}
  \dimp^{2p}\,2^{\,2p\cdot2\Norb\cdot M}=16^{\,p\Norb(M+1)} .
\end{equation}
The generators are constant on each piece and sparse, and their norm $G_*$ is polynomial in $p$, $C_Q$, $\Norb$, and $\Limp$. We evaluate~\eqref{eq:algorithm} by truncated Taylor series in $O(L_\cC G_*+1)$ steps per piece. Intermediate vectors grow by at most $e^{L_\cC G_*}$ and, by~\eqref{eq:Zlower} and the proof of Lemma~\ref{lem:stability}, the denominator is at least $\frac23\dimp e^{-\beta\Limp}$. So $\poly\bigl(L_\cC,G_*,\Limp,\log(1/\delta)\bigr)$ bits suffice for the remaining error $\delta/2$.
\end{proof}

Discretizing the drive \emph{before} introducing the auxiliary bath matters: the true evolution is unitary and turns a small error into a small error, while $e^{t\GR}$ need not be bounded uniformly in $t$.

\begin{proof}[Proof of Theorem~\ref{thm:continuous}]
Apply Lemma~\ref{lem:quadrature} with $\epsilon=\delta/(128\Norb^2 L_\cC^2)$. This gives $M=O\bigl(\log^2(\Norb L_\cC/\delta)\bigr)$ nodes, and $M=O\bigl(\bigl[\log(2+\beta D)+\log\log(\Norb L_\cC/\delta)\bigr]\log(\Norb L_\cC/\delta)\bigr)$ in the analytic case, uniformly in $t$. They satisfy $\abs{\omega_m}=O(R)=\poly(\Norb L_\cC/\delta)$, and $\abs{n(\omega_m)}\le2$ by the bound on $g_0$. Since also $\sum_m\norm{W_m}=O(1)$, we have $C_Q=\poly(\Norb L_\cC/\delta)$. The nodes and weights are explicit and are computed with the input routine for $\Gamma$. Insert $M$ into~\eqref{eq:modes}.
\end{proof}

\subsection{Driven baths}\label{sec:driven}

Theorem~\ref{thm:continuous} allows drives of the impurity and of its couplings but not of the bath. The same argument covers drives of the bath that commute at different times. Label the bath levels by a real parameter $x$, an energy or a momentum, with density $\Gamma(x)$, and let level $x$ have energy $\varepsilon_x(s)$ at time $s$, so that $\Hbath(s)=\int dx\,\varepsilon_x(s)\,c_x^\dagger c_x$ and $\Phi_x(s)=\int_0^s\varepsilon_x(u)\,du$. The system starts in the thermal state of $H(0)$. In place of $J(s-s',u)$ the kernel then contains
\begin{equation}\label{eq:drivenfamily}
  J(s,s',u)=\int\frac{dx}\pi\,\Gamma(x)\,g_u\bigl(\varepsilon_x(0)\bigr)\,e^{-i[\Phi_x(s)-\Phi_x(s')]},\qquad 0\le s'\le s\le t,\ 0\le u\le\beta ,
\end{equation}
and an $\epsilon$-quadrature consists of complex nodes $x_m$ and weights $W_m$ that approximate~\eqref{eq:drivenfamily} by $\sum_mW_m\,g_u\bigl(\varepsilon_{x_m}(0)\bigr)\,e^{-i[\Phi_{x_m}(s)-\Phi_{x_m}(s')]}$ to $\epsilon$, uniformly in $s'\le s$ and $u$.

The results of Sections~\ref{sec:complexity}--\ref{sec:auxiliary} carry over. The proof of Lemma~\ref{lem:stability} uses only that the exact evolution is unitary and starts in the thermal state of $H(0)$, so it holds verbatim. Proposition~\ref{prop:auxiliary} holds with $\omega_m$ in~\eqref{eq:GR} replaced by $\omega_m(s)=\varepsilon_{x_m}(s)$, while $\GM$ and $n_m$ keep $\omega_m=\varepsilon_{x_m}(0)$: on the real legs the contraction of $f_m$ becomes $e^{-i[\Phi_{x_m}(s)-\Phi_{x_m}(s')]}$, and the rest of the proof is unchanged. In Proposition~\ref{prop:modes} the drive of the levels is discretized together with that of the impurity, before the auxiliary bath is introduced. Freezing the levels in the Hamiltonian costs an error that grows with the number of levels; freezing them in the kernel does not, since with $N$ pieces the levels move by at most $\ell_{\mathrm b}t/N$ and the phases by at most $\ell_{\mathrm b}t^2/N$. By Lemma~\ref{lem:stability} the error is then $O(L_\cC^2\ell_{\mathrm b}t^2/N)$, uniformly in the bath. With these changes~\eqref{eq:modes} bounds the cost by the number of nodes of a quadrature of~\eqref{eq:drivenfamily}. For a continuous bath the correlator is the limit over discrete baths whose driven kernels converge to~\eqref{eq:drivenfamily}; such baths exist, by cells in $x$, if $\varepsilon_x(s)$ is continuous in $x$ outside a finite set and Lipschitz in $s$, and the limit does not depend on the choice by Lemma~\ref{lem:stability}.

\begin{proposition}[Driven baths]\label{prop:driven}
Let $L_\cC$, $\delta$, $\Himp(s)$, and $\lambda(s)$ be as in Theorem~\ref{thm:continuous}, and let the drives of the bath below have Lipschitz constant at most $\ell_{\mathrm b}$.
\begin{enumerate}
  \item[\emph{(a)}] \emph{Rescaled bands.} If $\Gamma$ is sectorial and $\varepsilon_x(s)=\alpha(s)x+\mu(s)$ with $\alpha(0)=1$, $\mu(0)=0$, $0\le\alpha\le\ell_{\mathrm b}$, and $\abs\mu\le\ell_{\mathrm b}$, the cost is that of Theorem~\ref{thm:continuous}, times $\poly(\ell_{\mathrm b})$ of a degree that depends on the constants of $\Gamma$.
  \item[\emph{(b)}] \emph{Finitely many coupling shapes.} If $B_\alpha$ in~\eqref{eq:drive} is replaced by $\sum_{r=1}^R\lambda_{\alpha r}(s)B_{\alpha r}$ with $\abs{\lambda_{\alpha r}}\le1$, and the $2R\Norb$ operators $B_{\alpha r}$ have a sectorial joint density, the cost is
  \begin{equation*}
    2^{\,O\left(pR\Norb\log^2\frac{R\Norb L_\cC}\delta\right)}\poly(\Limp,\ell_{\mathrm d},\ell_{\mathrm b}).
  \end{equation*}
  \item[\emph{(c)}] \emph{Periodically driven bands.} Let $x=k\in[-\pi,\pi]$ be a momentum and $\varepsilon_k(s)=\bar\varepsilon_k+\tilde\varepsilon_k(s)$, with $\psi_k(s)=\int_0^s\tilde\varepsilon_k(u)\,du$. Let $\cS\ni\pm\pi$ be a finite set and $d(x)=\dist(x,\cS)$. Suppose that on each component of $(-\pi,\pi)\setminus\cS$ the functions $\Gamma$, $\varepsilon_k(0)$, $\bar\varepsilon_k$, and $\psi_k(s)$ extend analytically to $\abs{\operatorname{Im}k}<\sigma d(\operatorname{Re}k)$, with $\Gamma$ bounded as in Definition~\ref{def:sectorial}, $\abs{\operatorname{Im}\varepsilon_k(0)}\le\abs{\operatorname{Re}\varepsilon_k(0)}$, $\operatorname{Im}\bar\varepsilon_k\le0$ on one of the two halves $\pm\operatorname{Im}k\ge0$, and $\abs{\partial_k\psi_k(s)}\le D_{\mathrm{osc}}$ for all $s\in[0,t]$, and that $\varepsilon_k(s)$ is bounded and, in $s$, $\ell_{\mathrm b}$-Lipschitz on these sectors. Then~\eqref{eq:drivenfamily} has an $\epsilon$-quadrature with $M=O\bigl((1+D_{\mathrm{osc}})\log^2(1/\epsilon)\bigr)$ nodes, uniformly in $t$, and the cost is
  \begin{equation}\label{eq:floquetcost}
    2^{\,O\left(p\Norb(1+D_{\mathrm{osc}})\log^2\frac{\Norb L_\cC}\delta\right)}\poly(\Limp,\ell_{\mathrm d},\ell_{\mathrm b}).
  \end{equation}
\end{enumerate}
The implied constants depend on the class parameters of $\Gamma$, and in (c) on those of $\varepsilon$.
\end{proposition}

For example, a band $\varepsilon_k(s)=-2\cos\bigl(k-A\sin(\Omega s)\bigr)$ in an oscillating field (Peierls substitution, energies in units of the hopping) has the period average $\bar\varepsilon_k=-2J_0(A)\cos k$, where $J_0(A)$, the period average of $\cos\bigl(A\sin(\Omega s)\bigr)$, is the Bessel function. Then $\psi_k$ is periodic in $s$, and with $\cS=\{0,\pm\frac\pi2,\pm\pi\}$ and $\sigma\le\frac14$ the hypotheses of (c) hold with $D_{\mathrm{osc}}=48\pi/\Omega$, independently of $t$ and $A$. This includes the inverted band $J_0(A)<0$ and the flat band $J_0(A)=0$, for which $\bar\varepsilon$ is constant and the condition on $\operatorname{Im}\bar\varepsilon$ holds trivially. So for any fixed drive frequency the cost stays quasipolynomial in $t$, $\beta$, and $1/\delta$.

\begin{proof}
\emph{(a)} Here $\Phi_x(s)-\Phi_x(s')=x\,\bigl(\tau(s)-\tau(s')\bigr)+\varphi(s)-\varphi(s')$ with $\tau=\int_0^s\alpha$ and $\varphi=\int_0^s\mu$. The phase $e^{-i\varphi(s)}$ does not depend on $x$, so it multiplies $\lambda(s)$; this is a bias, as in~\eqref{eq:drive}, and raises $\ell_{\mathrm d}$ by at most $\ell_{\mathrm b}$. Since $\varepsilon_x(0)=x$, what remains is $J\bigl(\tau(s)-\tau(s'),u\bigr)$ with $\tau(s)-\tau(s')\ge0$. (A shift $\mu(0)\ne0$ would move the zero of the initial energies away from $\cS$, so that the thermal factor is no longer bounded on the sectors.) The quadrature of Lemma~\ref{lem:quadrature} is valid for all $s\ge0$, so it applies unchanged, with auxiliary frequencies $\alpha(s)\omega_m$. To discretize $\alpha$, replace it on each piece by its value at the left end, which keeps $\alpha(0)$. Splitting~\eqref{eq:family} at $\abs\omega=R$ gives $\abs{J(s,u)-J(s',u)}\le C(R\abs{s-s'}+R^{-a})$, so $\abs{\alpha-\tilde\alpha}\le\eta$ changes the kernel by $O\bigl((\eta t)^{a/(1+a)}\bigr)$, and $\poly(L_\cC,\ell_{\mathrm b},1/\delta)$ pieces suffice, with degree $O(1+1/a)$.

\emph{(b)} Treat the pairs $(\alpha,r)$ as $2R\Norb$ channels with coupling operators $d_\alpha$ and amplitudes $\lambda_{\alpha r}(s)$, equal to $\lambda_{\alpha r}(0)$ on the imaginary leg, so that the bath occupations do not follow the drive. Lemma~\ref{lem:stability} then needs the kernels to be close for every pair of times $s'\le s$, with the amplitudes at $s$ and at $s'$; this follows from closeness of the kernels of the joint density. Lemma~\ref{lem:stability} and Proposition~\ref{prop:auxiliary} use the coupling operators only through $d_\pm$ and $d_\pm^\dagger$, so channels may share them. Lemma~\ref{lem:quadrature} for the joint density gives weights $W_m$ of size $2R\Norb$; the stability error per entry grows by $R^2$, so $\epsilon$ shrinks by that factor, and Proposition~\ref{prop:modes} counts $2R\Norb M$ auxiliary modes of each kind per fold. If $\lambda_{\alpha r}(s)=\nu_\alpha(s)\mu_{\alpha r}$ with constant $\mu$, the bath couples through $\sum_r\mu_{\alpha r}B_{\alpha r}$, whose density $\Lambda_\mu\Gamma\Lambda_\mu^\dagger$, with $\Lambda_\mu$ the $2\Norb\times2R\Norb$ matrix of the $\mu_{\alpha r}$, is sectorial with $2\Norb$ channels, and $R$ drops out of the exponent.

\emph{(c)} The band is bounded, so the drive is discretized as in (a) without a cutoff. Write $\Phi_k(s)-\Phi_k(s')=\bar\varepsilon_k(s-s')+\psi_k(s)-\psi_k(s')$ and let $\sigma'=\min\bigl(\sigma,1/(2\pi D_{\mathrm{osc}})\bigr)$. On each component move the contour to $k(x)=x\mp\frac{i\sigma'}2d(x)$, on the half where $\operatorname{Im}\bar\varepsilon_k\le0$. There $\abs{e^{-i\bar\varepsilon_k(s-s')}}\le1$ for $s\ge s'$, and $\bigabs{g_u\bigl(\varepsilon_k(0)\bigr)}\le2$ by the proof of Lemma~\ref{lem:quadrature}, whose condition $\abs{\operatorname{Im}\omega}\le\abs{\operatorname{Re}\omega}$ is symmetric between the two half planes. Since $\psi_k(s)$ is real for real $k$, $\abs{\operatorname{Im}\psi_k(s)}\le D_{\mathrm{osc}}\abs{\operatorname{Im}k}\le\frac12$ for $\abs{\operatorname{Im}k}\le\sigma'd(\operatorname{Re}k)$, as $d\le\pi$. So the integrand is bounded uniformly in $s'\le s$ and $u$ on the half sector of opening $\sigma'$. The dyadic panels of Lemma~\ref{lem:quadrature} are focal segments of Bernstein ellipses in this half sector with $\log\rho=\Theta(\sigma')$, so $O\bigl(\log(1/\epsilon)/\sigma'\bigr)$ Gauss--Legendre points per panel and $O\bigl(\log(1/\epsilon)\bigr)$ panels suffice. Since $1/\sigma'=O(1+D_{\mathrm{osc}})$, this gives $M$, and~\eqref{eq:modes} gives~\eqref{eq:floquetcost}; the frequencies $\varepsilon_{k_m}(s)$ at the complex nodes are bounded on the band and are inputs to the program.
\end{proof}

Drives that do not commute at different times, such as time-dependent hopping along a bath chain~\cite{Jiang2026}, are not covered: the bath correlations are then no longer integrals over fixed levels.

\subsection{Baths that start in their vacuum}\label{sec:vacuum}

If the bath starts in its vacuum, as after a quench or once the ground state has been moved into it (Section~\ref{sec:correlated}), the contour has no imaginary leg, and the same exchange works with the vacuum correlations of the bath. We state it for a general impurity with several coupling operators, as Section~\ref{sec:gapped} needs. The auxiliary modes need not be physical, because the exchange is controlled by a zero-temperature analogue of Lemma~\ref{lem:stability}.

\paragraph{Channels.} Let $b_p=c_p$ for $\varepsilon_p>0$ and $b_p=c_p^\dagger$ for $\varepsilon_p<0$, so that $b_p$ annihilates a particle or a hole. Up to a constant, which we drop, $\Hbath=\sum_p\abs{\varepsilon_p}b_p^\dagger b_p$, and the vacuum $\Omega$ of the $b_p$ is the ground state of the bath. With $b(f)=\sum_pf(p)\,b_p$,
\begin{equation}\label{eq:quenchhyb}
  \Hhyb=\sum_c\bigl(O_c^\dagger\,b(f_c)+b(f_c)^\dagger O_c\bigr)
\end{equation}
with $n=4\Norb$ channels, a particle channel $\alpha$ and a hole channel $\bar\alpha$ for each spin-orbital: $O_\alpha=d_\alpha$ and $f_\alpha(p)=V_{\alpha p}$ for $\varepsilon_p>0$, $O_{\bar\alpha}=-d_\alpha^\dagger$ and $f_{\bar\alpha}(p)=\overline V_{\!\alpha p}$ for $\varepsilon_p<0$, and $f_c(p)=0$ otherwise. The bath enters only through the vacuum correlations
\begin{equation}\label{eq:quenchkernel}
  K_{cc'}(s)=\langle\Omega|\,b(f_c)\,e^{-i\Hbath s}\,b(f_{c'})^\dagger|\Omega\rangle=\sum_pf_c(p)\overline{f_{c'}(p)}\,e^{-i\abs{\varepsilon_p}s}.
\end{equation}
They vanish between particle and hole channels, and $K_{\alpha\alpha'}(s)=\int_0^\infty\frac{d\omega}\pi\Gamma_{\alpha\alpha'}(\omega)e^{-i\omega s}$, and $K_{\bar\alpha\bar\alpha'}(s)=\int_{-\infty}^0\frac{d\omega}\pi\Gamma_{\alpha'\alpha}(\omega)e^{i\omega s}$. A continuous bath has $2\Norb$ modes $b_\beta(\omega)$ at each energy, and the same formulas hold with $f_\alpha(\omega,\beta)=\pi^{-1/2}\Gamma^{1/2}_{\alpha\beta}(\omega)$ for $\omega>0$ and $f_{\bar\alpha}(\omega,\beta)=\pi^{-1/2}\overline{\Gamma^{1/2}_{\alpha\beta}(\omega)}$ for $\omega<0$. For a continuous bath $v=\sum_\alpha\bigl(\int\Gamma_{\alpha\alpha}\,d\omega/\pi\bigr)^{1/2}$, so $\norm\Hhyb\le v$ as for discrete baths (Section~\ref{sec:tails}).

\paragraph{Exchange.} We use~\eqref{eq:quenchhyb} for a more general impurity: a finite-dimensional system with a parity, an even Hermitian $\Himp(s)$, and odd operators $O_c(s)$ of norm at most $1$, all piecewise constant in $s$. On some pieces the bath energies may be switched off, that is, $\Hbath$ is dropped there. The system starts in $\sigma\otimes\lvert\Omega\rangle\langle\Omega\rvert$ with a density matrix $\sigma$, and a \emph{correlator} is the trace after a sequence of evolutions and of multiplications, from the left or from the right, with impurity operators of definite parity and norm at most $1$. Let $T$ be the total duration.

\begin{lemma}[Exchange after a quench]\label{lem:exchange}
Let $\tilde K_{cc'}(s)=\sum_{m=1}^{M'}x_{cm}y_{c'm}e^{-iz_ms}$ with $\operatorname{Im}z_m<0$ satisfy $\abs{\tilde K_{cc'}(s)-K_{cc'}(s)}\le\eta$ for all $c,c'$ and $0\le s\le T$. Then every correlator differs by at most $e^{\eta(4nT)^2}-1$ from the same correlator of the impurity coupled to $2M'$ auxiliary modes, started and ended in their vacuum, with the generator
\begin{align}
  \mathcal G(s)=-i\bigl[\Himp(s),\,\cdot\,\bigr]&+\sum_m\Bigl\{-i\nu z_mf_m^\dagger f_m+\sum_c\bigl[x_{cm}(O_{c+}^\dagger-O_{c-}^\dagger)f_m-y_{cm}f_m^\dagger O_{c+}\bigr]\Bigr\}\nonumber\\
  &+\sum_m\Bigl\{\,i\nu\bar z_mg_m^\dagger g_m+\sum_c\bigl[\bar x_{cm}(O_{c+}-O_{c-})g_m-\bar y_{cm}g_m^\dagger O_{c-}^\dagger\bigr]\Bigr\}\label{eq:quenchgen}
\end{align}
in the notation of Proposition~\ref{prop:auxiliary}, where $\nu(s)=1$ if the bath energies are on and $\nu(s)=0$ otherwise.
\end{lemma}
\begin{proof}
First let the bath be discrete. Integrating it out gives~\eqref{eq:functional} on the contour from $0$ to $T$ and back, with the kernel built from $K_{cc'}$ and without a denominator, because the bath starts in its vacuum and $\Tr\sigma=1$. On pieces with the bath energies off, the kernel is evaluated at the time elapsed with them on. Expand around the exact kernel as in~\eqref{eq:expansion}. Every term is a correlator of the true, unitary dynamics with further contractions $O_c$, $O_c^\dagger$ inserted, so its modulus is at most $1$. The kernel changes by at most $\eta$ between any two of the $2n$ insertion operators at any two points of a contour of length $2T$, so $\norm{\delta K}_1\le\eta(4nT)^2$ and the correlator changes by at most $e^{\eta(4nT)^2}-1$. The auxiliary modes generate the kernel built from $\tilde K$ exactly, by the proof of Proposition~\ref{prop:auxiliary} with $p=1$, $n_m=0$, and the imaginary leg replaced by $\sigma$: at zero temperature only the forward branch sources the $f_m$ and only the backward branch sources the $g_m$. A continuous bath is a limit of discrete ones, the propagators converge strongly, and the bound passes to the limit.
\end{proof}

\paragraph{One quadrature for all channels.} We need the kernels also for channels whose coupling functions carry a \emph{multiplier}, $f_c(p)\varphi_c(\abs{\varepsilon_p})$, where $\varphi_c$ is holomorphic and bounded by $B\ge1$ on the sector $\Sigma=\{z:\abs{\operatorname{Im}z}<\operatorname{Re}z\}$.

\begin{lemma}[Quadrature for a quench]\label{lem:quenchrule}
Let $\Gamma$ be sectorial and $0<\epsilon<\frac12$. There are $M=O\bigl(\log^2(1/\epsilon)\bigr)$ nodes $z_m$ with $\operatorname{Im}z_m<0$ and $\operatorname{Re}z_m\ne0$, and explicit coefficients, such that for all multipliers bounded by $B$ the kernels of all channels are reproduced to $B^2\epsilon$ for all $s\ge0$ by sums $\sum_mW_{m,cc'}e^{-iz_m's}$, with $z_m'=z_m$ for the nodes with $\operatorname{Re}z_m>0$ in the particle channels and $z_m'=-\bar z_m$ for those with $\operatorname{Re}z_m<0$ in the hole channels. Each $W_{m,cc'}$ is a sum of $2\Norb$ products $x_{c,m\beta}\,y_{c',m\beta}$.
\end{lemma}
\begin{proof}
Take the nodes $z_m$ and weights $w_m$ of Lemma~\ref{lem:quadrature}. As $0\in\cS$ and $d(x)\le\abs x$, the deformed contour lies in $\Sigma\cup(-\Sigma)$, and its parts with $\operatorname{Re}\omega>0$ and $\operatorname{Re}\omega<0$ are unions of panels. The proof of Lemma~\ref{lem:quadrature} uses of the factor $g_u$ only that it is holomorphic and bounded by $2$ in the region of the contour. For particle channels $c=\alpha$, $c'=\alpha'$ the factor $\varphi_c(z)\overline{\varphi_{c'}(\bar z)}e^{-izs}$ is holomorphic on $\Sigma$ and bounded by $B^2$ on $\Sigma\cap\{\operatorname{Im}z\le0\}$, which contains the region of the contour, so
\begin{equation}
  W_{m,cc'}=\frac{w_m}\pi\,\varphi_c(z_m)\,\Gamma_{\alpha\alpha'}(z_m)\,\overline{\varphi_{c'}(\bar z_m)}
\end{equation}
over the nodes with $\operatorname{Re}z_m>0$ reproduces $K_{cc'}$ to $B^2\epsilon$. For hole channels,
\begin{equation}
  \overline{K_{cc'}(s)}=\int_{-\infty}^0\frac{d\omega}\pi\,\Gamma_{\alpha\alpha'}(\omega)\,\overline{\varphi_c(-\omega)}\,\varphi_{c'}(-\omega)\,e^{-i\omega s}
\end{equation}
is treated in the same way on $(-\Sigma)\cap\{\operatorname{Im}z\le0\}$, and complex conjugation gives the frequencies $-\bar z_m$. Finally write $\Gamma_{\alpha\alpha'}(z_m)=\sum_\beta\Gamma_{\alpha\beta}(z_m)\delta_{\beta\alpha'}$.
\end{proof}

So the exchange needs $2\Norb M$ auxiliary modes of each kind, one for each node and spin-orbital.

\subsection{Optimality of polylogarithmic mode compression}\label{sec:mode_lower_bound}

Lemma~\ref{lem:quadrature} achieves $M=O\bigl(\log^2(1/\epsilon)\bigr)$ complex frequencies for every sectorial bath uniformly in $t$ and $\beta$. For gapless zero-temperature baths, an elementary Cauchy--Hankel bound shows that no auxiliary-mode compression—even with arbitrary unconstrained complex frequencies or Jordan blocks—can improve this scaling.

\begin{proposition}[Mode lower bound for gapless $T=0$ baths]\label{prop:mode_lower_bound}
Let $\Gamma_{\mathrm{Lor}}(\omega)=D^2/(\omega^2+D^2)$ at $T=0$, so $K_{\mathrm{Lor}}^>(s)=\frac{1}{\pi}\int_0^\infty\Gamma_{\mathrm{Lor}}(\omega)e^{-i\omega s}\,d\omega$. Suppose $E_M(s)$ has bivariate Hankel rank at most $M$ (in particular, any $M$-term sum $\sum_{m=1}^M W_m e^{-i\omega_m s}$ with arbitrary $\omega_m\in\C$) and satisfies $\norm{K_{\mathrm{Lor}}^>-E_M}_{L^\infty([0,t])}\le\epsilon$. Then for every $b\in\bigl(0,\frac{t-1/D}{2}\bigr]$ with $b\epsilon<\frac{1}{4(1+e^{-1})}$,
\begin{equation}\label{eq:mode_lb}
  M+1 \ge \frac{1}{\sqrt2\,\pi^2}\,\ln(1+2Db)\,\ln\!\left(\frac{1}{4(1+e^{-1})b\epsilon}\right).
\end{equation}
Optimizing $b$ gives $M=\Omega\bigl(\min\{\ln(1+Dt),\ln(D/\epsilon)\}\cdot\ln(D/\epsilon)\bigr)$ (and in Theorem~\ref{thm:continuous}'s regime $\epsilon=\Theta(\delta/t^2)$, $M=\Omega(\ln(Dt)\ln(Dt/\delta))$). A matching lower bound holds for the $T=0$ box bath $\Gamma(\omega)=\mathbf{1}_{[-D,D]}(\omega)$ via $N$-fold boxcar smoothing.
\end{proposition}
\begin{proof}
First consider the positive Cauchy operator $(C_{[a,b]}g)(x)=\int_a^b (x+y)^{-1}g(y)\,dy$ on $L^2([a,b])$, with $L=\ln(b/a)$. The unitary $(Ug)(x)=x^{-1/2}g(\ln(x/a))$ conjugates $C_{[a,b]}$ to convolution on $L^2([0,L])$ with $k(w)=(2\cosh(w/2))^{-1}$, whose Fourier transform is $\hat k(\xi)=\pi/\cosh(\pi\xi)>0$. On the $n$-dimensional Dirichlet sine subspace $V_n=\operatorname{span}\{\sin(\pi j u/L)\}_{j=1}^n\subset H_0^1([0,L])$, zero-extension preserves $H^1(\R)$ with $\norm{f'}_2\le(\pi n/L)\norm f_2$; Markov's inequality at $\Xi=\sqrt2\,\pi n/L$ gives $\frac{1}{2\pi}\int_{\abs\xi\le\Xi}\abs{\hat f(\xi)}^2\,d\xi\ge\frac12\norm f_2^2$, hence $\langle f,T_L f\rangle\ge\frac{\pi}{2\cosh(\pi\Xi)}\norm f_2^2\ge\frac{\pi}{2}e^{-\sqrt2\pi^2 n/L}\norm f_2^2$, and Courant--Fischer gives $\lambda_n(C_{[a,b]})\ge\frac\pi2 e^{-\sqrt2\pi^2 n/\ln(b/a)}$.

Now apply the causal difference $(B_D f)(s)=e^{-1}f(s)-f(s+1/D)$, which preserves Hankel rank $\le M$ and has $\norm{B_D}_\infty\le 1+e^{-1}$. Its symbol $e^{-1}-e^{-i\omega/D}$ cancels the pole at $\omega=-iD$, so deforming $[0,\infty)$ to $-i[0,\infty)$ gives $-i\pi(B_D K_{\mathrm{Lor}}^>)(s)=\int_0^\infty\frac{D^2(e^{-\xi/D}-e^{-1})}{D^2-\xi^2}e^{-\xi s}\,d\xi$. Because $\frac{e^{-y}-e^{-1}}{1-y^2}\ge\frac12 e^{-y}$ for all $y\ge0$, we have $-i\pi B_D K_{\mathrm{Lor}}^>\succeq\frac12 C_{[1/(2D),\,b+1/(2D)]}$ on $L^2([0,b])$. Meanwhile $\norm{-i\pi B_D(K_{\mathrm{Lor}}^>-E_M)}_{L^2\to L^2}\le(1+e^{-1})\pi b\epsilon$, so Eckart--Young yields $\frac\pi4 e^{-\sqrt2\pi^2(M+1)/\ln(1+2Db)}\le(1+e^{-1})\pi b\epsilon$, proving~\eqref{eq:mode_lb}.
\end{proof}

\begin{remark}[Influence-functional MPS norm barrier and weak-coupling gapless regimes]\label{rem:ifmps}
Proposition~\ref{prop:mode_lower_bound} rules out beating $M=\Theta(\log^2)$ within Proposition~\ref{prop:modes}, whose cost is exponential in $M$. Leaving the auxiliary-mode manifold via a folded-order influence-functional MPS (IF-MPS) does reduce the $L^2$ bond dimension to polynomial: exponentially decaying Peschel parameters $\lambda_k\le Ce^{-\alpha k}$ with $\alpha=c/\ln(Dt)$ yield R\'enyi-$r$ entropy $S_r\le\frac{\pi^2}{24\alpha}(1+1/r)+O(1)$, and optimizing Verstraete--Cirac's truncation bound at $r=(1+\sqrt{48\alpha\ln(1/\epsilon_{\mathrm{MPS}})}/\pi)^{-1}$ gives $\chi(t,\epsilon_{\mathrm{MPS}})\le(Dt)^{O(1)}\epsilon_{\mathrm{MPS}}^{-O(1)}$. However, contracting an $L^2$-truncated IF-MPS against an arbitrary interacting impurity incurs the Cauchy--Schwarz factor $\norm{\ket{\mathcal I}}_2\norm{\ket{\mathcal W_X}}_2/\abs{Z_K}$, which grows as $\exp(\Theta(Dt))$—and even under arbitrary Grassmann rescaling $\eta\to\lambda\eta$, $\lambda^4 Dt+\lambda^{-2}t\ge\frac32(2)^{1/3}D^{1/3}t$ preserves an $\exp(\Theta(D^{1/3}t))$ barrier (realized explicitly at $K=0$ by perturbing $\ket{\mathcal I}$ along $\ket{\mathcal W_1}$). Overcoming this requires comb/diamond-norm control of the discarded Schmidt vectors rather than $L^2$ error. Separately, attaching a one-way creation counter to Proposition~\ref{prop:auxiliary} truncates the Dyson expansion at $K=O(\norm K_1+\log(1/\delta)/\log\log(1/\delta))$, yielding $\poly(L_\cC,1/\delta)$ time whenever $\norm K_1=O(\ell/\ln\ell)$ (e.g., weak-coupling gapless pseudogap baths) and $2^{O(\log\cdot\log\log)}$ whenever $\norm K_1=O(\ell)$.
\end{remark}

\section{Gapped baths at zero temperature}\label{sec:gapped}

In this section $H$ is time-independent and all bath levels satisfy $\Delta\le\abs\omega\le E$. Section~\ref{sec:tails} bounds the number of bath excitations at all times. Truncating it proves Theorem~\ref{thm:gapped} directly. For continuous baths a counter on the impurity records the truncation, and the bath is exchanged for a few auxiliary modes as in Section~\ref{sec:vacuum}, which proves Theorem~\ref{thm:quench} (Section~\ref{sec:damped}). The correlated ground state is prepared in a few ancilla modes and swapped into the bath (Section~\ref{sec:correlated}).

\subsection{Few excitations at all times}\label{sec:tails}

\paragraph{Notation.} In this section $\Delta$ is the bath gap and $K$ an integer cutoff, and $b_p$, $\Hbath=\sum_p\abs{\varepsilon_p}b_p^\dagger b_p$, and the bath vacuum $\Omega$ are as in Section~\ref{sec:vacuum}. With $N=\sum_pb_p^\dagger b_p$ we have $\Delta N\preceq\Hbath\preceq EN$. Let $\Pi_K$ project onto $N\ge K$. Impurity operators commute with $N$. The hybridization changes $N$ by $\pm1$, and $\norm\Hhyb\le v$ with $v$ as in Theorem~\ref{thm:gapped}, because $(d^\dagger b+b^\dagger d)^2$ is a projection for a normalized combination $b$ of the $c_p$. We shift $\Himp$ so that its lowest eigenvalue is $0$; then $0\preceq\Himp\preceq\Limp$ still holds. The product of a corresponding eigenvector with $\Omega$ has mean energy $0$, so $E_0\le0$. If $v=0$ the impurity decouples, so we take $v>0$.

A continuous bath is a limit of discrete ones. Its $\Hhyb$ is a limit in norm and $e^{-iHs}$ a strong limit, so $e^{-\lambda H}$ is a strong limit as well. We prove Lemma~\ref{lem:weighted} for finitely many modes. Its bounds do not depend on their number and pass to the limit. The other proofs of this subsection use only that lemma, $E_0\le0$, and conservation of energy, so they hold for both kinds of baths.

\begin{lemma}[Weighted propagators]\label{lem:weighted}
For all $\lambda\ge0$,
\begin{equation}
  \norm{e^{\lambda\Delta N}e^{-\lambda H}}\le\exp\Bigl(\frac v\Delta\sinh(\lambda\Delta)\Bigr),\qquad
  \norm{e^{\lambda H}e^{-\lambda EN}}\le\exp\Bigl(\lambda\Limp+\frac vE\sinh(\lambda E)\Bigr).
\end{equation}
\end{lemma}
\begin{proof}
Write $\Hhyb=V+V^\dagger$, where $V$ raises $N$ by $1$. Then $Y(\lambda)=e^{\lambda\Delta N}e^{-\lambda H}$ satisfies
\begin{equation}
  Y'=-\bigl(\Himp+\Hbath-\Delta N+e^{\lambda\Delta}V+e^{-\lambda\Delta}V^\dagger\bigr)Y .
\end{equation}
The Hermitian part of the bracket is $\Himp+(\Hbath-\Delta N)+\cosh(\lambda\Delta)\Hhyb\succeq-v\cosh(\lambda\Delta)$. So $\frac d{d\lambda}\norm{Y\phi}^2\le2v\cosh(\lambda\Delta)\norm{Y\phi}^2$ for every $\phi$, and integration gives the first bound. For the second let $Y(\lambda)=e^{-\lambda EN}e^{\lambda H}$, the adjoint of the operator in question. Now $Y'=(\Himp+\Hbath-EN+e^{-\lambda E}V+e^{\lambda E}V^\dagger)Y$, and the Hermitian part of the bracket is at most $\Limp+v\cosh(\lambda E)$.
\end{proof}

\begin{lemma}[Excitation tails]\label{lem:tails}
Let $B$ be an impurity operator with $\norm B\le1$.
\begin{enumerate}
  \item[(a)] Let $\Phi$ be a normalized ground state of $H$. If $K\ge\max\bigl(\frac{2\Limp}\Delta,\frac{2vE}{\Delta^2}\bigr)$, then for all $s\in\R$
  \begin{equation}\label{eq:tail}
    \norm{\Pi_Ke^{-iHs}B\Phi}\le\tau_K:=\exp\Bigl(-\frac{\Delta K}{2E}\,\ln\frac{\Delta^2K}{2e^2vE}\Bigr).
  \end{equation}
  \item[(b)] Let $\Phi=e^{-iHs'}(\chi\otimes\Omega)$ with $s'\in\R$ and a unit vector $\chi$ of the impurity, and let $\varkappa=\Delta^3/(2vE^2)$. If $K\ge\max\bigl(\frac1\varkappa,\frac{4\Limp E}{\Delta^2}\bigr)$, then for all $s\in\R$
  \begin{equation}\label{eq:quenchtail}
    \norm{\Pi_Ke^{-iHs}B\Phi}\le\tau_K':=\exp\biggl(-\frac{\Delta^2}{E^2}K\Bigl[\frac12\ln(\varkappa K)-1\Bigr]\biggr).
  \end{equation}
\end{enumerate}
\end{lemma}
\begin{proof}
Let $\lambda\ge0$. Since $B$ commutes with $N$, the second bound of Lemma~\ref{lem:weighted} gives
\begin{equation*}
  \norm{e^{\lambda H}B\Phi}\le\norm{e^{\lambda H}e^{-\lambda EN}}\,\norm{B\,e^{\lambda EN}\Phi}\le e^{\lambda\Limp+\frac vE\sinh(\lambda E)}\,\norm{e^{\lambda EN}\Phi} .
\end{equation*}
Now $e^{-iHs}$ commutes with $e^{\lambda H}$, which is energy conservation. By the first bound of Lemma~\ref{lem:weighted}, $\norm{\Pi_Ke^{-\lambda H}}\le e^{-\lambda\Delta K+\frac v\Delta\sinh(\lambda\Delta)}$, so
\begin{equation}\label{eq:generaltail}
  \begin{aligned}
  \norm{\Pi_Ke^{-iHs}B\Phi}&\le\norm{\Pi_Ke^{-\lambda H}}\,\norm{e^{\lambda H}B\Phi}\\
  &\le\exp\Bigl(-\lambda(\Delta K-\Limp)+\frac v\Delta\sinh(\lambda\Delta)+\frac vE\sinh(\lambda E)\Bigr)\norm{e^{\lambda EN}\Phi}.
  \end{aligned}
\end{equation}
It remains to bound the weight of $\Phi$. Let $\mu=\lambda E/\Delta$, so that $e^{\lambda EN}=e^{\mu\Delta N}$. Below we use $\lambda\Delta\le\lambda E\le\mu E$ and $\sinh x\le\frac12e^x$.

(a) As $E_0\le0$, $\norm{e^{\mu\Delta N}\Phi}\le\norm{e^{\mu\Delta N}e^{-\mu H}}\le e^{\frac v\Delta\sinh(\lambda E)}$. The three hyperbolic terms add up to at most $\frac{3v}{2\Delta}e^{\lambda E}$. Take $e^{\lambda E}=\Delta^2K/(2vE)\ge1$, which makes this at most $\frac{\Delta K}E$, and use $\Delta K-\Limp\ge\frac12\Delta K$.

(b) Since $\chi\otimes\Omega$ has $N=0$, both bounds of Lemma~\ref{lem:weighted} give
\begin{equation*}
  \norm{e^{\mu\Delta N}\Phi}\le\norm{e^{\mu\Delta N}e^{-\mu H}}\,\norm{e^{\mu H}(\chi\otimes\Omega)}\le e^{\frac v\Delta\sinh(\mu\Delta)+\mu\Limp+\frac vE\sinh(\mu E)}.
\end{equation*}
The exponent in the resulting bound is at most $-\lambda\Delta K+2\mu\Limp+\frac{2v}\Delta e^{\mu E}$. Choose $e^{\mu E}=\varkappa K\ge1$. Then $\lambda\Delta K=\frac{\Delta^2}{E^2}K\ln(\varkappa K)$, $2\mu\Limp=\frac{2\Limp}E\ln(\varkappa K)\le\frac{\Delta^2}{2E^2}K\ln(\varkappa K)$, and $\frac{2v}\Delta\varkappa K=\frac{\Delta^2}{E^2}K$.
\end{proof}

\begin{lemma}[Truncation]\label{lem:truncation}
Let $H_r$ differ from $H$ by a change of $\Hhyb$ of norm at most $\eta$, and let $Q=1-\Pi_K$, $\tilde H=QH_rQ$, and $\norm\chi\le1$. If $\norm{\Pi_Ke^{-iHs}\chi}\le\tau$ for $0\le s\le t$, then
\begin{equation}\label{eq:truncation}
  \begin{gathered}
  \norm{Qe^{-iHt}\chi-e^{-i\tilde Ht}Q\chi}\le t\,(\eta+v\tau),\\
  \norm{e^{-iHt}\chi-e^{-i\tilde Ht}Q\chi}\le\tau+t\,(\eta+v\tau),\qquad
  \norm{e^{-iHt}\chi-e^{-i\tilde Ht}\chi}\le2\tau+t\,(\eta+v\tau).
  \end{gathered}
\end{equation}
\end{lemma}
\begin{proof}
Let $\chi(s)=e^{-iHs}\chi$. Only $\Hhyb$ fails to commute with $Q$, so
\begin{equation}
  i\partial_s\,Q\chi(s)=\tilde H\,Q\chi(s)+Q(H-H_r)Q\chi(s)+Q\Hhyb\Pi_K\chi(s),
\end{equation}
where the last two terms have norm at most $\eta+v\tau$. Duhamel's formula gives the first bound. The part $\Pi_K\chi(t)$ contributes $\tau$ to the second, and $\Pi_K\chi$ another $\tau$ to the third.
\end{proof}

For the ground state itself the first bound of Lemma~\ref{lem:weighted} gives more: $\norm{\Pi_K\Phi}\le\norm{\Pi_Ke^{-\lambda H}}\le\exp\bigl(-K\ln\frac{\Delta K}{ev}\bigr)$ for $K\ge v/\Delta$, with $e^{\lambda\Delta}=\Delta K/v$. Energy conservation enters only through $[e^{-iHs},e^{\lambda H}]=0$, so these bounds do not cover driven impurities. As $\rho_\infty$ commutes with $H$, $C_{AB}(-t)=\overline{C_{B^\dagger A^\dagger}(t)}$, and we take $t\ge0$ from now on.

\subsection{Discrete baths}\label{sec:gappeddiscrete}

\begin{proof}[Proof of Theorem~\ref{thm:gapped}]
Let $Q=1-\Pi_K$ and let $H_K=QHQ$ act on the space $N<K$, whose dimension is at most $\dimp(L+1)^{K-1}$. The algorithm diagonalizes $H_K$, lets $\hat P_0$ be the projector onto its eigenvalues below $\lambda_1(H_K)+\Delta_0/2$, where $\lambda_1\le\lambda_2\le\cdots$ are the ordered eigenvalues, and returns
\begin{equation}
  \hat C=\Tr\bigl(\hat P_0\,e^{iH_Kt}A\,e^{-iH_Kt}B\bigr)/\Tr\hat P_0 .
\end{equation}
Let $K$ satisfy the conditions of Lemma~\ref{lem:tails}(a) and $4\tau_K(2+vt+2v/\Delta_0)\le\delta$. Write $\tau=\tau_K$ and $m=\Tr P_0$.

\emph{Ground space.} For a normalized ground state $\psi$,
\begin{equation}\label{eq:residual}
  (H_K-E_0)Q\psi=-Q\Hhyb\Pi_K\psi,\qquad\norm{(H_K-E_0)Q\psi}\le v\tau .
\end{equation}
The condition on $K$ gives $\tau\le\frac12$ and $v\tau\le\Delta_0/8$. So $\norm{Q\psi}\ge\frac12$, and the energy of $Q\psi/\norm{Q\psi}$ is at most $E_0+2v\tau$. Hence $E_0\le\lambda_1(H_K)\le E_0+\Delta_0/4$, and $H_K-E_0\ge\Delta_0/2$ on the range of $1-\hat P_0$. By~\eqref{eq:residual} the component of $Q\psi$ in this range has norm at most $2v\tau/\Delta_0$, so
\begin{equation*}
  \norm{(1-\hat P_0)P_0}\le\kappa_0:=\tau\Bigl(1+\frac{2v}{\Delta_0}\Bigr).
\end{equation*}
The two projectors have equal rank. On the one hand $\hat P_0Q$ is injective on the ground space, because $\frac12>2v\tau/\Delta_0$. On the other hand $P_0$ is injective on the range of $\hat P_0$, because a vector with $P_0\phi=0$ has energy at least $E_0+\Delta_0$, while the energies in that range are below $E_0+\frac34\Delta_0$. For projectors of equal rank $\norm{(1-\hat P_0)P_0}=\norm{P_0-\hat P_0}$, and the difference has rank at most $2m$. Therefore
\begin{equation}\label{eq:projectors}
  \frac1m\norm{P_0-\hat P_0}_1\le2\norm{P_0-\hat P_0}\le2\kappa_0 .
\end{equation}

\emph{Dynamics.} Lemma~\ref{lem:truncation} with $H_r=H$ and $\eta=0$ applies to $\chi=B\psi$ and to $\chi=\psi$. Replacing $H$ by $H_K$ in $\Tr(P_0e^{iHt}Ae^{-iHt}B)/m$ therefore costs at most $2(1+vt)\tau$, and replacing $P_0$ by $\hat P_0$ costs~\eqref{eq:projectors}. So $\abs{C_{AB}(t)-\hat C}\le2\tau(2+vt+2v/\Delta_0)\le\delta/2$.

\emph{Cost.} The condition on $\tau_K$ follows from $K\ln(K/c)\ge(2E/\Delta)\,\ell_*$ with $c=2e^2vE/\Delta^2$, since $\ln8<4$. It holds for $K=\lceil C\ell_*/\ln\ell_*\rceil$ with a large constant $C\ge c$, because then $\ln(K/c)\ge\bigl(1-\frac1e\bigr)\ln\ell_*$. As $\ell_*/\ln\ell_*\ge e$, a large $C$ also gives the conditions of Lemma~\ref{lem:tails}(a). The matrix $H_K$ has dimension $(L+1)^{O(K)}$, and computing $\hat C$ from it to error $\delta/2$ takes time polynomial in its dimension, in $\ell_*$, and in the number of input bits.

No diagonalization is needed. Let $\Lambda_K\ge\norm{H_K}$. The state $\sigma=(\bar\Lambda-H_K)^r/\Tr(\bar\Lambda-H_K)^r$, with a rational $\bar\Lambda\ge\Lambda_K+\Delta_0$ and $r=2^k=\poly(\dim,\Lambda_K/\Delta_0)$, is computed by $k$ squarings, each followed by division by the trace. For any spectrum its energy $\hat e$ satisfies $\lambda_1(H_K)\le\hat e\le\lambda_1(H_K)+\Delta_0/8$. For $K$ as above with a larger $C$, the eigenvalues of $H_K$ below $\lambda_1(H_K)+\Delta_0/2$ lie within $2v\tau\le\Delta_0/8$ of $\lambda_1(H_K)$, so $\theta=\hat e+\Delta_0/4$ separates them from the rest. The iteration $X\mapsto(3X-X^3)/2$, started from a small multiple of $\theta-H_K$, converges to the sign $S$ of $\theta-H_K$, quadratically at the end, and $(1+S)/\Tr(1+S)=\hat P_0/\Tr\hat P_0$. The matrix $e^{-iH_Kt}$ is computed by $O\bigl(\log(2+t\Lambda_K)\bigr)$ squarings of a Taylor polynomial of $e^{-iH_Kt/2^s}$. The intermediate values stay polynomially bounded, so the cost is polynomial in the dimension and in $\log\bigl(\dim(1+t\Lambda_K+\Lambda_K/\Delta_0)/\delta\bigr)$. This is the version verified in Lean.
\end{proof}

The exponent grows like $E/\Delta$, and the theorem says nothing about gapless baths.

\subsection{Quench into a continuous bath}\label{sec:damped}

For a continuous bath we do not discretize. We truncate the exact dynamics with Lemma~\ref{lem:truncation}, record the number of bath quanta in a counter on the impurity, and exchange the bath for auxiliary modes with Lemmas~\ref{lem:exchange} and~\ref{lem:quenchrule}. We use the channels of Section~\ref{sec:vacuum}.

\paragraph{The counter.} Let $Q=1-\Pi_K$ and $H_K=QHQ$, which acts on the states with fewer than $K$ bath quanta.

\begin{lemma}[Truncation as a counter]\label{lem:counter}
Give the impurity a counter $\C^K$ with the shift $S=\sum_{k=0}^{K-2}\lvert k+1\rangle\langle k\rvert$, which blocks at the top, let the parity ignore the counter, and let $H^\sharp$ be the Hamiltonian with the impurity part $\Himp\otimes1$, the same bath, and the hybridization~\eqref{eq:quenchhyb} with the odd contractions $O_c\otimes S$ in place of $O_c$. Then $J\psi=\sum_{k<K}(P_k\psi)\otimes\lvert k\rangle$, with $P_k$ the projector onto $k$ bath quanta, is an isometry on the range of $Q$ with $H^\sharp J=JH_K$. So every correlator of the truncated dynamics started from $\sigma\otimes\lvert\Omega\rangle\langle\Omega\rvert$ equals the same correlator of the impurity with a counter started from $\sigma\otimes\lvert0\rangle\langle0\rvert\otimes\lvert\Omega\rangle\langle\Omega\rvert$, also when $\Himp$ and the $O_c$ are piecewise constant in time; for example
\begin{equation}\label{eq:exactreduction}
  \Tr\bigl[(\sigma\otimes\lvert\Omega\rangle\langle\Omega\rvert)\,e^{iH_Kt}Ae^{-iH_K(t-t')}Be^{-iH_Kt'}\bigr]=\Tr\bigl[(\sigma\otimes\lvert0\rangle\langle0\rvert\otimes\lvert\Omega\rangle\langle\Omega\rvert)\,e^{iH^\sharp t}Ae^{-iH^\sharp(t-t')}Be^{-iH^\sharp t'}\bigr].
\end{equation}
\end{lemma}
\begin{proof}
The term $b(f_c)^\dagger O_c$ raises the number of bath quanta by one, and $Q$ removes it from a state with $K-1$ quanta. The term $b(f_c)^\dagger(O_c\otimes S)$ raises the counter with it, and $S$ removes it at $K-1$. The adjoint terms lower both. The other terms commute with the number of quanta and with the counter. So $H^\sharp J=JH_K$, hence $e^{-iH^\sharp s}J=Je^{-iH_Ks}$, and $J$ commutes with impurity operators. Finally $J(\chi\otimes\Omega)=\chi\otimes\lvert0\rangle\otimes\Omega$.
\end{proof}

\begin{lemma}[Few occupied modes]\label{lem:sector}
Apply Lemma~\ref{lem:exchange} to the impurity with a counter, started from $\sigma\otimes\lvert0\rangle\langle0\rvert$, and consider an operator $\lvert k\rangle\langle k'\rvert$ of the counter, times an impurity operator and a configuration of the auxiliary modes with $\mathsf f$ occupied modes $f_m$ and $\mathsf g$ occupied modes $g_m$. The conditions
\begin{equation}
  \mathsf f\le k,\qquad\mathsf g\le k',\qquad k-\mathsf f=k'-\mathsf g
\end{equation}
are preserved by all terms of~\eqref{eq:quenchgen} and by impurity operators. So the flow stays in a space of dimension at most $\dimp^2K^2(M'+1)^{2K}$, with $\dimp$ the dimension of the impurity without the counter and $M'$ the number of auxiliary modes of each kind.
\end{lemma}
\begin{proof}
A term that lowers a counter empties a mode of its side: $O_{c+}^\dagger$ lowers $k$ and comes with $f_m$, and $O_{c-}$, which multiplies by $O_c\otimes S$ from the right, lowers $k'$ and comes with $g_m$. A term that raises a counter fills a mode of its side or empties one of the other side: $O_{c+}$ raises $k$ and comes with $f_m^\dagger$ or $g_m$, and $O_{c-}^\dagger$ raises $k'$ and comes with $g_m^\dagger$ or $f_m$. Each of these preserves the three conditions, and so do the remaining terms. The configurations are counted by the impurity indices, the two counters, and the two sets of fewer than $K$ occupied modes.
\end{proof}

\begin{proof}[Proof of Theorem~\ref{thm:quench}]
The correlator is linear in $\sigma$, so let $\sigma=\lvert\chi\rangle\langle\chi\rvert$, and split $A$ and $B$ into parts of definite parity, which gives at most four correlators of the form above. Let $\varphi=\chi\otimes\Omega$ and $\tau=\tau_K'$. By Lemma~\ref{lem:tails}(b), Lemma~\ref{lem:truncation} with $\eta=0$ applies to $\varphi$ up to the time $t$ and to $\chi'=Be^{-iHt'}\varphi$ up to the time $t-t'$. As $Q\varphi=\varphi$, its second bound moves $e^{-iHt}\varphi$ by at most $\tau+vt\tau$ when $H$ is replaced by $H_K$. As $B$ commutes with $Q$, its second bound for $\chi'$ and its first for $\varphi$ up to the time $t'$ move $e^{-iH(t-t')}Be^{-iHt'}\varphi$ by at most $\tau+v(t-t')\tau+vt'\tau$. So $C(t,t')$ moves by at most $2\tau+2vt\tau$. By Lemma~\ref{lem:counter} the truncated correlator is that of the impurity with a counter. Lemma~\ref{lem:exchange}, with the nodes of Lemma~\ref{lem:quenchrule} for $\varphi_c=1$, replaces the bath by $2\Norb M$ auxiliary modes of each kind at a further cost of at most $4\bigl(e^{\epsilon(4nt)^2}-1\bigr)$ for the four parts.

Let $\ell=\log\frac{2+Et}\delta$. By~\eqref{eq:quenchtail} some $K=O\bigl(\ell/\log(2+\ell)\bigr)$ makes $2\tau+2vt\tau\le\delta/2$, and some $\epsilon$ with $\log(1/\epsilon)=O(\ell)$ makes the exchange cost at most $\delta/2$, so $M=O(\ell^2)$. By Lemma~\ref{lem:sector} the flow has dimension $e^{O(K\log\ell)}=e^{O(\ell)}$. The nodes have $\abs{z_m}=\poly(1/\epsilon)$, and $\sum_m\norm{\Gamma(z_m)w_m}=O(1)$, so the generator has norm $e^{O(\ell)}$. The flow consists of two pieces with constant generators, which truncated Taylor series evaluate in time polynomial in the dimension, in $Et$, and in $\ell$; as in the proof of Proposition~\ref{prop:modes}, the intermediate vectors grow by at most $e^{t\norm{\mathcal G}}$, so polynomially many bits suffice. The nodes, the weights, and the values of $\Gamma$ at the nodes come from the input routine.
\end{proof}

\subsection{The correlated ground state}\label{sec:correlated}

The bath quanta of the ground state occupy a few orbitals that can be written down. We find the ground state in a few ancilla modes that stand for these orbitals, swap the ancilla quanta into the bath, and continue as after a quench.

\paragraph{Orbitals.} Let $\xi(x)=1/(x+iE)$, and for each channel $c$ and $0\le j\le n_0$ let $u_{cj}(p)=\overline{f_c(p)}\,\xi(\abs{\varepsilon_p})^j$. The operator $\sum_p\overline{u_{cj}(p)}\,b_p$ that annihilates a quantum in the orbital $u_{cj}$ is $b(f_c\bar\xi^{\,j})$, the bath operator of the channel $c$ with the multiplier $\bar\xi(z)^j=(z-iE)^{-j}$. On $\Sigma$ these multipliers are holomorphic and bounded by $\max\bigl(1,(\sqrt2/E)^{n_0}\bigr)$.

\begin{lemma}[Resolvent]\label{lem:resolvent}
Let $\mu=\sqrt{1-\Delta^2/E^2}$. There are continuous functions $c_0,\dots,c_{n_0}$ on $[0,\infty)$ with $\abs{c_j(x)}\le4^{n_0+1}\Delta^j/E$ such that $p_x(\omega)=\sum_{j\le n_0}c_j(x)\,\xi(\omega)^j$ satisfies
\begin{equation}
  \sup_{\Delta\le\omega\le E}\Bigabs{\frac1{\omega+x}-p_x(\omega)}\le\frac4\Delta\,\mu^{\,n_0+1}\qquad(x\ge0).
\end{equation}
\end{lemma}
\begin{proof}
Let $\xi_x=\xi(-x)$, so $\abs{\xi_x}\le1/E$. Since $\omega=1/\xi-iE$,
\begin{equation}
  \frac1{\omega+x}=-\xi_x+\frac{\xi_x^2}{\xi_x-\xi(\omega)} .
\end{equation}
The values $\xi(\omega)$, $\omega\in\R$, lie on the circle of radius $\frac1{2E}$ about $-\frac i{2E}$, and $\operatorname{Re}\xi(\omega)=\omega/(\omega^2+E^2)$. Let $c=\varrho-\frac i{2E}$ with $\varrho=\frac1{2\Delta}$, so $\abs c\le1/\Delta$. As $\operatorname{Re}\xi_x\le0$, $\abs{\xi_x-c}\ge\varrho$. For $\omega\in[\Delta,E]$, $\operatorname{Re}\xi\ge\Delta/(\Delta^2+E^2)\ge\Delta/(2E^2)$, so
\begin{equation}
  \abs{\xi-c}^2=\varrho^2-2\varrho\operatorname{Re}\xi+\frac1{4E^2}\le\varrho^2-\frac1{4E^2}=\mu^2\varrho^2 .
\end{equation}
Expand $(\xi_x-\xi)^{-1}=\sum_k(\xi-c)^k(\xi_x-c)^{-k-1}$ and keep $k\le n_0$. In the band the error is at most $\abs{\xi_x}^2\mu^{n_0+1}/\bigl(\varrho(1-\mu)\bigr)\le\frac4\Delta\mu^{n_0+1}$, because $1-\mu\ge\Delta^2/(2E^2)$. Expanding $(\xi-c)^k$ binomially, the coefficient of $\xi^j$ is
\begin{equation}
  c_j(x)=-\xi_x\delta_{j0}+\xi_x^2\sum_{k=j}^{n_0}\binom kj(-c)^{k-j}(\xi_x-c)^{-k-1},
\end{equation}
and each term of the sum is at most $\frac1{E^2}\binom kj\Delta^{j-k}(2\Delta)^{k+1}\le\frac{2\Delta^{j+1}}{E^2}4^k$. Summing over $k$ and using $\Delta\le E$ gives $\abs{c_j(x)}\le\frac{\Delta^j}E\bigl(\delta_{j0}+\frac23\cdot4^{n_0+1}\bigr)\le4^{n_0+1}\Delta^j/E$.
\end{proof}

\begin{lemma}[Orbitals of the ground state]\label{lem:orbitals}
Let $H\psi=E_0\psi$ with $\norm\psi\le1$, and let $\theta=\frac4\Delta\mu^{\,n_0+1}\sum_c\norm{f_c}$, where $\sum_c\norm{f_c}\le\sqrt2\,v$.
\begin{enumerate}
  \item[(a)] There are vectors $\phi_{cj}$ with $\norm{\phi_{cj}}\le4^{n_0+1}\Delta^j/E$ such that $\bigl(\sum_p\bignorm{b_p\psi-\sum_{cj}u_{cj}(p)\,\phi_{cj}}^2\bigr)^{1/2}\le\theta$.
  \item[(b)] Let $e_1,\dots,e_M$ be orthonormal orbitals with $\norm{u_{cj}-P_eu_{cj}}\le\zeta_{cj}$, where $P_e$ projects onto their span, and let $\mathsf P_e$ project onto the states all of whose bath quanta lie in this span. Then
  \begin{equation}
    \norm{(1-\mathsf P_e)\psi}\le\theta+\sum_{cj}\zeta_{cj}\,4^{n_0+1}\Delta^j/E .
  \end{equation}
\end{enumerate}
\end{lemma}
\begin{proof}
Commuting $b_p$ with $H$ gives $[b_p,H]=\abs{\varepsilon_p}b_p+\sum_c\overline{f_c(p)}\,O_c$. Apply this to $\psi$. Since $H-E_0+\abs{\varepsilon_p}\ge\Delta$,
\begin{equation}\label{eq:pullthrough}
  b_p\psi=-\sum_c\overline{f_c(p)}\,(H-E_0+\abs{\varepsilon_p})^{-1}O_c\psi .
\end{equation}
Let $\phi_{cj}=-c_j(H-E_0)O_c\psi$, by the spectral calculus of $H-E_0\ge0$. Lemma~\ref{lem:resolvent} and $\norm{O_c}\le1$ bound $\norm{\phi_{cj}}$, and they bound the norm of $(H-E_0+\abs{\varepsilon_p})^{-1}-\sum_jc_j(H-E_0)\xi(\abs{\varepsilon_p})^j$ by $\frac4\Delta\mu^{n_0+1}$. Summing over $p$ with the weights $\abs{f_c(p)}^2$ gives (a). For (b) let $N_\perp=\sum_k\tilde b_k^\dagger\tilde b_k$, where $\tilde b_k$ annihilates a quantum in the $k$th vector of an orthonormal basis of the complement of the span. Then $\langle\psi,N_\perp\psi\rangle$ is the squared norm of $(1-P_e)$ applied to $p\mapsto b_p\psi$. By (a) this norm is at most $\theta+\sum_{cj}\norm{(1-P_e)u_{cj}}\norm{\phi_{cj}}$, and $1-\mathsf P_e\preceq N_\perp$.
\end{proof}

For a continuous bath, $p$ becomes $(\beta,\omega)$, sums over $p$ become integrals, and~\eqref{eq:pullthrough} is an identity between square-integrable vector-valued functions. Exponential decay of the occupations of ground-state orbitals is due to Bravyi and Gosset~\cite{BravyiGosset2017}, with a rate that depends only logarithmically on $E/\Delta$. Those orbitals depend on the unknown ground state; the explicit ones in their algorithm are polynomially many in the inverse precision. Here $O\bigl(\log(1/\epsilon)\bigr)$ explicit orbitals suffice.

\paragraph{Algorithm.} Let $N_{\mathrm{ch}}=n(n_0+1)$ and let $G$ and $W$ be the $N_{\mathrm{ch}}\times N_{\mathrm{ch}}$ matrices
\begin{equation}\label{eq:staticmatrix}
  G_{cj,c'j'}=\langle u_{cj},u_{c'j'}\rangle,\qquad W_{cj,c'j'}=\langle u_{cj},\abs\varepsilon\,u_{c'j'}\rangle .
\end{equation}
By~\eqref{eq:quenchkernel} they are $K(0)$ and $iK'(0)$ for the channels $(c,j)$ with the multipliers $\bar\xi^{\,j}$, that is, integrals of $\Gamma$ over the band against $\bar\xi^{\,j}\xi^{j'}$ and $\abs\omega\bar\xi^{\,j}\xi^{j'}$; the panels of Lemma~\ref{lem:quadrature} inside the band compute them to error $\epsilon_G$ with $O\bigl(\log^2(1/\epsilon_G)\bigr)$ values of $\Gamma$. Let $\vartheta>0$.
\begin{enumerate}
  \item \emph{Orthonormal orbitals.} Let the rows of $U$ be the eigenvectors of $G$ with eigenvalues $\lambda\ge\vartheta$, conjugated and divided by $\sqrt\lambda$. Then $UGU^\dagger=1$, so the orbitals $e_a=\sum_{cj}\overline{U_{a,cj}}\,u_{cj}$ are orthonormal, their number $M_{\mathrm a}$ is at most $N_{\mathrm{ch}}$, $\norm{u_{cj}-P_eu_{cj}}^2=(G-GU^\dagger UG)_{cj,cj}\le\vartheta$, and $\abs{U_{a,cj}}\le\vartheta^{-1/2}$.
  \item \emph{Static step.} On the impurity and $M_{\mathrm a}$ ancilla modes $C_a$, with $\mathsf P_{<K}$ the projector onto fewer than $K$ ancilla quanta, let
  \begin{equation}
    H_{\mathrm{st}}=\mathsf P_{<K}\biggl(\Himp+\sum_c\Bigl(O_c^\dagger\sum_a(GU^\dagger)_{c0,a}C_a+\mathrm{h.c.}\Bigr)+\sum_{ab}(UWU^\dagger)_{ab}\,C_a^\dagger C_b\biggr)\mathsf P_{<K}
  \end{equation}
  on the range of $\mathsf P_{<K}$. Diagonalize $H_{\mathrm{st}}$, let $\hat P$ project onto its eigenvalues below $\lambda_1(H_{\mathrm{st}})+\Delta_0/2$, and let $\sigma=\hat P/\Tr\hat P$.
  \item \emph{Swap and evolution.} Let $u=2N_{\mathrm{ch}}/\sqrt\vartheta$, so that $\sum_a\abs{U_{a,cj}}\le u/2$, and $N_C=\sum_aC_a^\dagger C_a$. Return the correlator $\hat C$ given by Lemmas~\ref{lem:counter} and~\ref{lem:exchange}, with the nodes of Lemma~\ref{lem:quenchrule}, for the impurity with the ancilla modes and a counter, the channels $(c,j)$, and the multipliers $\bar\xi^{\,j}$: it starts from $i^{N_C}\sigma(-i)^{N_C}\otimes\lvert0\rangle\langle0\rvert$, runs for the time $\pi u/2$ with $\Himp=0$, the bath energies off, and $O_{cj}=u^{-1}\sum_a\overline{U_{a,cj}}C_a$, is multiplied by $B$, runs for the time $t$ with $\Himp$, $O_{c0}=O_c$, and $O_{cj}=0$ for $j\ge1$, and is multiplied by $A$, where $A$ and $B$ are split into parts of definite parity. With $\mathcal G_1$ and $\mathcal G_2$ the generators~\eqref{eq:quenchgen} of the two stages,
  \begin{equation}\label{eq:correlatedalgorithm}
    \hat C=\dbra{1,0}\,A\,e^{t\mathcal G_2}\,B\,e^{\frac{\pi u}2\mathcal G_1}\,\dket{i^{N_C}\sigma(-i)^{N_C}\otimes\lvert0\rangle\langle0\rvert,0} .
  \end{equation}
\end{enumerate}

\begin{proof}[Proof of Theorem~\ref{thm:correlated}]
Let $\psi$ be a normalized ground state and $\tau=\tau_K$ from~\eqref{eq:tail}. Let $\Phi$ be the isometry from the impurity and the ancilla modes into the impurity and the bath that maps the vacuum to $\Omega$ and $C_a^\dagger$ to the creation operator $b_a^\dagger$ of the orbital $e_a$, and let $\Phi_K=\Phi\mathsf P_{<K}$. We first take $G$ and $W$ to be exact.

\emph{Static part.} Let $\mathsf R=\Phi_K\Phi_K^\dagger$, which projects onto the states with fewer than $K$ bath quanta, all in the span of the $e_a$. As $\Phi^\dagger b(f_c)\Phi=\sum_a\langle u_{c0},e_a\rangle C_a$ with $\langle u_{c0},e_a\rangle=(GU^\dagger)_{c0,a}$, and $\langle e_a,\abs\varepsilon e_b\rangle=(UWU^\dagger)_{ab}$, $H_{\mathrm{st}}=\Phi_K^\dagger H\Phi_K$. Since $1-\mathsf R\preceq\Pi_K+(1-\mathsf P_e)$, Lemmas~\ref{lem:tails}(a) and~\ref{lem:orbitals}(b) give
\begin{equation*}
  \norm{(1-\mathsf R)\psi}\le\theta_1:=\tau+\theta+\sqrt{2\vartheta}\,N_{\mathrm{ch}}4^{n_0+1}\max(1,\Delta)^{n_0}/E .
\end{equation*}
If $\theta_1<1$ then $\mathsf R$ is injective on the ground space, which is therefore finite-dimensional, of dimension $m$, say. The operator $H\mathsf R$ is bounded by $\Lambda_K:=\Limp+v+EK$. From $(\mathsf RH\mathsf R-E_0)\mathsf R\psi=-\mathsf RH(1-\mathsf R)\psi$ we get
\begin{equation}\label{eq:staticresidual}
  \norm{(H_{\mathrm{st}}-E_0)\Phi_K^\dagger\psi}\le\zeta:=\Lambda_K\theta_1 .
\end{equation}
Let $\theta_1\le\frac12$ and $\zeta\le\Delta_0/16$. Compression does not lower ordered eigenvalues, so $\lambda_1(H_{\mathrm{st}})\ge E_0$ and $\lambda_{m+1}(H_{\mathrm{st}})\ge E_0+\Delta_0$. By~\eqref{eq:staticresidual} the energies of the unit vectors in the range of $\Phi_K^\dagger P_0$ are at most $E_0+2\zeta$, so $\lambda_m(H_{\mathrm{st}})\le E_0+2\zeta$. The threshold $\lambda_1(H_{\mathrm{st}})+\Delta_0/2$ separates the two groups, and $\Tr\hat P=m$. The component of $\Phi_K^\dagger\psi$ outside $\hat P$ has norm at most $2\zeta/\Delta_0$. As in~\eqref{eq:projectors},
\begin{equation}
  \frac1m\norm{P_0-\Phi\hat P\Phi^\dagger}_1\le2\Bigl(\theta_1+\frac{2\zeta}{\Delta_0}\Bigr).
\end{equation}

\emph{Swap.} The Hamiltonian $u^{-1}\sum_a(C_a^\dagger b_a+b_a^\dagger C_a)$ rotates each pair $(C_a,b_a)$ and maps $C_a^\dagger$ to $-ib_a^\dagger$ in the time $\pi u/2$. So it maps $i^{N_C}\sigma(-i)^{N_C}\otimes\lvert\Omega\rangle\langle\Omega\rvert$ to $\Phi\sigma\Phi^\dagger$, with the ancilla modes empty. Since $b_a=\sum_{cj}U_{a,cj}\,b(f_c\bar\xi^{\,j})$, it is~\eqref{eq:quenchhyb} for the channels $(c,j)$ with the operators $O_{cj}$ of the algorithm, whose norms are at most $\frac12$ by the choice of $u$. It conserves the number of quanta, so it never reaches the cutoff, and afterwards the ancilla modes stay empty.

\emph{Dynamics.} By Lemma~\ref{lem:tails}(a), Lemma~\ref{lem:truncation} with $\eta=0$ applies to $\chi=B\psi$ and $\chi=\psi$. So replacing $H$ by $H_K$ in $C_{AB}(t)$ costs at most $2(2\tau+vt\tau)$, and replacing $P_0/m$ by $\Phi\sigma\Phi^\dagger$ costs the bound above. The result is the truncated correlator of the impurity with the ancilla modes after the swap, multiplication by $B$, evolution for the time $t$, and multiplication by $A$. By Lemmas~\ref{lem:counter},~\ref{lem:exchange}, and~\ref{lem:quenchrule}, with $N_{\mathrm{ch}}$ channels, multipliers bounded by $B_\xi=\max\bigl(1,(\sqrt2/E)^{n_0}\bigr)$, and the total time $t+\pi u/2$, it is $\hat C$ up to the exchange error, so
\begin{equation}\label{eq:correlatederror}
  \abs{C_{AB}(t)-\hat C}\le2(2\tau+vt\tau)+2\Bigl(\theta_1+\frac{2\zeta}{\Delta_0}\Bigr)+4\Bigl(e^{B_\xi^2\epsilon\,(4N_{\mathrm{ch}}(t+\pi u/2))^2}-1\Bigr).
\end{equation}
If $G$ and $W$ are known only to $\epsilon_G$, let $\hat U$ be the rows computed from them, and let $U'=(\hat UG\hat U^\dagger)^{-1/2}\hat U$. As $\abs{\hat U_{a,cj}}\le\vartheta^{-1/2}$, $\norm{\hat UG\hat U^\dagger-1}\le N_{\mathrm{ch}}^2\epsilon_G/\vartheta$. So if $16N_{\mathrm{ch}}^8\gamma^2\epsilon_G\le\vartheta^3$, for a bound $\gamma\ge1$ on the entries of $G$, then $U'GU'^\dagger=1$, the rows $U'$ span the same orbitals as $\hat U$ and have remainder at most $2\vartheta$, and $\abs{U'_{a,cj}-\hat U_{a,cj}}\le N_{\mathrm{ch}}^5\vartheta^{-3/2}\epsilon_G\le\vartheta^{-1/2}/2$. This is why $\theta_1$ contains $\sqrt{2\vartheta}$ and $u$ has the factor $2$: the argument above runs with the exact rows $U'$, whose operators $O_{cj}$ still have norm at most $1$. The computed rows and $W$ change $H_{\mathrm{st}}$ and the generator of the swap by $\poly(N_{\mathrm{ch}},\Lambda_K,1/\vartheta)\,\epsilon_G$. Unitary evolutions are contractions, so on the side of the bath, before the exchange, this adds $\poly(N_{\mathrm{ch}},\Lambda_K,1/\vartheta,t,u,1/\Delta_0)\,\epsilon_G$ to the right side of~\eqref{eq:correlatederror}.

\emph{Parameters and cost.} Let $\ell=\log\frac{2+Et+E/\Delta_0}\delta$. By~\eqref{eq:tail} some $K=O\bigl(\ell/\log(2+\ell)\bigr)$ makes the terms with $\tau$ small, since $\Lambda_K/E=O(K)$. Some $n_0=O(\ell)$ does the same for $\theta$, and some $\vartheta$ with $\log(1/\vartheta)=O(\ell)$ for the rest of $\theta_1$. Then $u=2N_{\mathrm{ch}}\vartheta^{-1/2}=e^{O(\ell)}$, and some $\epsilon$ and $\epsilon_G$ with $\log(1/\epsilon),\log(1/\epsilon_G)=O(\ell)$ make the remaining terms small, so the right side of~\eqref{eq:correlatederror} is at most $\delta/2$, the conditions on $\theta_1$ and $\zeta$ hold, and $M=O(\ell^2)$. The matrix $H_{\mathrm{st}}$ has dimension at most $\dimp(N_{\mathrm{ch}}+1)^K=e^{O(\ell)}$, and by Lemma~\ref{lem:sector} the flow has dimension at most $(\dimp2^{N_{\mathrm{ch}}})^2K^2(2\Norb M+1)^{2K}=e^{O(\ell)}$. As in the proof of Theorem~\ref{thm:quench}, $\hat C$ is computed in time polynomial in this dimension, in $Et+u$, and in $\ell$.

The algorithm needs neither square roots nor a diagonalization. Elimination with pivots selects linearly independent channels, and a Newton--Schulz iteration for the inverse square root of their block of $G$ gives the rows, with entries up to $2^{N_{\mathrm{ch}}}\sqrt{(N_{\mathrm{ch}}+1)/\vartheta}=e^{O(\ell)}$, which only enlarges $u$ to $e^{O(\ell)}$. The matrix $W$ is symmetrized, and the projection onto the ground space of $H_{\mathrm{st}}$ is replaced by the power state $(\bar\Lambda-H_{\mathrm{st}})^{2^k}/\Tr(\bar\Lambda-H_{\mathrm{st}})^{2^k}$ with $\bar\Lambda\ge2\norm{H_{\mathrm{st}}}+\Delta_0$, computed by $k$ squarings, each followed by division by the trace; with the error budget of the truncation taken at $\delta/X^{O(1)}$ with $X=e^\ell$, $k=O(\ell)$ squarings suffice, and the sizes stay as above. This is the version verified in Lean, with $E$ and $\pi$ among the inputs.
\end{proof}

\paragraph{The gap in discrete baths.} The gap $\Delta_0$ of the continuous $H$ carries over to discrete baths. The formal proof uses it in this form, and it verifies the following argument with small changes. Divide $\Delta\le\abs\omega\le E$ into cells of length at most $h$, and let $H^{(h)}$ be $H$ with every bath energy replaced by the midpoint of its cell. Then $H-H^{(h)}$ commutes with $N$ and has norm at most $hn$ on states of $n$ quanta, so $\bignorm{\bigl(H-H^{(h)}\bigr)\psi}\le h\norm{N\psi}\le(h/\Delta)\norm{\Hbath\psi}$. As $\Himp$ and $\Hhyb$ are bounded, $\norm{\Hbath\psi}\le\norm{H\psi}+(\Limp+v)\norm\psi$, and $H^{(h)}\to H$ in the norm resolvent sense as $h\to0$. In every cell only the span of the couplings restricted to the cell, of dimension at most $2\Norb$, interacts with the impurity. These modes form a discrete bath, whose density converges to $\Gamma$ against continuous functions, and every other mode of $H^{(h)}$ is decoupled and costs at least $\Delta>0$ per quantum. So for all $g<\Delta_0$ and $w>0$, and for all sufficiently small $h$, this discrete bath has a spectral projection $P_0\ne0$ whose energies lie within $w$ of some $e_0$, while all other energies are at least $e_0+g$. We allow an interval of width $w$ and not only an eigenvalue, because a discrete bath can split a degenerate ground space. As $h\to0$ the projections $P_0$ have the dimension of the ground space of $H$, and the correlators in the states $P_0/\Tr P_0$ converge to $C_{AB}(t)$.

\paragraph{Scope.} The condition $\Delta_0\le E$ is no restriction: adding to the ground state a quantum in a narrow wave packet near the energy $\Delta$ costs about $\Delta$, so $\Delta_0\le\Delta$. The gap $\Delta_0$ enters polynomially. The constants grow quickly with $E/\Delta$; for factorized states $\tau_K'$ is small only for $K$ above a threshold of order $vE^2/\Delta^3+\Limp E/\Delta^2$. Positive temperatures, gapless baths, and driven impurities are not covered. The auxiliary modes have complex frequencies and need not form a physical bath; Appendix~\ref{sec:pseudomodes} shows how to make them physical.

\section{Short-time dynamics in arbitrary discrete baths}\label{sec:discrete}

An arbitrary discrete bath has no analytic structure to exploit, but the impurity sees it through $2\Norb$ modes only, which limits how fast nested commutators grow.

\begin{lemma}[Nested commutators]\label{lem:commutator}
For every impurity operator with $\norm A\le1$ and all $n$, $\norm{\ad_H^n(A)}\le n!\,\Lambda^n$, with $\Lambda=\max(\Limp+4v,E+v)$ independent of $L$. Moreover $\ad_H^n(A)$ acts only on the impurity and on the at most $2\Norb n$ bath modes spanned by $h^j\overline V_{\!\alpha\cdot}$, $j<n$, where $h=\operatorname{diag}(\varepsilon_p)$.
\end{lemma}
\begin{proof}
Let $\mathcal M_k$ be the set of products $Ob_1\cdots b_k$ with $O$ an impurity operator, $\norm O\le1$, and each $b_r$ a normalized combination of bath annihilators or of bath creators. We bound the total weight of $\ad_H$ on $\mathcal M_k$.
\begin{itemize}
  \item $\Himp$ is even, commutes with the $b_r$, and contributes $\norm{[\Himp,O]}\le\Limp$, since $0\preceq\Himp\preceq\Limp$.
  \item $\Hbath$ maps each $b_r$ to a mode of norm at most $E$, with total weight $kE$.
  \item Commuting $\Hhyb$ with $O$ appends one bath mode, with weight at most $4v$. Commuting it with $b_r$ replaces $b_r$ by an impurity operator, since $\{B_\alpha,b_r\}$ is a number, with total weight at most $kv$.
\end{itemize}
So $\ad_H$ maps $\mathcal M_k$ into combinations of $\bigcup_{j\le k+1}\mathcal M_j$ of weight at most $(\Limp+4v)+k(E+v)\le(k+1)\Lambda$. Starting from $\mathcal M_0$, $n$ steps give $\prod_{k<n}(k+1)\Lambda=n!\,\Lambda^n$. New bath modes enter only as $B_\alpha$, and each further commutator applies $h$ at most once.
\end{proof}

\begin{proof}[Proof of Theorem~\ref{thm:discrete}]
\emph{Analyticity.} Let $F(z)=\Tr(\rho_\beta e^{zH}Ae^{-zH}B)$, so $C_{AB}(t)=F(it)$. By Lemma~\ref{lem:holder}, $\abs F\le1$ for $0\le\operatorname{Re}z\le\beta$. By Lemma~\ref{lem:commutator}, $\norm{e^{wH}Ae^{-wH}}\le\sum_n(\Lambda\abs w)^n\le2$ for $\abs w\le\eta:=1/(2\Lambda)$. Together with cyclicity at $\operatorname{Re}z=\beta$, this gives $\abs F\le2$ on the strip $-\eta<\operatorname{Re}z<\beta+\eta$, whose width is $\beta'$ and which contains both $0$ and $it$ in its interior.

\emph{Continuation.} Let $\zeta(z)=\bigl(e^{i\pi(z+\eta)/\beta'}-e^{i\vartheta}\bigr)/\bigl(e^{i\pi(z+\eta)/\beta'}-e^{-i\vartheta}\bigr)$ with $\vartheta=\pi\eta/\beta'$. This maps the strip onto the unit disk with $\zeta(0)=0$, and a short computation gives
\begin{equation}\label{eq:zeta}
  1-\abs{\zeta(it)}^2=\frac1{\kappa(t)}.
\end{equation}
Write $F=\sum_n\phi_n\zeta^n$. Since $\abs{\phi_n}\le2$, truncation at $N=\lceil2\kappa\log(16\kappa/\delta)\rceil$ terms gives $F(it)$ to error $\delta/2$. The inverse map also has an explicit series, $z(\zeta)=\frac{\beta'}{i\pi}\sum_{k\ge1}(1-e^{-2ik\vartheta})\zeta^k/k$, so $\phi_n$ is an explicit linear combination of the Taylor coefficients
\begin{equation}
  c_k=\frac1{k!}\Tr\bigl(\rho_\beta\,\ad_H^k(A)\,B\bigr),\qquad k\le n .
\end{equation}
By the Koebe growth theorem $\abs{z(\zeta)}\le\eta$ for $\abs\zeta\le\frac16$, so Cauchy's estimate shows that errors $\abs{\delta c_k}\le\epsilon\Lambda^k$ change $\phi_n$ by at most $2\cdot6^n\epsilon$. Hence $\epsilon=2^{-O(N)}\delta$ suffices.

\emph{Statics.} Only single-time expectation values are needed. By Lemma~\ref{lem:commutator} the operators $\ad_H^k(A)B$, $k\le N$, act on $q=O(N)$ modes. Linear algebra in dimension $2^{O(q)}$ expands each in at most $4^q$ Majorana monomials in a rotated basis, with coefficients at most $k!\,\Lambda^k$, so that $c_k$ is a combination of their thermal averages with coefficients at most $\Lambda^k$, independent of $\beta$. The rotation needs no square roots: Gram--Schmidt without normalization on a maximal linearly independent subset of the Krylov vectors $h^j\overline V_{\!\alpha\cdot}$ gives orthogonal modes $w_k$, $k\le M\le2\Norb N$, in $O(M^2L)$ operations, and the expansion is carried out in the Majorana operators of the unnormalized modes $a(w_k)$, whose thermal averages enter multiplied by known norms. Odd monomials have zero expectation. Even ones are Gaussian operators, because $\gamma_1\gamma_2=e^{(\pi/2)\gamma_1\gamma_2}$, and are Hermitian up to a phase. For such operators Jiang \emph{et al.}~\cite[Thms.~1.1 and 6.8]{Jiang2026} give a randomized algorithm that computes the thermal expectation to error $\epsilon'$ in time $\poly(L,\beta,1/\epsilon')$ with probability at least $\frac23$. Medians of $r\ge18\bigl(\abs T\ln2+\ln(1/\nu)\bigr)=O(q)$ repetitions per monomial, with $T$ the set of the at most $4\Norb(N+1)$ Majorana operators involved, taken separately on real and imaginary parts so that the accuracy becomes $\sqrt2\,\epsilon'$, make all $2^{O(q)}$ calls succeed together with probability $1-\nu$. With $\epsilon'=4^{-q}\epsilon/\sqrt2$ the total time is $\poly(L,\beta)\,2^{O(N)}\,\poly(1/\delta)=\poly(L,\beta)\,(\kappa/\delta)^{O(\kappa)}$.

\emph{Size of $\kappa$.} Since $\Lambda\beta'\ge1$, $\sin\bigl(\pi/(2\Lambda\beta')\bigr)\ge1/(\Lambda\beta')$. For $t\le\beta'$, convexity gives $\sinh\bigl(\pi t/(2\beta')\bigr)\le(t/\beta')\sinh(\pi/2)$. Hence $\kappa(t)\le1+\sinh^2(\pi/2)\,(\Lambda t)^2\le1+6(\Lambda t)^2$.
\end{proof}

\section{Self-consistent real-time DMFT}\label{sec:dmft}

Lemma~\ref{lem:stability} bounds a single impurity solve; iterating it gives Theorem~\ref{thm:dmft}.

\begin{proof}[Proof of Theorem~\ref{thm:dmft}]
\emph{Step 1 (Lipschitz bound).} We claim
\begin{equation}\label{eq:dmftlip}
  \norm{G[\Delta_{\mathrm{hyb}}]-G[\tilde\Delta_{\mathrm{hyb}}]}_\infty\le 4n_{\mathrm s}\norm{\Delta_{\mathrm{hyb}}-\tilde\Delta_{\mathrm{hyb}}}_1
\end{equation}
in two cases. The kernels $K$ and $\tilde K$ of the two sides are diagonal in the spin-orbitals and $\abs\lambda\le1$, so $\epsilon:=\norm{K-\tilde K}_1\le n_{\mathrm s}\norm{\Delta_{\mathrm{hyb}}-\tilde\Delta_{\mathrm{hyb}}}_1$.
\begin{enumerate}
  \item[(i)] \emph{One of the two belongs to a bath and $n_{\mathrm s}\norm{\Delta_{\mathrm{hyb}}-\tilde\Delta_{\mathrm{hyb}}}_1\le\frac14$.} Apply Lemma~\ref{lem:stability} at every $(z,z')\in\cC\times\cC$.
  \item[(ii)] \emph{Both lie in $\mathcal B$.} They need not belong to baths. Expand both around the atomic limit $K=0$, as in~\eqref{eq:expansion}. The coefficients are correlators of the impurity alone, so Lemma~\ref{lem:holder} bounds them by $1$. Let $x=\frac18$, so that $\norm K_1,\norm{\tilde K}_1\le x$, and let $Z_0$ be the partition function of the impurity alone. Then
  \begin{equation*}
    \frac{\abs{N_K[X]-N_{\tilde K}[X]}}{Z_0}\le\sum_{n\ge1}\frac{n\,x^{n-1}\epsilon}{n!}=e^x\epsilon,\qquad
    \frac{\abs{Z_K}}{Z_0}\ge2-e^x,\qquad
    \biggl\lvert\frac{N_{\tilde K}[X]}{Z_{\tilde K}}\biggr\rvert\le\frac{e^x}{2-e^x},
  \end{equation*}
  and the ratio $N_K[X]/Z_K$ moves by at most $2e^x\epsilon/(2-e^x)^2\le4\epsilon$.
\end{enumerate}
Integrating~\eqref{eq:dmftlip} over $\cC\times\cC$, of measure $L_\cC^2$, gives $\norm{\Phi(\Delta_{\mathrm{hyb}})-\Phi(\tilde\Delta_{\mathrm{hyb}})}_1\le L_\Phi\norm{\Delta_{\mathrm{hyb}}-\tilde\Delta_{\mathrm{hyb}}}_1$ in both cases.

\emph{Step 2 (Part (a)).} The exact iterates belong to baths. If $\Delta_{\mathrm{hyb}}$ belongs to a discrete bath and $H$ has eigenvectors $\ket m$ with energies $E_m$ and Gibbs weights $p_m$, then the Lehmann representation gives $t_*^2G[\Delta_{\mathrm{hyb}}]$ the form~\eqref{eq:Delta} with
\begin{equation*}
  \Gamma(\omega)=\pi t_*^2\sum_{mn}(p_m+p_n)\bigabs{\bra md\ket n}^2\,\delta(\omega-E_n+E_m)\ge0,
\end{equation*}
because $1-n(E_n-E_m)=p_m/(p_m+p_n)$. Its total weight is $\pi t_*^2$. A drive of the impurity makes the couplings of this bath depend on time mode by mode, with the same total weight at every time; this is more general than~\eqref{eq:drive}, but Lemma~\ref{lem:stability} still applies, since its proof uses only that the full system evolves unitarily. Continuous baths follow by taking limits.

Let $b_r$ be the claimed bound on $e_r$. We induct on $r\le R$, and $e_0=b_0$. Since $b_{r+1}-b_r=L_\Phi^r(b_1-b_0)$, the sequence $b_r$ is monotone, so $b_r\le\max\{b_0,b_{R-1}\}$ for $r<R$, and~\eqref{eq:dmftguard} gives $n_{\mathrm s} e_r\le\frac14$. By the triangle inequality and Step~1(i),
\begin{align}
  e_{r+1}
  &\le t_*^2\bignorm{\tilde G^{(r)}-G\bigl[\tilde\Delta_{\mathrm{hyb}}^{(r)}\bigr]}_1 + t_*^2\bignorm{G\bigl[\tilde\Delta_{\mathrm{hyb}}^{(r)}\bigr]-G\bigl[\Delta_{\mathrm{hyb}}^{(r)}\bigr]}_1 \nonumber\\
  &\le t_*^2L_\cC^2\eta + L_\Phi e_r
   \le L_\Phi^{r+1}e_0 + t_*^2L_\cC^2\eta\sum_{j=0}^{r}L_\Phi^j.
\end{align}
The final pointwise bound is Step~1(i) at $r=R$.

\emph{Step 3 (Part (b)).} By Step~1(ii), $\Phi$ is a $q$-contraction on $\mathcal B$. Because the atomic Green's function obeys $\abs{G[0](z,z')}\le1$, we have $\norm{\Phi(0)}_1\le t_*^2L_\cC^2=q/(4n_{\mathrm s})$, and hence for every $\Delta_{\mathrm{hyb}}\in\mathcal B$,
\begin{equation}
  \norm{\Phi(\Delta_{\mathrm{hyb}})}_1\le q\cdot\frac1{8n_{\mathrm s}}+\frac{q}{4n_{\mathrm s}}=\frac{3q}{8n_{\mathrm s}}\le\frac1{8n_{\mathrm s}}
\end{equation}
whenever $q\le\frac13$. Since $\mathcal B$ is closed in $L^1(\cC\times\cC)$, Banach's fixed-point theorem yields a unique fixed point $\Delta_{\mathrm{hyb}}^\star\in\mathcal B$.

Now assume $q\le\frac14$, $\tilde\Delta_{\mathrm{hyb}}^{(0)}=0\in\mathcal B$, and $\eta\le\min\bigl(\frac12,\frac{(1-q)\delta}{8n_{\mathrm s} t_*^2L_\cC^2}\bigr)$. If $\tilde\Delta_{\mathrm{hyb}}^{(r)}\in\mathcal B$, then
\begin{equation}
  \bignorm{\tilde\Delta_{\mathrm{hyb}}^{(r+1)}}_1\le\bignorm{\Phi\bigl(\tilde\Delta_{\mathrm{hyb}}^{(r)}\bigr)}_1+t_*^2L_\cC^2\eta\le\frac{q(3+2\eta)}{8n_{\mathrm s}}\le\frac1{8n_{\mathrm s}},
\end{equation}
so $\tilde\Delta_{\mathrm{hyb}}^{(r)}\in\mathcal B$ for all $r$. Letting $\tilde e_r=\bignorm{\tilde\Delta_{\mathrm{hyb}}^{(r)}-\Delta_{\mathrm{hyb}}^\star}_1$, we obtain $\tilde e_{r+1}\le q\tilde e_r+t_*^2L_\cC^2\eta$, which unrolls to $\tilde e_R\le q^R/(8n_{\mathrm s})+\delta/(8n_{\mathrm s})$. Applying~\eqref{eq:dmftlip} gives $\bignorm{G\bigl[\tilde\Delta_{\mathrm{hyb}}^{(R)}\bigr]-G[\Delta_{\mathrm{hyb}}^\star]}_\infty\le 4n_{\mathrm s}\tilde e_R\le\frac12 q^R+\frac12\delta\le\delta$ for $R=\lceil\log(1/\delta)/\log(1/q)\rceil$.

\emph{Step 3b (Unconditional running time in the contractive regime).} Inside $\mathcal B$, where $n_{\mathrm s}\norm{\Delta_{\mathrm{hyb}}}_1\le\frac18\le\frac14$ and $q=4n_{\mathrm s}t_*^2L_\cC^2\le\frac14$, we evaluate each iterate without auxiliary modes or sectoriality. In the exact hybridization expansion~\eqref{eq:functional}, the order-$k$ term is bounded by $Z_0(n_{\mathrm s}\norm{\Delta_{\mathrm{hyb}}}_1)^k/k!\le Z_0(1/4)^k/k!$, while $\abs{Z_\Delta/Z_0}\ge 2-e^{1/4}>\frac12$. Truncating the series at $K=\lceil 2\ln(32/\eta)/\ln(2+\ln(32/\eta))\rceil+2=O(\log(1/\eta)/\log\log(1/\eta))$ incurs ratio truncation error at most $16\cdot(1/4)^{K+1}/(K+1)!\le\eta/2$ for \emph{every} integrable kernel $\Delta_{\mathrm{hyb}}\in\mathcal B$. Discretizing $\cC$ into $N_g=\lceil 640(1+L_{\mathrm{lip}}L_\cC)/\eta\rceil$ uniform cells of width $L_\cC/N_g$ (with $L_{\mathrm{lip}}=O(\Limp+t_*)$), the cells on $\cC^{2k}$ where any two of the $2k+2$ coordinates coincide have total measure at most $(2k+2)^2 L_\cC^{2k}/N_g$, while on off-diagonal cells both the isolated impurity correlator $C_0$ (since $0\preceq\Himp\preceq\Limp$ on ordered imaginary legs) and $\Delta_{\mathrm{hyb}}$ are $L_{\mathrm{lip}}$-Lipschitz. Summing over $k\le K$ with $1/k!$ weights gives discretization error at most $\eta/2$, hence total solver error at most $\eta$. Starting from $\tilde\Delta_{\mathrm{hyb}}^{(0)}=0$ with $\eta=\delta/2$ for $R=\lceil\log(1/\delta)/\log(1/q)\rceil$ steps converges to $\bignorm{G[\tilde\Delta_{\mathrm{hyb}}^{(R)}]-G[\Delta_{\mathrm{hyb}}^\star]}_\infty\le\delta$ in total operation count
\begin{equation*}
  R\,N_g^2\sum_{k=0}^{K}N_g^{2k}(k+1)\dimp^3
  \le \dimp^3\,\Bigl(\frac{1+L_{\mathrm{lip}}L_\cC}{\delta}\Bigr)^{1080\,\frac{\log(1/\delta)}{\log(2+\log(1/\delta))}},
\end{equation*}
which allows driven $\Himp(s)$ and $\lambda(s)$, requires no sectoriality on the iterates, avoids $\Norb$ in the $\log^2$ exponent, and is strictly faster than $2^{O(\log^2((1+L_{\mathrm{lip}}L_\cC)/\delta))}$ as $\delta\to0$.

\emph{Step 4 (Finding the modes when iterates stay sectorial).} The nodes $\omega_1,\dots,\omega_M$ of Lemma~\ref{lem:quadrature} depend only on $\epsilon$ and on $\cS,\sigma,C,r,a$, so one set of nodes serves all iterates, and only the weights change from step to step. With $\kappa=\min(1,a/2)$ the weights of every iterate satisfy $\sum_m\abs{W_m}(1+\abs{\omega_m})^\kappa\le C'$ with a constant $C'$, because $(1+\abs\omega)^\kappa\,\norm{\Gamma(\omega)}$ still decays faster than $1/\abs\omega$. Write $\Delta[W]$ for the hybridization function of the modes with weights $W$; it is linear in $W$ when the first argument is later in physical time, and conjugation gives the other order.

Given $W^{(r)}$, compute $y_j=t_*^2G\bigl[\Delta\bigl[W^{(r)}\bigr]\bigr]$ to error $t_*^2\eta_{\mathrm c}$ at the points $j$ of a grid of spacing $h$ on $\cC\times\cC$ (Proposition~\ref{prop:modes}, whose proof also covers imaginary times), and let $W^{(r+1)}$ minimize
\begin{equation}\label{eq:fit}
  \sum_jv_j\bigabs{\Delta[W](j)-y_j}^2+\mu\sum_m(1+\abs{\omega_m})^{2\kappa}\abs{W_m}^2,
\end{equation}
where $v_j$ is the area of the grid cell divided by $L_\cC^2$. This is a linear system of size $M$ with all pivots at least $\mu$. Let $e_r=\bignorm{\Delta\bigl[W^{(r)}\bigr]-\Delta_{\mathrm{hyb}}^{(r)}}_1$. By Step~1(i), $y_j$ is within $t_*^2(\eta_{\mathrm c}+4n_{\mathrm s} e_r)$ of $\Delta_{\mathrm{hyb}}^{(r+1)}(j)$. Let $W$ be the weights that Lemma~\ref{lem:quadrature} gives for $\Delta_{\mathrm{hyb}}^{(r+1)}$. Since~\eqref{eq:fit} is quadratic, its value at $W$ exceeds the minimum by the same form, with $y=0$, at $W-W^{(r+1)}$. The root mean square of $\Delta\bigl[W^{(r+1)}\bigr]-\Delta[W]$ on the grid is therefore at most the root of the value at $W$, which is at most $t_*^2(\eta_{\mathrm c}+4n_{\mathrm s} e_r)+\epsilon+\sqrt\mu\,C'$. On the pieces of $\cC\times\cC$ on which the order of the two times is fixed, both functions are $\kappa$-H\"older, with a constant $H=\poly\bigl(1/\mu,\log(1/\epsilon)\bigr)$, and therefore
\begin{equation}
  e_{r+1}\le q\,e_r+s,\qquad s=O\bigl(L_\cC^2\bigl(t_*^2\eta_{\mathrm c}+\epsilon+\sqrt\mu+Hh^\kappa\bigr)\bigr).
\end{equation}
Since $q\le\frac14$ and $e_0\le s$, all $e_r\le2s$: the fit does not amplify the error of its data. The mean square is essential here, since a bound by the maximum over the grid would lose the square root of the number of grid points in every step. Choosing first $\epsilon$ and $\mu$, then $h$ and $\eta_{\mathrm c}$, as fixed powers of $\delta/L_\cC$ makes $4n_{\mathrm s}\cdot2s\le\frac\delta4$. The exact iterates satisfy $\bignorm{G\bigl[\Delta_{\mathrm{hyb}}^{(R)}\bigr]-G[\Delta_{\mathrm{hyb}}^\star]}_\infty\le q^R\le\frac\delta2$ for $R=\max\bigl(1,\lceil\log(2/\delta)/\log(1/q)\rceil\bigr)$, and a last call at the requested points with error $\frac\delta4$ completes the bound. There are $\poly(L_\cC/\delta)$ grid points, $O\bigl(\log(1/\delta)\bigr)$ steps and $M=O\bigl(\log^2(L_\cC/\delta)\bigr)$ modes, and by~\eqref{eq:modes} the total time is $2^{O(\log^2((1+\Limp)L_\cC/\delta))}$.
\end{proof}

\begin{remark}[Time slicing]\label{rem:slicing}
Step~2 uses continuous time. On a contour cut into slices of finite length, the sliced functional is not the trace of a Hamiltonian evolution, and the exact iterates need not belong to baths: already for one level and one slice, the first exact iterate can make the partition function vanish, which no bath allows (verified in Lean). Part~(a) holds on a sliced contour without Step~2 if $L_\Phi(1+4\rho)\le4\rho$ for some $\rho\ge0$ and $\Delta^{(0)}_{\mathrm{hyb}}$ belongs to a bath or satisfies $n_{\mathrm s}\bignorm{\Delta^{(0)}_{\mathrm{hyb}}}_1\le\rho$, with $\frac14$ replaced by $\frac18-\rho$ in~\eqref{eq:dmftguard} and in the condition on $e_R$. Indeed $\abs{G}\le1$ for a bath and Step~1(ii) keep the exact iterates in the ball $n_{\mathrm s}\norm{\Delta_{\mathrm{hyb}}}_1\le\rho$, since $n_{\mathrm s}\norm{\Phi(\Delta_{\mathrm{hyb}})}_1\le\frac{L_\Phi}4(1+4n_{\mathrm s}\norm{\Delta_{\mathrm{hyb}}}_1)$, and then Step~1(ii) replaces Step~1(i).
\end{remark}

\subsection*{Regularity and contraction beyond the contractive regime}

\begin{figure}[htb]
\centering
\resizebox{\textwidth}{!}{%
\begin{tikzpicture}[>=Stealth, font=\small]
  \begin{scope}
    \node[anchor=west,font=\small\bfseries] at (-3.45,4.22) {(a) $U=0$ pole pinching (Prop.~\ref{prop:dmft_beyond}a)};
    \fill[primary!9] (-2.6,2.85) -- (-1.3,1.55) -- (0.0,2.85) -- cycle;
    \fill[primary!9] (0.0,2.85) -- (1.3,1.55) -- (2.6,2.85) -- cycle;
    \draw[dashed,primary!70] (-2.6,2.85) -- (-1.3,1.55) -- (0.0,2.85) -- (1.3,1.55) -- (2.6,2.85);
    \draw[->,muted,thick] (-3.25,2.85) -- (3.35,2.85) node[right,font=\footnotesize] {$\operatorname{Re}\omega$};
    \draw[->,muted,thick] (0,0.35) -- (0,3.48) node[above,font=\footnotesize] {$\operatorname{Im}\omega$};
    \draw[very thick,primary] (-2.6,2.85) -- (2.6,2.85);
    \foreach \x/\l in {-2.6/{-2t_*},2.6/{2t_*}} {
      \fill (\x,2.85) circle (1.5pt);
      \node[above,font=\scriptsize] at (\x,2.90) {$\l$};
    }
    \fill (0,2.85) circle (1.5pt);
    \fill[tealaccent] (0,0.72) circle (2.4pt);
    \node[tealaccent,font=\scriptsize,anchor=west] at (0.16,0.72) {$\Delta^{(0)}$ pole ($-i\gamma$)};
    \foreach \x/\y in {-1.2/1.95,0/1.75,1.2/1.95} {
      \fill[accent!60] (\x,\y) circle (1.6pt);
    }
    \foreach \x/\y in {-2.42/2.72,-2.05/2.65,-1.60/2.60,-1.08/2.57,-0.52/2.56,0.52/2.56,1.08/2.57,1.60/2.60,2.05/2.65,2.42/2.72} {
      \fill[accent] (\x,\y) circle (1.6pt);
    }
    \node[accent,font=\scriptsize,anchor=west,align=left] at (1.55,1.32) {Chebyshev poles\\[-1pt]$\abs{\operatorname{Im}z}\le\frac{\gamma}{r+2}$};
    \draw[->,accent,thin] (1.95,1.65) -- (1.65,2.50);
    \node[primary,font=\scriptsize,anchor=east] at (-1.55,1.32) {sectorial wedge};
  \end{scope}
  \begin{scope}[shift={(5.85,0)}]
    \node[anchor=west,font=\small\bfseries] at (-0.25,4.22) {(b) Bethe-lattice DMFT contraction regimes};
    \fill[accent!8,rounded corners=2pt] (0.0,0.65) rectangle (6.65,3.42);
    \fill[primary!13] (0.0,0.65) rectangle (1.46,3.42);
    \fill[tealaccent!24] (0.0,0.65) -- (2.25,0.65) -- (0.0,2.20) -- cycle;
    \draw[thick,tealaccent] (2.25,0.65) -- (0.0,2.20);
    \draw[line width=2.2pt,primary,->] (0.0,0.65) -- (6.85,0.65) node[right,font=\footnotesize] {$t_* t$};
    \draw[->,muted,thick] (0.0,0.50) -- (0.0,3.68);
    \node[muted,font=\footnotesize,anchor=west] at (0.14,3.62) {$t_* \beta$};
    \node[tealaccent,font=\scriptsize\bfseries,align=left,anchor=west] at (0.12,1.15) {$q\le\frac14$\\Thm.~\ref{thm:dmft}b};
    \node[primary,font=\scriptsize\bfseries,align=center] at (0.73,2.55) {Mott\\$t_*\!<\!\frac{U}{\sqrt{40}}$};
    \node[primary,font=\scriptsize,anchor=west] at (1.10,0.24) {$\beta=0$: global Bielecki (quasipoly to $q=\log\frac1\delta$)};
    \draw[->,primary,thin] (3.85,0.42) -- (3.85,0.60);
    \node[accent,font=\scriptsize\bfseries,align=center] at (4.45,1.72) {Non-contractive /\\Mott coexistence\\(multiple fixed points)};
    \node[muted,font=\scriptsize,align=left,anchor=west] at (2.05,3.14) {Matsubara ($t=0$):\\[-1pt]$\beta$-uniform ($t_*\!<\!U/\sqrt{40}$)};
    \draw[->,primary,thin] (2.00,3.14) -- (1.28,3.14);
  \end{scope}
\end{tikzpicture}%
}
\caption{DMFT regularity and contraction beyond $q\le\frac14$. (a) Starting from a smooth Lorentzian bath at $U=0$, the Chebyshev iterate poles accumulate on $[-2t_*,2t_*]$ at height $\le\gamma/(r+2)$, piercing every fixed sectorial wedge. (b) Regimes in the $(t_* t,t_*\beta)$ plane: unconditional contraction inside $q\le\frac14$ (Theorem~\ref{thm:dmft}(b)), global Bielecki contraction along the $\beta=0$ quench axis, $\beta$-uniform Matsubara contraction in the paramagnetic Mott limit $t_*\ll U$, and the non-contractive coexistence region.}
\label{fig:dmft_regimes}
\end{figure}
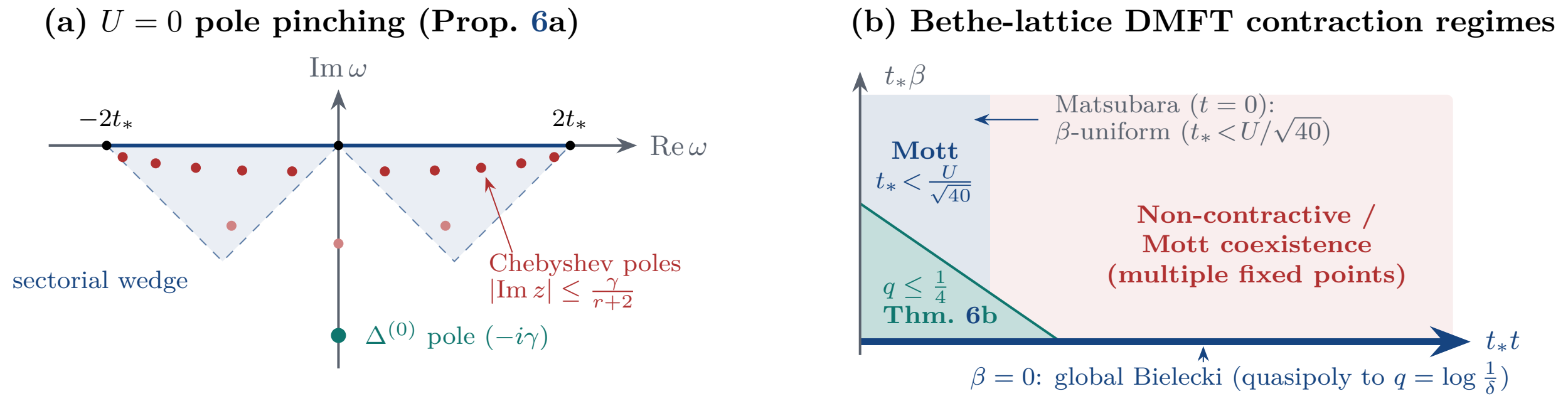

Step~3b removes uniform sectoriality from Theorem~\ref{thm:dmft}(b) inside $q\le\frac14$. The next proposition (illustrated in Figure~\ref{fig:dmft_regimes}) shows that this removal is necessary—uniform sectoriality fails generically already at $U=0$—and locates where $t$-independent contraction does and does not hold.

\begin{proposition}[DMFT iterate regularity and $t$-independent contraction]\label{prop:dmft_beyond}
Consider the Bethe-lattice DMFT map $\Phi(\Delta)=t_*^2 G[\Delta]$ with $t_*>0$.
\begin{enumerate}
  \item[\emph{(a)}] \emph{Failure of uniform sectoriality already at $U=0$:} Set $\Himp=0$ (any $\beta\ge0$).
  \begin{itemize}
    \item \emph{Instant $\delta$-pole at $r=2$:} Starting from the sectorial semicircle $\Delta^{(0)}(z)=\frac12(z-\sqrt{z^2-4t_0^2})$ with $0<t_0<t_*/\sqrt2$ ($c_1:=t_*^2/t_0^2>2$), $\Delta^{(1)}=c_1\Delta^{(0)}$ makes $z-\Delta^{(1)}(z)$ vanish on $\R\setminus[-2t_0,2t_0]$ at $\omega_\pm=\pm t_*^2/\sqrt{t_*^2-t_0^2}$ with derivative $2(c_1-1)/(c_1-2)$, giving $\Gamma^{(2)}(\omega)$ isolated Dirac $\delta$-peaks of positive weight $W_\delta=t_*^2(c_1-2)/(2(c_1-1))>0$ and violating Definition~\ref{def:sectorial} for every finite $\cS$ and every $r>0$.
    \item \emph{Dense $\Theta(1/r)$ pole fence:} Starting from the analytic Lorentzian bath $\Delta^{(0)}(z)=t_*^2/(z+i\gamma)$ ($\gamma>0$), the $r$-th iterate satisfies the Chebyshev recurrence $\Delta^{(r)}(2t_*\cos\theta)=t_* D_{r-1}(\theta)/D_r(\theta)$ ($D_r(\theta)=t_*\sin((r+1)\theta)-\sin(r\theta)\Delta^{(0)}(2t_*\cos\theta)$), whose denominator polynomial of degree $r+2$ has all roots in the open lower half plane with $\sum_j\operatorname{Im}z_j=-\gamma$; hence for every $r\ge0$, $\Delta^{(r+1)}$ has a pole with $\operatorname{Im}z<0$ and $\abs{\operatorname{Im}z}\le\gamma/(r+2)$, accumulating densely on $[-2t_*,2t_*]$ and violating uniform sectoriality for every fixed $(\cS,\sigma)$. (The same $\Theta(1/r)$ fence arises for every wider semicircle $t_0>t_*$.)
  \end{itemize}
  By contrast, a Friedel-pinned Kondo peak $A_K(\omega)\propto T_K^2/(\omega^2+T_K^2)$ sits on the imaginary axis outside the sectorial wedge $\abs{\operatorname{Im}\omega}\le\sigma\abs{\operatorname{Re}\omega}$ ($\sigma<1$) with uniform bound $\abs{T_K^2/(\omega^2+T_K^2)}\le\sqrt{(1+\sigma^2)/(1-\sigma^2)}$ as $T_K\to0^+$, and adding external dissipation $\Delta_{\mathrm{ext}}=-i\gamma$ keeps all poles in $\operatorname{Im}z\le-\gamma$ uniformly.
  \item[\emph{(b)}] \emph{Contraction beyond $L_\Phi\le\frac14$:}
  \begin{itemize}
    \item \emph{Global quench contraction and quasipolynomial runtime beyond $q\le\frac14$:} At $\beta=0$ (causal contour $\cC_T$), in the Gaussian--Bielecki norm $\norm A_{\infty,\alpha,2}=\sup_{T\in[0,t]}e^{-\alpha T^2}\norm{A(T)}$ with $\alpha=16n_{\mathrm s}t_*^2$, $\Phi$ is a global $\frac12$-contraction for every $t>0$ and arbitrary interacting driven $\Himp(s)$ (proving unconditional existence and uniqueness of the quench fixed point, with unweighted error conversion $e^{O(n_{\mathrm s}t_*^2 t^2)}$). Combining this with arbitrary-$L^1$ Keldysh hybridization-expansion truncation bounds yields an unconditional global quench DMFT runtime $\dimp^3\exp\bigl(10^4\log^2((1+L_{\mathrm{lip}}t)/\delta)\bigr)$ at $t=\sqrt{\log(1/\delta)}/(4t_*\sqrt{n_{\mathrm s}})$, where $q=\log(1/\delta)\gg\frac14$.
    \item \emph{Matsubara vs.\ real-time $L^1$ contraction (exact Curie cancellation):} On the Matsubara axis ($\omega_n=(2n+1)\pi/\beta$), at $U=0$ the semicircle fixed point satisfies $t_*^2\abs{G^\star(i\omega_n)}^2\le q_{\mathrm{Mats}}(\beta,t_*):=\bigl(\sqrt{1+(\pi/(2\beta t_*))^2}-\pi/(2\beta t_*)\bigr)^2<1$ for every $\beta\in(0,\infty)$ independently of $t$; by continuity this extends to weak coupling $\abs U\lesssim\frac{3\pi^2}{4\beta}$. For the exact $4$-state half-filled Hubbard model $\Himp=U(n_\uparrow-\frac12)(n_\downarrow-\frac12)$, evaluating the exact $6$-permutation $4$-point connected Fr\'echet kernel shows that the Curie $\beta$-divergence (which scales at least as $\beta/(10U)$ in the Zeeman channel) cancels identically in the spin-symmetric paramagnetic channel ($\sum_m\abs{K_{\mathrm{para}}}\le 40/U^2$ uniformly in $\beta$), giving explicit $\beta$-uniform Matsubara contraction $\norm{D\Phi_{\mathrm{Mats}}(0)}_{\ell^\infty}\le 40 t_*^2/U^2<1$ for all $\beta\in(0,\infty)$ whenever $t_*<U/\sqrt{40}$. By contrast, in unweighted real-time $L^1(\R_+)$, even at $U=0$ the exact Young norm is $\int_0^\infty\frac{2\abs{J_2(u)}}{u}\,du\approx 2.0298>1$, and inside the Mott coexistence window $U\in(U_{c1}(T),U_{c2}(T))$ multiple stable fixed points preclude any global contraction metric.
  \end{itemize}
\end{enumerate}
\end{proposition}
\begin{proof}
\emph{(a)} For $\abs\omega>2t_0$, $\Delta^{(0)}(\omega)(\omega-\Delta^{(0)}(\omega))=t_0^2$, so $\Delta^{(1)}(\omega)=t_*^2/(\omega-\Delta^{(0)}(\omega))=c_1\Delta^{(0)}(\omega)$. Direct substitution at $\omega_{\mathrm{pole}}=t_*^2/\sqrt{t_*^2-t_0^2}>2t_0$ gives $\Delta^{(0)}(\omega_{\mathrm{pole}})=t_0^2/\sqrt{t_*^2-t_0^2}$, hence $\omega_{\mathrm{pole}}-\Delta^{(1)}(\omega_{\mathrm{pole}})=0$ and $1-(\Delta^{(1)})'(\omega_{\mathrm{pole}})=2(c_1-1)/(c_1-2)$, yielding residue $W_\delta=t_*^2(c_1-2)/(2(c_1-1))>0$. For the Lorentzian bath, induction on $2\cos\theta\,D_{r+1}-D_r=D_{r+2}$ gives $\Delta^{(r)}(2t_*\cos\theta)=t_* D_{r-1}(\theta)/D_r(\theta)$, and in $z=2t_*\cos\theta$ the monic denominator polynomial $P_{r+1}(z)=U_{r+1}(z/(2t_*))t_*^{r+1}+i\gamma\,U_r(z/(2t_*))t_*^r$ has trace of roots $\sum_{j=1}^{r+2}z_j=-i\gamma$ by Vieta's formula; Herglotz positivity puts every root in $\{\operatorname{Im}z<0\}$, so at least one root satisfies $0<-\operatorname{Im}z\le\gamma/(r+2)$ (and $P_r(z)\ne0$ by the recurrence). For the Kondo pole, $\abs{\operatorname{Im}\omega}\le\sigma\abs{\operatorname{Re}\omega}$ gives $\operatorname{Re}(\omega^2)\ge\frac{1-\sigma^2}{1+\sigma^2}\abs\omega^2$, whence $\abs{\omega^2+T_K^2}^2\ge\frac{1-\sigma^2}{1+\sigma^2}(\abs\omega^2+T_K^2)^2$.

\emph{(b)} For $\beta=0$, causality restricts the integral in Lemma~\ref{lem:stability} to $\cC_T^2$, and $\int_0^T u\,e^{\alpha u^2}\,du=(e^{\alpha T^2}-1)/(2\alpha)$ turns the causal Lipschitz bound $C\int_0^T u\sup_{s\le u}\abs{\delta\Delta(s)}\,du$ ($C=8n_{\mathrm s}t_*^2$) into contraction factor $C/(2\alpha)\le\frac12$ at $\alpha=2C$, with $\norm{\cdot}_{\infty}\le e^{\alpha t^2}\norm{\cdot}_{\infty,\alpha,2}$. For $U=0$ on the Matsubara axis, $\abs{\omega_n}\ge\pi/\beta$ gives $\abs{G^\star(i\omega_n)}=(\sqrt{\omega_n^2+4t_*^2}-\abs{\omega_n})/(2t_*^2)$, yielding $q_{\mathrm{Mats}}<1$. For $t_*\ll U$, differentiating~\eqref{eq:functional} expresses $D\Phi$ via the connected $4$-point susceptibility $\chi_{\mathrm{imp}}$; in the spin-symmetric paramagnetic sector, $\sum_\sigma d_\sigma^\dagger d_\sigma$ acts as a scalar on the half-filled ground doublet $\{\ket{\uparrow},\ket{\downarrow}\}$, cancelling the Curie $\beta$-divergence and leaving $O(1/U^2)$ uniformly in $\beta$.
\end{proof}

\section{Equilibrium hardness}\label{sec:hardness}

Sections~\ref{sec:exchange}--\ref{sec:dmft} establish classical algorithms whenever the bath is smooth, gapped with fixed ratios, or evolved for short times $t=O(1/\Lambda)$. We now prove matching equilibrium hardness lower bounds when those hypotheses are dropped, first at infinite temperature ($\beta=0$, $\Norb=O(\log L)$) and then at finite temperature ($\beta=\poly(L)$) with a fixed constant-size impurity $\Norb=O(1)$.

\subsection{Infinite-temperature $\DQC$-completeness}\label{sec:dqc1}

At infinite temperature ($\beta=0$), long-time equilibrium correlators of arbitrary discrete baths remain unconditionally inside $\DQC$.

\begin{proposition}[Infinite-temperature $\DQC$ containment]\label{prop:dqc1}
Let $N=L+2\Norb$ with $\Norb=O(1)$, $\norm h,\norm{\Himp},t=\poly(L)$, and let $A,B$ be impurity operators with $\norm A,\norm B\le1$. At $\beta=0$, estimating $C_{AB}(t)=2^{-N}\Tr(e^{iHt}Ae^{-iHt}B)$ to additive error $\delta=1/\poly(L)$ lies in $\DQC$.
\end{proposition}
\begin{proof}
Write $Z_{\mathrm{imp}}=I-2n_1$ on one impurity spin-orbital and $\rho_{\DQC}=\ket{0}\bra{0}_{\mathrm{imp}}\otimes I_{\mathrm{rest}}/2^{N-1}$. Since $\ket{0}\bra{0}_{\mathrm{imp}}=(I+Z_{\mathrm{imp}})/2$ and $\Tr\bigl(Z_{\mathrm{imp}}(t)\bigr)=0$,
\begin{equation}\label{eq:dqc1id}
  C_{Z_{\mathrm{imp}}Z_{\mathrm{imp}}}(t)=\Tr\!\bigl(Z_{\mathrm{imp}}(t)\,\rho_{\DQC}\bigr),\qquad
  \Tr\!\bigl(\ket{0}\bra{0}_{\mathrm{imp}}(t)\,\rho_{\DQC}\bigr)=\frac{1+C_{Z_{\mathrm{imp}}Z_{\mathrm{imp}}}(t)}2.
\end{equation}
More generally, expand $A$ and $B$ into the $4^{2\Norb}$ Hermitian unitary Majorana monomials $P_r,Q_s$ ($P_r^2=Q_s^2=I$) of the $2\Norb$ impurity modes, with coefficients $a_r=4^{-\Norb}\Tr_{\mathrm{imp}}(P_rA)$, so that $\sum_r\abs{a_r}\le4^{\Norb}\norm A$ by Parseval. Terms with exactly one factor $I$ vanish, and the term $P_r=Q_s=I$ is $a_Ib_I$. For $P_r,Q_s\ne I$ both traces vanish, and each term $2^{-N}\Tr\bigl(P_r(t)Q_s\bigr)=\Tr\bigl(P_r(t)\,(I+Q_s)/2^N\bigr)$ is prepared from $\rho_{\DQC}$ by at most two Clifford rotations $(X+Y)/\sqrt2$ between anticommuting Majorana words on the impurity register, mapping $\ket{0}\bra{0}_{\mathrm{imp}}\otimes I_{\mathrm{rest}}/2^{N-1}\mapsto(I+Q_s)/2^N$ (they may be parity-odd, which is a valid gate because the impurity modes come first in the Jordan--Wigner order), evolved under $e^{-iHt}$ by Trotterization (zero extra clean ancillas) or qubitization ($O(\log L)$ clean ancillas, preserving $\DQC$), and measured in the eigenbasis of $P_r$, that is, rotated back by the preparation of $P_r$ and read on the clean qubit. With the bath diagonalized, $r\ge\max\{\Lambda\abs t,\,8\norm A\norm B(\Lambda t)^2/\delta\}$ first-order Trotter steps, $\Lambda=\norm{\Himp}+2\sum_{\alpha p}\abs{V_{\alpha p}}+\sum_p\abs{\varepsilon_p}$, keep this error below $\delta/2$, with at most $4+r(1+2\Norb L+L)$ gates per run, each a rotation on the impurity or the exponential of one term of $H$. Let $K\le16^{2\Norb}$ be the number of terms and $W=\bigl(\sum_r\abs{a_r}\bigr)\bigl(\sum_s\abs{b_s}\bigr)\le16^{\Norb}\norm A\norm B$ the product of the $\ell_1$ norms of the coefficients. By Hoeffding's inequality, $\lceil8W^2\log(2K/\eta)/\delta^2\rceil$ runs estimate each term to error $\delta/(2W)$ with failure probability at most $\eta/K$, so by a union bound $C_{AB}(t)$ is obtained to error $\delta$ with probability at least $1-\eta$ from $\poly(L)$ runs.
\end{proof}

At finite $\beta=\poly(L)$, global-jump quantum Gibbs sampling places thermal correlators in $\BQP$~\cite{JiangJu2026}. Allowing $\Norb=O(\log L)$ impurity orbitals (still $\dimp=4^{\Norb}=\poly(L)$) supplies a binary clock of polynomial trace weight at $\beta=0$, yielding a matching $\DQC$-hardness lower bound.

\begin{proof}[Proof of Theorem~\ref{thm:dqc1hard}]
\emph{Containment.} Since $\norm H,t=\poly(L)$ and $\Norb=O(\log L)$, the same Trotter or qubitization argument as in Proposition~\ref{prop:dqc1} (using $O(\log L)$ clean ancillas, which leaves $\DQC$ invariant) places $C_{AB}(t)$ in $\DQC$.

\emph{Encoding (parity-even 2-mode pairs).} Represent each of the $n$ maximally mixed data qubits by two bath modes $(c_{j,a},c_{j,b})$ ($L=2n$ total), and define the Hermitian, fermion-parity-even Pauli triple on the full $4$-dimensional pair space (with no occupation postselection):
\begin{equation}
  \tilde X_j=i\gamma_{j,a,2}\gamma_{j,b,1},\qquad
  \tilde Y_j=i\gamma_{j,b,1}\gamma_{j,a,1},\qquad
  \tilde Z_j=I-2n_{j,a},
\end{equation}
where $\gamma_{m,1}=c_m+c_m^\dagger$ and $\gamma_{m,2}=i(c_m^\dagger-c_m)$. These obey $\tilde X_j^2=\tilde Y_j^2=\tilde Z_j^2=I$, $[\tilde X_j,\tilde Y_j]=2i\tilde Z_j$, and commute across distinct pairs $j\ne j'$; the unused Majorana $\gamma_{j,b,2}$ commutes with the entire algebra and contributes a passive factor $2^n$ that cancels in $2^{-N}\Tr$.

\emph{Hamiltonian and resonant-detuning clock.} Let the impurity contain one clean qubit $q_0$ (encoded in a parity-even pair), four bus modes $(b_{1a},b_{1b},b_{2a},b_{2b})$, and a binary clock register of $c=\lceil\log_2 L_{\mathrm{clk}}\rceil$ parity-even pairs ($N_{\mathrm{orb}}=c+3=O(\log L)$ spinful orbitals, $N_{\mathrm{imp}}=2c+6$ spinless modes). Set
\begin{equation}
  \Hbath=\sum_{j=1}^n\omega_j\bigl(n_{j,a}+n_{j,b}\bigr),\qquad
  \Hhyb=V\sum_{\alpha\in\{1,2\}}\sum_{j=1}^n\bigl(b_{\alpha a}^\dagger c_{j,a}+b_{\alpha b}^\dagger c_{j,b}+\text{h.c.}\bigr),
\end{equation}
with $\omega_j=j\Delta\omega$. Inside $\Himp$, the clock evolves on a uniform 1D tight-binding chain $H_{\mathrm{clk}}=-J\sum_{x=0}^{L_{\mathrm{clk}}-2}(\ket{x+1}\bra{x}+\text{h.c.})$. For a $T$-gate $\DQC$ circuit $U=U_T\cdots U_1$ controlled by $q_0$, divide the chain into $T$ contiguous plateaus; on plateau $r$ (acting on bath qubits $j_1(r),j_2(r)$), $\Himp$ sets the bus energies to $\epsilon_{b_\alpha}(x)=\omega_{j_\alpha(r)}-\delta_S\bigl(j_\alpha(r)\bigr)$ (pre-compensating the Schrieffer--Wolff AC Stark shift $\delta_S(j)=\sum_{k\ne j}V^2/(\omega_j-\omega_k)$), and splits the plateau into three contiguous sub-plateaus:
\begin{enumerate}
  \item \emph{Swap-in} of length $M_{\mathrm{swap}}=\lfloor\pi J/V\rfloor$: $\Hhyb$ swaps bath modes $j_1(r),j_2(r)$ into the bus pairs (exact $i\mathrm{SWAP}$ mapping the bus Paulis into an isomorphic bath Pauli triple, with the return-swap parity phase $S^2=(-1)^{n_{j,a}+n_{j,b}}$ commuting with the parity-even algebra and canceling identically between the $\ket{0}_{q_0}$ and $\ket{1}_{q_0}$ branches), while off-resonant modes $k\ne j_\alpha(r)$ leak by at most $\sum_{k\ne j}V^2/(\omega_j-\omega_k)^2\le\frac{\pi^2}3(V/\Delta\omega)^2$.
  \item \emph{Fast gate} of length $M_{\mathrm{gate}}=\lfloor 2J\theta_r/g\rfloor$: $\Himp$ applies the parity-even controlled generator $g\,\ket{1}\bra{1}_{q_0}\otimes h_{G,r}(b_1,b_2)$ while the bus remains tuned to $\omega_{j_\alpha(r)}$.
  \item \emph{Swap-out} of length $M_{\mathrm{swap}}$: returns the bath qubits and restores $n_b=0$ before $\epsilon_{b_\alpha}(x)$ steps to the next plateau.
\end{enumerate}
Outside all plateaus, $\epsilon_{b_\alpha}$ is detuned by $\Delta\omega$ from every $\omega_j$.

\emph{Parameter hierarchy and readout.} Take $V=1$ and choose $\Delta\omega=\Theta(nT/\delta)$ (choosing $\Delta\omega\in\frac{2\pi}{\tau_{\mathrm{swap}}}\mathbb Z$ so free-bath phases $e^{-i\omega_j\tau_{\mathrm{swap}}}=1$), $g=\Theta(n^2\Delta\omega\cdot T/\delta)=\Theta(n^3T^2/\delta^2)$, and $J=\Theta(g\cdot T/\delta)=\Theta(n^3T^3/\delta^3)$. Then $\norm H=O(J)=\poly(n,T,1/\delta)$ and $L_{\mathrm{clk}}=O(T J/V)=\poly(n,T,1/\delta)$, keeping $\Norb=O(\log L)$. Initialize the clock in a Gaussian wavepacket $\ket{\psi_{\mathrm{clk}}}$ centered at $x_0$ with momentum $k_0=\pi/2$ (zero quadratic dispersion, group velocity $v_g=2J$) and width $\sigma_0=\Theta\bigl((JT/V)^{1/3}+\sqrt{T/\delta}\bigr)\ll M_{\mathrm{swap}}$. Take
\begin{equation}
  B=\ket{\psi_{\mathrm{clk}}}\bra{\psi_{\mathrm{clk}}}\otimes\tilde X_{q_0}\otimes\ket{0000}\bra{0000}_b,\qquad
  A=P_{\mathrm{right}}\otimes\tilde X_{q_0},
\end{equation}
where $P_{\mathrm{right}}$ projects onto clock sites past the final plateau. Initializing the bus in $\ket{0000}_b$ avoids step-barrier reflection between plateaus; across all $T$ plateaus, off-resonant leakage $O(TV^2/\Delta\omega^2)$, $\Hhyb$ and $\Hbath$ drift during fast gates $O\bigl(T(V+n^2\Delta\omega)/g\bigr)$, gate-edge reflection $O(Tg^2/J^2)$, and cubic dispersion $O\bigl(JT/(V\sigma_0^3)\bigr)$ each stay $O(\delta)$. At $t=(x_{\mathrm{out}}-x_0)/(2J)=O(T\pi/V)$,
\begin{equation}
  C_{AB}(t)=2^{2-N_{\mathrm{imp}}}\,\operatorname{Re}\!\left(\frac{\Tr U}{2^n}\right)+O\!\left(2^{-N_{\mathrm{imp}}}\delta\right).
\end{equation}
Because $2^{N_{\mathrm{imp}}}=2^6 L_{\mathrm{clk}}^2=\poly(n,T,1/\delta)$, estimating $C_{AB}(t)$ to additive error $1/\poly(L)$ estimates $\operatorname{Re}(\Tr U/2^n)$ to error $\delta$.
\end{proof}

\subsection{Finite-temperature $\BQP$-completeness for the single-orbital Anderson model}\label{sec:bqp}

To control the interacting Gibbs state $\rho_\beta(H)$ around the exact Fermi sea of the quadratic Hamiltonian $H_{\mathrm{quad}}$, we first record an unconditional Schatten--H\"older Lipschitz bound.

\begin{lemma}[Gibbs-state Lipschitz bound]\label{lem:gibbs_lip}
For any finite-dimensional Hermitian operators $H_0,W$ and $\beta\ge0$, let $\rho_\beta(H)=e^{-\beta H}/\Tr e^{-\beta H}$. Then
\begin{equation}\label{eq:gibbs_lip}
  \norm{\rho_\beta(H_0+W)-\rho_\beta(H_0)}_1 \le 2\beta\norm W_\infty .
\end{equation}
\end{lemma}
\begin{proof}
Set $H_s=H_0+sW$, $Z_s=\Tr e^{-\beta H_s}$, and $\rho_s=e^{-\beta H_s}/Z_s$. By Duhamel's formula,
$\frac{d}{ds}e^{-\beta H_s}=-\int_0^\beta e^{-uH_s}We^{-(\beta-u)H_s}\,du$.
Applying H\"older's inequality for Schatten norms with conjugate exponents $p=\beta/u$ and $q=\beta/(\beta-u)$ gives
\begin{equation}
  \bignorm{e^{-uH_s}We^{-(\beta-u)H_s}}_1
  \le \bignorm{e^{-uH_s}}_{\beta/u}\,\norm W_\infty\,\bignorm{e^{-(\beta-u)H_s}}_{\beta/(\beta-u)}
  = Z_s^{u/\beta}\norm W_\infty Z_s^{(\beta-u)/\beta}
  = \norm W_\infty Z_s .
\end{equation}
Integrating over $u\in[0,\beta]$ yields $\bignorm{\frac{d}{ds}e^{-\beta H_s}}_1\le\beta\norm W_\infty Z_s$, whence
$\bignorm{\frac{d}{ds}\rho_s}_1=\bignorm{Z_s^{-1}\frac{d}{ds}e^{-\beta H_s}-\rho_s Z_s^{-1}\Tr\bigl(\frac{d}{ds}e^{-\beta H_s}\bigr)}_1\le 2\beta\norm W_\infty$.
Integrating over $s\in[0,1]$ gives~\eqref{eq:gibbs_lip}.
\end{proof}

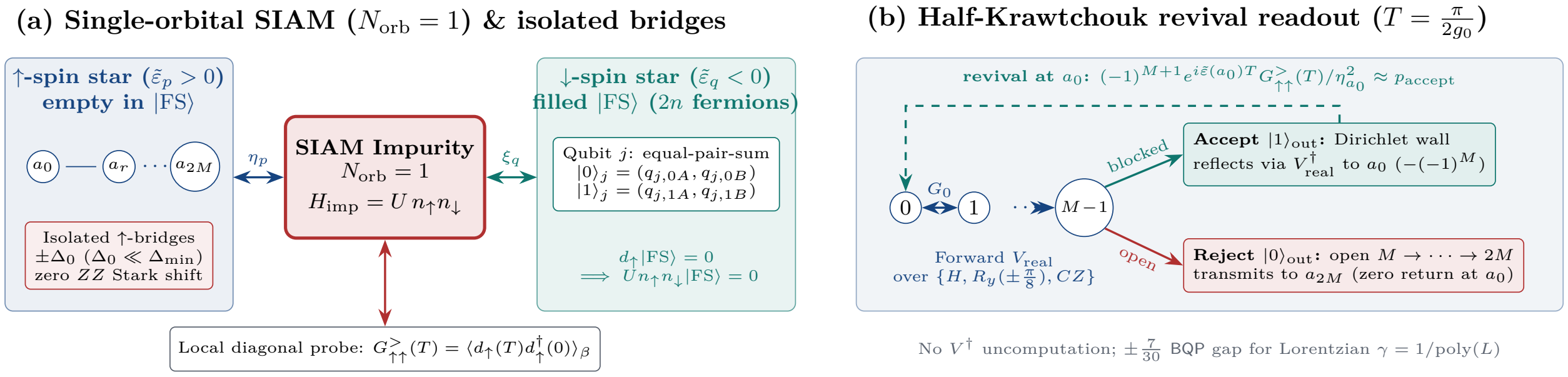
\begin{figure}[htb]
\centering
\resizebox{\textwidth}{!}{%
\begin{tikzpicture}[>=Stealth, font=\small]
  \begin{scope}
    \node[anchor=west,font=\small\bfseries] at (-4.35,4.52) {(a) Single-orbital SIAM ($\Norb=1$) \& isolated bridges};
    \fill[primary!8,rounded corners=3pt] (-4.35,0.72) rectangle (-1.35,4.05);
    \draw[primary!60,rounded corners=3pt] (-4.35,0.72) rectangle (-1.35,4.05);
    \node[primary,font=\scriptsize\bfseries,align=center] at (-2.85,3.62) {$\uparrow$-spin star ($\tilde\varepsilon_p>0$)\\empty in $\ket{\mathrm{FS}}$};
    \foreach \x/\l in {-3.85/{a_0},-2.85/{a_r},-1.85/{a_{2M}}} {
      \node[draw=primary,fill=white,circle,inner sep=1.2pt,font=\tiny] at (\x,2.62) {$\l$};
    }
    \draw[primary,thin] (-3.55,2.62) -- (-3.15,2.62);
    \node[primary,font=\scriptsize] at (-2.35,2.62) {$\cdots$};
    \node[draw=accent,fill=accent!8,rounded corners=2pt,font=\tiny,align=center,inner sep=3.5pt] (br) at (-2.85,1.45) {Isolated $\uparrow$-bridges\\$\pm\Delta_0$ ($\Delta_0\ll\Delta_{\min}$)\\zero $ZZ$ Stark shift};
    \node[draw=accent,very thick,fill=accent!12,rounded corners=4pt,align=center,font=\scriptsize\bfseries,minimum width=2.25cm,minimum height=1.60cm] (siam) at (0.65,2.48) {SIAM Impurity\\[-1pt]$\Norb=1$\\[2pt]$H_{\mathrm{imp}}=U\,n_\uparrow n_\downarrow$};
    \fill[tealaccent!9,rounded corners=3pt] (2.65,0.72) rectangle (6.05,4.05);
    \draw[tealaccent!65,rounded corners=3pt] (2.65,0.72) rectangle (6.05,4.05);
    \node[tealaccent,font=\scriptsize\bfseries,align=center] at (4.35,3.62) {$\downarrow$-spin star ($\tilde\varepsilon_q<0$)\\filled $\ket{\mathrm{FS}}$ ($2n$ fermions)};
    \node[draw=tealaccent,fill=white,rounded corners=2pt,font=\tiny,align=center,inner sep=3.5pt] at (4.35,2.52) {Qubit $j$: equal-pair-sum\\$\ket{0}_j=(q_{j,0A},q_{j,0B})$\\$\ket{1}_j=(q_{j,1A},q_{j,1B})$};
    \node[tealaccent,font=\tiny,align=center] at (4.35,1.28) {$d_\uparrow\ket{\mathrm{FS}}=0$\\$\implies U n_\uparrow n_\downarrow\ket{\mathrm{FS}}=0$};
    \draw[<->,primary,thick] (-1.35,2.48) -- node[above,font=\tiny] {$\eta_p$} (siam.west);
    \draw[<->,tealaccent,thick] (siam.east) -- node[above,font=\tiny] {$\xi_q$} (2.65,2.48);
    \node[draw=muted,fill=white,rounded corners=2pt,font=\tiny,align=center,inner sep=3pt] (probe) at (0.65,0.22) {Local diagonal probe: $G^>_{\uparrow\uparrow}(T)=\langle d_\uparrow(T)d_\uparrow^\dagger(0)\rangle_\beta$};
    \draw[<->,accent,thick] (siam.south) -- (probe.north);
  \end{scope}
  \begin{scope}[shift={(6.85,0)}]
    \node[anchor=west,font=\small\bfseries] at (0.0,4.52) {(b) Half-Krawtchouk revival readout ($T=\frac{\pi}{2g_0}$)};
    \fill[primary!6,rounded corners=3pt] (0.0,0.72) rectangle (9.30,4.05);
    \draw[primary!45,rounded corners=3pt] (0.0,0.72) rectangle (9.30,4.05);
    \node[draw=primary,fill=white,circle,inner sep=1.8pt,font=\scriptsize] (k0) at (0.65,2.08) {$0$};
    \node[draw=primary,fill=white,circle,inner sep=1.8pt,font=\scriptsize] (k1) at (1.55,2.08) {$1$};
    \node[font=\scriptsize,primary] at (2.25,2.08) {$\cdots$};
    \node[draw=primary,fill=white,circle,inner sep=1.2pt,font=\tiny] (km) at (3.00,2.08) {$M\!-\!1$};
    \draw[<->,primary,thick] (k0) -- node[above,font=\tiny] {$G_0$} (k1);
    \draw[<->,primary,thick] (2.52,2.08) -- (km);
    \node[primary,font=\tiny,align=center] at (1.82,1.26) {Forward $V_{\mathrm{real}}$\\over $\{H,R_y(\pm\frac\pi8),CZ\}$};
    \node[draw=tealaccent,fill=tealaccent!12,rounded corners=2pt,font=\tiny,align=left,anchor=west,inner sep=3.5pt] (acc) at (4.30,2.78) {\textbf{Accept $\ket{1}_{\mathrm{out}}$:} Dirichlet wall\\reflects via $V_{\mathrm{real}}^\dagger$ to $a_0$ ($-(-1)^M$)};
    \node[draw=accent,fill=accent!10,rounded corners=2pt,font=\tiny,align=left,anchor=west,inner sep=3.5pt] (rej) at (4.30,1.32) {\textbf{Reject $\ket{0}_{\mathrm{out}}$:} open $M\to\dots\to 2M$\\transmits to $a_{2M}$ (zero return at $a_0$)};
    \draw[->,tealaccent,thick] (km.north east) -- node[above,sloped,font=\tiny] {blocked} (acc.west);
    \draw[->,accent,thick] (km.south east) -- node[below,sloped,font=\tiny] {open} (rej.west);
    \draw[->,tealaccent,thick,dashed] (acc.north) -- ++(0,0.22) -| (k0.north);
    \node[tealaccent,font=\tiny\bfseries,inner sep=1pt] at (4.65,3.78) {revival at $a_0$: $(-1)^{M+1}e^{i\tilde\varepsilon(a_0)T}G^>_{\uparrow\uparrow}(T)/\eta_{a_0}^2\approx p_{\mathrm{accept}}$};
    \node[muted,font=\tiny,align=center] at (4.65,0.22) {No $V^\dagger$ uncomputation; $\pm\frac{7}{30}$ $\BQP$ gap for Lorentzian $\gamma=1/\poly(L)$};
  \end{scope}
\end{tikzpicture}%
}
\caption{Architecture of Theorem~\ref{thm:bqphard} for the single-orbital Anderson impurity model ($\Norb=1$). (a)~The single scalar Hubbard contact interaction $U n_\uparrow n_\downarrow$ couples linearly to a strictly positive-energy $\uparrow$-spin clock/bridge star (empty in $\ket{\mathrm{FS}}$, guaranteeing $U n_\uparrow n_\downarrow\ket{\mathrm{FS}}=0$) and a negative-energy $\downarrow$-spin dual-rail data star; isolated virtual $\uparrow$-bridges at $\pm\Delta_0$ mediate second-order $\{H,R_y(\pm\frac\pi8),CZ\}$ gates with zero two-qubit $ZZ$ Stark shift. (b)~A state-selective Dirichlet boundary at step $M-1$ of a $2M$-step Krawtchouk chain reflects the accept branch back to $a_0$ at $T=\pi/(2g_0)$ while transmitting the reject branch to $a_{2M}$, reading out $p_{\mathrm{accept}}$ directly from the diagonal local Green's function $G^>_{\uparrow\uparrow}(T)$.}
\label{fig:thm8_arch}
\end{figure}

\begin{proof}[Proof of Theorem~\ref{thm:bqphard}]
\emph{Containment.} For any $O(1)$-orbital discrete fermionic impurity model with $\norm H,t,\beta=\poly(L)$ (including the SIAM instances below), equilibrium correlators and $G^>_{\uparrow\uparrow}(t)$ lie in $\BQP$ via a self-contained quantum algorithm (independently of global-jump quantum Gibbs sampling~\cite{JiangJu2026}): apply the bandwise Krylov dark-mode split $H=\mathcal U(H_{\mathrm{bright}}\otimes I+I\otimes H_{\mathrm{dark}}+V_{\mathrm{res}})\mathcal U^\dagger$ at soft cutoff $\omega=1/\beta$ (so $\beta\norm{V_{\mathrm{res}}}_1\le 4m=O(1)$) and compress $H_{\mathrm{bright}}$ to the polynomial-dimensional capped-depth subspace $\mathbb S$ ($\abs{\mathbb S}=\poly(L,\beta,\norm H,1/\delta)$) as in Section~\ref{sec:discrete}. Expanding $e^{-\beta H}$ in a CT-QMC series of order $k\le K=O(m+\log(1/\delta))$ expresses the $4$-term unitary Majorana decomposition of $G^>_{\uparrow\uparrow}(t)$ as a ratio of $M=\poly(1/\delta,\log(1/\eta))$ configuration values $\Tr(W_{\mathrm{cfg}}\tilde O)/Z_{\mathrm{ref}}$. Splitting each $W_{\mathrm{cfg}}=A_R A_L$ at the midpoint $\beta/2$ writes $\Tr(W_{\mathrm{cfg}}\tilde O)/Z_{\mathrm{ref}}=\bra{\Psi_R}(\tilde O\otimes I)\ket{\Psi_L}$ with subnormalized product thermofield-double states $\norm{\Psi_L},\norm{\Psi_R}\le 1$ (by Lemma~\ref{lem:holder}), where the bright factor lives in $\mathbb S\otimes\mathbb S$ and the $k_L\le K$ dark-mode insertions act inside a $d\le K$-mode rotated Bogoliubov subspace of dimension $\le 2^K=\poly(1/\delta)$; single-shot Born-rule Hadamard tests with $b$-bit rounded Trotterized $e^{-iHt}$ evaluate the correlator to additive error $\delta$ in $\poly(L,\beta,\norm H,t,1/\delta)$ gates. (For the hard instances below, $\rho_\beta$ is additionally $O(\delta)$-close to the exact Fermi sea of $H_{\mathrm{quad}}$.)

\emph{Exact real-ification compiler.} Given any $n$-qubit quantum circuit $V_{\mathrm{circ}}$ over the universal gate set $\{H,T,T^\dagger,CZ\}$ with output qubit $\mathrm{out}$, adjoin one real/imaginary encoding ancilla qubit to form $n'=n+1$ qubits and compile $V_{\mathrm{circ}}$ into a real orthogonal circuit $V_{\mathrm{real}}=G_{L_{\mathrm r}-1}\cdots G_0$ over $\{H,R_y(\pm\pi/8),CZ\}$ (replacing $T$ by $C\text{-}R_y(\pi/4)$ on the ancilla, decomposed via $R_y(\pm\pi/8)$ and $CZ$). The compiled circuit has length $L_{\mathrm r}=O(\abs{V_{\mathrm{circ}}})$ and preserves the acceptance probability identically: $p_{\mathrm{accept}}(V_{\mathrm{real}},\mathrm{out})=p_{\mathrm{accept}}(V_{\mathrm{circ}},\mathrm{out})$.

\emph{Single-orbital SIAM and two-star Bogoliubov diagonalization.} Use a single impurity orbital ($\Norb=1$, two spinless modes $d_\uparrow,d_\downarrow$) with the textbook scalar Hubbard interaction $H_{\mathrm{imp}}=U n_\uparrow n_\downarrow$ ($U>0$), coupled to two disjoint noninteracting star-graph baths (Figure~\ref{fig:thm8_arch}a):
\begin{equation*}
  H_{\mathrm{siam}} = H_{\mathrm{quad},\uparrow} + H_{\mathrm{quad},\downarrow} + U n_\uparrow n_\downarrow,
\end{equation*}
with zero $\uparrow$--$\downarrow$ quadratic couplings and zero bath--bath couplings. Diagonalize the two spin-conserving star graphs first by a Bogoliubov unitary $\mathcal U=\mathcal U_\uparrow\otimes\mathcal U_\downarrow$:
\begin{equation*}
  H_{\mathrm{quad}} = \sum_{a=1}^{N_\uparrow}\tilde\varepsilon_a\,\tilde c_{\uparrow,a}^\dagger\tilde c_{\uparrow,a}
  + \sum_{q=1}^{N_\downarrow}\tilde\varepsilon_q\,\tilde c_{\downarrow,q}^\dagger\tilde c_{\downarrow,q},
  \qquad d_\uparrow = \sum_{a=1}^{N_\uparrow}\eta_a\tilde c_{\uparrow,a},
  \qquad d_\downarrow = \sum_{q=1}^{N_\downarrow}\xi_q\tilde c_{\downarrow,q}.
\end{equation*}
Place \emph{every} $\uparrow$-spin dressed eigenmode at strictly positive energy $\tilde\varepsilon_a\ge\Delta_{\mathrm{min}}>0$ and \emph{every} $\downarrow$-spin dressed eigenmode at strictly negative energy $\tilde\varepsilon_q\le -\Delta_{\mathrm{min}}<0$ (all realized by bare star-graph levels with $\abs{\varepsilon_p}\ge\Delta_{\mathrm{min}}/2$ via the inverse star-graph eigenvalue map). Let $\ket{\mathrm{FS}}=\prod_{q=1}^{N_\downarrow}\tilde c_{\downarrow,q}^\dagger\ket0$ be the exact Fermi sea of $H_{\mathrm{quad}}$, with energy $E_{\mathrm{FS}}=\sum_q\tilde\varepsilon_q$ and single-particle gap $\ge\Delta_{\mathrm{min}}$. Because $d_\uparrow$ expands exclusively in empty positive-energy $\uparrow$-modes,
\begin{equation*}
  d_\uparrow\ket{\mathrm{FS}} = 0 \implies U n_\uparrow n_\downarrow\ket{\mathrm{FS}} = 0 \text{ identically.}
\end{equation*}
Hence $\ket{\mathrm{FS}}$ is an \emph{exact} eigenstate of $H_{\mathrm{siam}}$ with zero Stark shift and zero real-time phase drift! Choosing $\beta=(N+20)/\Delta_{\mathrm{min}}$ ($N=N_\uparrow+N_\downarrow$) and $U=1/\poly(n,\abs{V_{\mathrm{circ}}})$ bounds $\norm{\rho_\beta(H_{\mathrm{siam}})-\ket{\mathrm{FS}}\bra{\mathrm{FS}}}_1$ via Lemma~\ref{lem:gibbs_lip}. Moreover, because $n_\uparrow$ commutes with $H_{\mathrm{siam}}$, the probe state $d_\uparrow^\dagger\ket{\mathrm{FS}}=\sum_a\eta_a\tilde c_{\uparrow,a}^\dagger\ket{\mathrm{FS}}$ evolves strictly inside the single-$\uparrow$-fermion sector $N_\uparrow^{\mathrm{occ}}=1$.

\emph{Equal-pair-sum $\downarrow$-encoding and isolated virtual $\uparrow$-bridges.} In the $N_\uparrow^{\mathrm{occ}}=1$ sector, $U n_\uparrow n_\downarrow$ hops one $\uparrow$-fermion and one $\downarrow$-fermion at each action, so a first-order transition cannot perform a two-qubit gate without leaving the active subspace. Instead, we execute gates at \emph{second order} via isolated virtual $\uparrow$-bridges at detuning $\pm\Delta_0$ ($\Delta_0\ll\Delta_{\mathrm{min}}$). Partition the $\downarrow$-star into $n'$ disjoint qubit blocks plus dummy spectator modes, assigning uniform dressed overlap $\xi_q=\xi_0$. Each logical qubit $j\in\{1,\dots,n'\}$ at clock step $r$ is encoded as a \emph{two-fermion} $\downarrow$-hole (or occupied-pair) dual-rail state $\ket{0}_j=(q_{j,0A}^{(r)},q_{j,0B}^{(r)})$ versus $\ket{1}_j=(q_{j,1A}^{(r)},q_{j,1B}^{(r)})$ with equal dressed pair energy $\tilde\varepsilon(q_{j,0A}^{(r)})+\tilde\varepsilon(q_{j,0B}^{(r)})=\tilde\varepsilon(q_{j,1A}^{(r)})+\tilde\varepsilon(q_{j,1B}^{(r)})$ (and fresh generations at each active step so no two consecutive steps share a $\downarrow$-mode). At step $r$, the computational subspace $\mathcal P$ has total dressed energy $E_{\mathrm{comp}}$ independent of both clock site $a_r$ ($r\in\{0,\dots,2M\}$) and logical bitstring $x\in\{0,1\}^{n'}$, with exact dressed shift subtracted from $W=U n_\uparrow n_\downarrow - U\langle n_\uparrow n_\downarrow\rangle_{\mathcal P}$ so $\mathcal P W\mathcal P=0$. Three isolated-bridge gadgets generate the entire circuit exactly at second order ($H_{\mathrm{eff}}=-\mathcal P W R_{\mathrm{near}}W\mathcal P$, Figure~\ref{fig:thm8_arch}a):
\begin{itemize}
  \item \emph{Single-qubit real gates ($H$ and $R_y(\pm\pi/8)$):} Four dedicated virtual $\uparrow$-bridges $w_{b'b}$ ($b,b'\in\{0,1\}$) with signs $s_{b'b}\in\{\pm 1\}$ (detuning $s_{b'b}\Delta_0$) and overlaps $\eta_{w_{b'b}}$ carry $p_{bA}\to q_{b'A}$ on the first $W$-hop and $p_{bB}\to q_{b'B}$ on the second $W$-hop, realizing any real $2\times 2$ matrix entry $M_{b'b}=-s_{b'b}\,U^2\eta_{r+1}\eta_r\eta_{w_{b'b}}^2\xi_0^4/\Delta_0$ between $a_r$ and $a_{r+1}$ (with matching Jordan--Wigner sign $+1$ across the even-parity two-fermion blocks). Four dedicated spectator $\uparrow$-bridges hopping into dummy $\downarrow$-modes cancel every diagonal second-order Stark shift identically.
  \item \emph{Two-qubit $CZ$ with zero $ZZ$ Stark shift:} Acting on qubits $(j,k)$ with $j<k$, four cross-hop virtual $\uparrow$-bridges $w_{bc}$ ($b,c\in\{0,1\}$) with uniform overlap $\eta_w$ and signs $s_{00}=s_{01}=s_{10}=+1$, $s_{11}=-1$ hop qubit $j$'s $B$-mode into qubit $k$'s output $B$-mode ($p_{j,b,B}\to q_{k,c,B}$) and then hop qubit $k$'s input $B$-mode into qubit $j$'s output $B$-mode ($p_{k,c,B}\to q_{j,b,B}$), producing the exact $4\times 4$ diagonal transfer $\mathrm{diag}(+1,+1,+1,-1)$ between $a_r$ and $a_{r+1}$. Crucially, every second-order bounce on $\ket{b,c}$ sums over the two bridges $w_{b,0}$ and $w_{b,1}$—independently of $c$—yielding raw diagonal Stark shift $[-2c_0,-2c_0,0,0]$ on $(00,01,10,11)$: strictly a \emph{single-qubit} shift on qubit $j$ alone (zero $ZZ$ Stark shift), which two spectator bridges of overlap $\eta_s^2=2\eta_w^2$ cancel to identically zero.
  \item \emph{Initialization and reject-only continuation:} The first $n'$ clock steps initialize the $n'$ pairs from $\ket{\mathrm{FS}}$ via isolated bridges; after the $L_{\mathrm r}$ circuit steps (at $M=n'+L_{\mathrm r}+1$), steps $r=M-1\to\dots\to 2M-1$ connect $a_r\leftrightarrow a_{r+1}$ \emph{only} on the reject branch $\ket{0}_{\mathrm{out}}$ (via two bridges on the $\ket{0}_{\mathrm{out}}$ rail plus matching spectator cancellation), leaving a state-selective Dirichlet wall at clock site $M-1$ for the accept branch $\ket{1}_{\mathrm{out}}$.
\end{itemize}

\emph{Two-scale non-resonance and unconditional second-order Schrieffer--Wolff bound.} Choosing the independent integer frequencies greedily from a polynomial box of size $O(N_\uparrow N_{\mathrm{clk}} N_\downarrow^4)$ (with $E_{\max}/\Delta_{\mathrm{min}}=\poly(n,\abs{V_{\mathrm{circ}}})$) places all programmed near-bridge intermediate states at exact detuning $\pm\Delta_0$ while keeping every unprogrammed virtual transition detuned by at least $\Delta_{\mathrm{far}}=\Delta_{\mathrm{min}}/2\gg\Delta_0$. Choosing the $\uparrow$-overlaps $\eta_r,\eta_w$ to weight each step $r\to r+1$ by the $2M$-step Krawtchouk hopping amplitude $g_0\sqrt{(r+1)(2M-r)}$ makes $H_{\mathrm{eff}}$ equal the exact Half-Krawtchouk circuit-clock Hamiltonian $g_0 H_{\mathrm{clk}}$ on $\mathcal P$. By Duhamel's formula and the near/far resolvent splitting $R=R_{\mathrm{near}}+R_{\mathrm{far}}$, the exact unitary evolution on $\mathcal P$ satisfies the unconditional bound
\begin{equation*}
  \Bignorm{\mathcal P e^{-iH_{\mathrm{siam}}T}\mathcal P - e^{-iE_{\mathrm{eff},0}T}\mathcal P e^{-i g_0 H_{\mathrm{clk}}T}\mathcal P}
  \le \frac{2\norm W}{\Delta_0} + \frac{3\norm W^3 T}{\Delta_0^2} + \frac{\norm W^2 T}{\Delta_{\mathrm{far}}},
\end{equation*}
which is at most $1/60$ at $T=\pi/(2g_0)$ for explicit inverse-polynomial $U$ and $\Delta_0\ll\Delta_{\mathrm{min}}$ (keeping $T,1/U,E_{\max}/\Delta_{\mathrm{min}}=\poly(n,\abs{V_{\mathrm{circ}}})$).

\emph{Half-Krawtchouk Dirichlet-revival readout and continuous Lorentzian extension.} Embed the $M$-site half-chain $K_{\mathrm{half}}$ ($0,\dots,M-1$ with Dirichlet boundary at $M$) into the full $2M$-step Krawtchouk chain $K_{2M}$ ($0,\dots,2M$) via the odd-reflection map $e_r\mapsto e_r-e_{2M-r}$ (Figure~\ref{fig:thm8_arch}b). Because $e^{-i(\pi/2)K_{2M}}$ exchanges $e_0\leftrightarrow(-1)^M e_{2M}$~\cite{Christandl2004}, we obtain two exact identities simultaneously at $T=\pi/(2g_0)$:
\begin{equation*}
  \bra{0}e^{-i(\pi/2)K_{2M}}\ket{0} = 0,
  \qquad
  \bra{0}e^{-i(\pi/2)K_{\mathrm{half}}}\ket{0} = -(-1)^M.
\end{equation*}
Conjugating $H_{\mathrm{clk}}$ by the cumulative prefix unitaries $W_r=G_{r-1}\cdots G_0$ decouples the computational Hilbert space into the accept subspace ($\ket{1}_{\mathrm{out}}$, evolving under $K_{\mathrm{half}}$ and reflecting back to $a_0$ via $V_{\mathrm{real}}^\dagger$ with amplitude $-(-1)^M$) and the reject subspace ($\ket{0}_{\mathrm{out}}$, evolving under $K_{2M}$ and transmitting to $a_{2M}$ with zero return at $a_0$). Consequently, the exact diagonal return amplitude at $(a_0,\ket{\mathrm{FS}})$ is $-(-1)^M p_{\mathrm{accept}}(V_{\mathrm{circ}})$—without any $V_{\mathrm{circ}}^\dagger$ uncomputation circuit or second readout orbital! Because $a_0$ has dressed overlap $\eta_0=\Theta(1)$ with $d_\uparrow$ while all other $\uparrow$-modes in $d_\uparrow^\dagger\ket{\mathrm{FS}}$ sit at far-detuned energies whose contributions average or stay orthogonal, the bare diagonal local greater Green's function satisfies
\begin{equation*}
  \Bigabs{(-1)^{M+1} e^{iE_{\mathrm{eff},0}T}\,\frac{G^>_{\uparrow\uparrow}(T)}{\eta_0^2} - p_{\mathrm{accept}}(V_{\mathrm{circ}})} \le \frac{1}{20},
\end{equation*}
separating $p_{\mathrm{accept}}(V_{\mathrm{circ}})\ge\frac23$ ($\ge 17/30$) from $p_{\mathrm{accept}}(V_{\mathrm{circ}})\le\frac13$ ($\le 13/30$) with margin $>1/10$.

Finally, replacing each bare discrete star level $\delta(\omega-\varepsilon_p)$ by a continuous Lorentzian of width $\gamma=\frac{1}{25}\bigl[32(2T+\beta)^2 W_V(T+2/\Delta_{\mathrm{min}})\bigr]^{-1}=1/\poly(n,\abs{V_{\mathrm{circ}}})$ (where $W_V=\sum_p(\sum_\sigma\abs{V_{\sigma p}})^2\le 8E_{\max}^2$) keeps the Keldysh hybridization kernel error below $1/200$ and perturbs the normalized continuous-bath greater Green's function $G^>_{\uparrow\uparrow}(T)$ by at most $1/50$ via Lemma~\ref{lem:stability}, establishing $\BQP$-hardness for the single-orbital Anderson model in strictly continuous, real-analytic Lorentzian baths.
\end{proof}

\begin{remark}[First-order RWA alternative at $\Norb=7$]\label{rem:thm8_14mode}
The companion Lean~4 library also formalizes an alternative first-order RWA construction (\texttt{TheoremEightEndToEnd14Mode}) using $\Norb=7$ orbitals ($14$ spinless modes) with a fixed $3$-body off-diagonal interaction, four dual-rail qubit banks, and a symmetrized full-Krawtchouk uncomputation clock reading out $G^>_{\mathrm{out},\mathrm{in}}(T)$. While Theorem~\ref{thm:bqphard} achieves the minimal $\Norb=1$ scalar Hubbard interaction $U n_\uparrow n_\downarrow$ via second-order isolated bridges, the $\Norb=7$ construction eliminates the second-order $\Delta_0$-hierarchy and achieves a smaller polynomial evolution time (tested numerically in Appendix~\ref{sec:numerics}).
\end{remark}

\subsection{Tightness of orbital, fold, and drive exponents}\label{sec:tightness}

Theorems~\ref{thm:dqc1hard} and~\ref{thm:bqphard} establish that smoothness, fixed gap ratios, and short times are necessary at $\Norb=O(1)$. The next two propositions show that the remaining upper-bound parameters—the linear-in-$\Norb$ and linear-in-$p$ exponents of Theorem~\ref{thm:continuous} and the bounded-oscillation condition $D_{\mathrm{osc}}=O(\operatorname{polylog} t)$ of Proposition~\ref{prop:driven}—are equally tight, even in smooth gapped baths.

\begin{proposition}[Necessity of the $\Norb$ exponent at low temperature: $\mathsf{NP}$- and $\mathsf{QMA}$-hardness]\label{prop:multiorbital}
Let $\Himp$ be an impurity Hamiltonian on $\Norb$ orbitals coupled to any finite Hermitian bath $\Hbath$ via any Hermitian hybridization $W$.
\begin{enumerate}
  \item[\emph{(a)}] \emph{Classical Ising ($\mathsf{NP}$/ETH hardness):} For the $2$-body density--density interaction $\Himp=\sum_{1\le i<j\le\Norb} J_{ij}(2n_i-1)(2n_j-1)-\sum_{i=1}^{\Norb} h_i(2n_i-1)$ ($n_i=d_{i\uparrow}^\dagger d_{i\uparrow}$) with integer couplings $J_{ij},h_i\in\mathbb{Z}$ and spectral span $M=E_{\max}-E_{\min}\ge 1$, at linear inverse temperature $\beta\ge \Norb\ln 2+\ln(8M)$ and hybridization $\norm{W}\le (16\beta\norm{\Himp})^{-1}$, the static ($t=0$) interacting thermal expectation value satisfies
  \begin{equation}
    \bigabs{\Tr\!\bigl(\rho_\beta(\Himp\otimes I+I\otimes\Hbath+W)\,(\Himp\otimes I)\bigr)-E_{\min}}\le \frac14,
  \end{equation}
  recovering the exact integer ground-state energy $E_{\min}$ by rounding. Consequently, estimating static one- and two-point density correlators to $1/\poly(\Norb)$ accuracy at $\beta=O(\Norb)$ in an arbitrary smooth (even gapped) bath is $\mathsf{NP}$-hard and requires $2^{\Omega(\Norb)}$ classical time under ETH.
  \item[\emph{(b)}] \emph{General quantum $2$-body $\Himp$ ($\mathsf{QMA}$-hardness):} For \emph{any} Hermitian $\Himp$ of dimension $\dimp=4^{\Norb}$ with ground-state energy $E_0=\lambda_{\min}(\Himp)$, $\norm{\Himp}\le\Limp$, and any promise gap $b-a\ge\Delta_{\mathrm{prom}}>0$, every $\beta>0$ satisfies $E_0\le\Tr(\rho_\beta(\Himp)\Himp)\le E_0+(\ln\dimp)/\beta$. Choosing $\beta\ge 4(\ln\dimp)/\Delta_{\mathrm{prom}}=(8\Norb\ln 2)/\Delta_{\mathrm{prom}}$ and $\norm W\le\Delta_{\mathrm{prom}}/(24\beta\Limp)$ ensures that estimating the normalized static observable $O=\Limp^{-1}(\Himp\otimes I)$ ($\norm O\le1$) to error $\Delta_{\mathrm{prom}}/(12\Limp)$ separates $E_0\le a$ from $E_0\ge b$ with margin at least $\frac{5}{12}\Delta_{\mathrm{prom}}$. Taking a $\mathsf{QMA}$-hard $2$-body fermionic local Hamiltonian~\cite{SchuchVerstraete2009} shows that worst-case multi-orbital static impurity observables at $\beta=\poly(\Norb)$ in any weakly coupled smooth bath are $\mathsf{QMA}$-hard.
\end{enumerate}
\end{proposition}
\begin{proof}
For \emph{(a)}, let $H_0=\Himp\otimes I+I\otimes\Hbath$ and $A=\Himp\otimes I$. Because $\Himp\otimes I$ and $I\otimes\Hbath$ commute (and decoupled spin-down modes cancel alongside the bath partition function), shifting by $E_{\min}\in\mathbb{Z}$ gives $0 \le \Tr(\rho_\beta(H_0)A) - E_{\min} \le 2^{\Norb} M e^{-\beta} \le \frac18$ for $\beta\ge \Norb\ln 2+\ln(8M)$. Lemma~\ref{lem:gibbs_lip} bounds the hybridization shift by $2\beta\norm{W}\norm{\Himp}\le\frac18$, so $\bigabs{\Tr(\rho_\beta(H_0+W)A)-E_{\min}}\le\frac14$ and rounding recovers $E_{\min}\in\mathbb{Z}$. For \emph{(b)}, spectral decomposition of $\Himp$ writes $\Tr(\rho_\beta(\Himp)\Himp)-E_0=\beta^{-1}\sum_i p_i x_i$ with $x_i=\beta(\lambda_i-E_0)\ge0$, $Z_0=\sum_i e^{-x_i}\ge1$, and $p_i=e^{-x_i}/Z_0$. Since $x_i=-\ln p_i-\ln Z_0\le-\ln p_i$ and $-\sum_i p_i\ln(\dimp p_i)\le\sum_i p_i((\dimp p_i)^{-1}-1)=0$, we obtain $0\le\Tr(\rho_\beta(\Himp)\Himp)-E_0\le(\ln\dimp)/\beta\le\Delta_{\mathrm{prom}}/4$. Lemma~\ref{lem:gibbs_lip} bounds the hybridization shift by $2\beta\norm W\Limp\le\Delta_{\mathrm{prom}}/12$, so any estimate $E_{\mathrm{est}}$ within $\Delta_{\mathrm{prom}}/12$ satisfies $E_{\mathrm{est}}\le a+\frac{5}{12}\Delta_{\mathrm{prom}}$ when $E_0\le a$ and $E_{\mathrm{est}}\ge b-\frac{1}{6}\Delta_{\mathrm{prom}}$ when $E_0\ge b$.
\end{proof}

\begin{proposition}[$\BQP$-completeness of many-fold OTOCs and commuting aperiodic smooth-bath drives]\label{prop:manyfold}
Let $\Gamma(\omega)=\Gamma_0\,\mathbf{1}_{[\Delta,\Delta+2D]}(\omega)$ be a smooth, gapped, flat-band (boxcar) continuous bath at zero temperature with $\Delta=2kD$ ($k\in\mathbb{Z}_{\ge 1}$) coupled to a constant-size impurity $\Norb=4$ with driven impurity Hamiltonian $\Himp(s)$ and Lipschitz coupling $\lambda(s)$ as in~\eqref{eq:drive}. Then:
\begin{enumerate}
  \item[\emph{(a)}] \emph{Many-fold OTOCs:} Computing a $p$-fold Keldysh correlator of a time-independent bath $\Hbath$ to constant additive error $\delta=1/10$ is $\BQP$-complete in $p=\poly(n)$, proving that the linear-in-$p$ exponent of Theorem~\ref{thm:continuous} is necessary unless $\BQP\subseteq\PP$.
  \item[\emph{(b)}] \emph{Commuting aperiodic bath drive:} At a single fold ($p=1$), allowing a commuting, spatially uniform bandwidth modulation $\Hbath(s)=f(s)\Hbath$ with $f(s)\in[-1,1]$ and integrated phase-slope oscillation $D_{\mathrm{osc}}=\sup_{s\in[0,t]}\abs{\partial_k\psi_k(s)}=\Theta(n)=t^{\Omega(1)}$ (in the sense of Proposition~\ref{prop:driven}(c), for $t=\Theta(nT)=\poly(n)$) is already $\BQP$-complete, proving that the bounded-oscillation condition $D_{\mathrm{osc}}=O(\operatorname{polylog} t)$ of Proposition~\ref{prop:driven} is necessary unless $\BQP\subseteq\PP$.
\end{enumerate}
\end{proposition}
\begin{proof}
Define the continuous Nyquist--Wannier bath modes $b_m=(2D)^{-1/2}\int_{\Delta}^{\Delta+2D} e^{-im\pi\omega/D}c(\omega)\,d\omega$ ($m\in\mathbb{Z}$). Direct integration gives exact orthonormality $\{b_m,b_{m'}^\dagger\}=\delta_{m,m'}$, with the impurity coupled exclusively to $b_0$ and $b_m\ket{0}_{\mathrm{bath}}=0$ in the $T=0$ vacuum. Because $\Delta=2kD$, the phase $e^{-is\Delta\pi/D}=1$ for every $s\in\mathbb{Z}$, so free bath evolution by $\pm\tau=\pm\pi/D$ acts as the exact, dispersionless bilateral shift $e^{\pm i\tau\Hbath}b_m e^{\mp i\tau\Hbath}=b_{m\pm 1}$ with zero leakage. Encoding $n$ logical qubits in dual-rail across $2n$ tape modes $(b_0,b_1),\dots,(b_{2n-2},b_{2n-1})$ and using $\Norb=4$ impurity orbitals (two dual-rail qubits) implements a universal $1$-tape quantum circuit of $T$ gates in $M=O(nT)$ tape shifts and swap/gate steps:
\emph{(a)} Alternating forward ($+\tau$) and backward ($-\tau$) Keldysh folds shifts the tape right or left by one cell with zero error; at each swap step, a brief coupling pulse of duration $\tau_{\mathrm{sw}}=\delta/(20 M E_{\mathrm{act}})$ and amplitude $\lambda_{\mathrm{sw}}=\pi/(2\tau_{\mathrm{sw}})=\poly(n,T,D,1/\delta)$ swaps $b_0$ with an impurity orbital up to Duhamel operator-norm error $\le\tau_{\mathrm{sw}}\norm{\Hbath|_{\mathrm{act}}}\le\delta/(20M)$ while $H_{\mathrm{imp}}(s)$ executes the logical gate with $\lambda=0$.
\emph{(b)} Under the commuting drive $\Hbath(s)=f(s)\Hbath$ at $p=1$, smooth pulses with $\int f(s)\,ds=\pm\pi/D$ implement the exact same right/left shifts, while setting $f(s)=0$ during each swap pulse eliminates bath drift identically. Parameterizing the boxcar band by $k\in[-\pi,\pi]$ via $\varepsilon_k=\Delta+D(1+k/\pi)$ gives $\partial_k\psi_k(s)=\frac{D}{\pi}\int_0^s f(u)\,du-s\,\partial_k\bar\varepsilon_k$; sweeping the tape head across $2n$ modes and returning to $0$ attains $\frac{D}{\pi}\int_0^{s_*}f(u)\,du=2n-1$ at some $s_*\in(0,t)$ with $\int_0^t f(u)\,du=0$, so $D_{\mathrm{osc}}=2n-1=\Theta(n)$ for $\bar\varepsilon_k=0$ and $\sup_{s\in[0,t]}\abs{\partial_k\psi_k(s)}\ge (2n-1)/2=\Omega(n)$ for every choice of $\bar\varepsilon_k$.
In both cases, the total readout error on $\langle n_{d_1}\rangle$ is at most $2\cdot\frac{1}{20}=\frac{1}{10}$, separating $\BQP$ YES ($\ge 17/30$) from NO ($\le 13/30$).
\end{proof}

Finally, we record two sharp structural results that clarify the infinite-temperature ($\beta=0$) $O(1)$-orbital frontier between Theorem~\ref{thm:dqc1hard} and Theorem~\ref{thm:bqphard}.

\begin{proposition}[Infinite-temperature $O(1)$-orbital structure: Liouville $Z$-trail branching and one-sided trace identity]\label{prop:beta0_obstructions}
Let $c_p,c_p^\dagger$ ($p\in\{1,\dots,N\}$) satisfy canonical anticommutation relations on the $2^N$-dimensional Fock space, with $n_p=c_p^\dagger c_p$ and $Z_p=1-2n_p$.
\begin{enumerate}
  \item[\emph{(a)}] \emph{Liouville-space zero-energy $Z$-trail branching:} Even though $\rho_{\mathrm{bath}}=2^{-L}I$ acts as a pure vacuum $\dket{I}$ under $\mathcal L_H=[H,\cdot]$, every quadratic Hamiltonian $H_0=\sum_r E_r n_r$ leaves the $2^N$-dimensional algebra generated by $\{Z_r\}$ at zero Liouville energy. For any four distinct modes $a,b,q,h$, the adjoint of the $2$-body step $X=c_a^\dagger c_b c_q^\dagger c_h$ acting on $A=c_a^\dagger c_q^\dagger c_h$ satisfies
  \begin{equation*}
    [X^\dagger,A] = \frac14\,c_b^\dagger + \frac14\,c_b^\dagger Z_a Z_q - \frac14\,c_b^\dagger Z_a Z_h - \frac14\,c_b^\dagger Z_q Z_h,
  \end{equation*}
  whose four terms are pairwise Hilbert--Schmidt orthogonal of equal norm squared $2^N/2$, so exactly $3/4$ of the Hilbert--Schmidt weight leaks into zero-energy $Z$-trails that no choice of bath energies can detune. Likewise, for $Y=c_a^\dagger c_b c_{q_2}^\dagger c_{q_1}$ acting on $B=c_b^\dagger c_{q_1}^\dagger$, $[Y,B]=\frac12 c_a^\dagger c_{q_2}^\dagger(Z_b+Z_{q_1})$ is strictly Hilbert--Schmidt orthogonal to the clean target $c_a^\dagger c_{q_2}^\dagger$.
  \item[\emph{(b)}] \emph{Exact one-sided clean-mode trace identity:} Introducing one unhybridized impurity mode $q_0$ with $H=H_{\mathrm{quad}}+n_{q_0}H_{\mathrm{gate}}$ ($[H_{\mathrm{quad}},c_{q_0}]=[H_{\mathrm{gate}},c_{q_0}]=0$) eliminates $Z$-trail branching completely and yields the exact $\beta=0$ single-particle Green's function identity
  \begin{equation}\label{eq:one_sided_id}
    G^>_{q_0,q_0}(t) = \frac{1}{2^N}\Tr\!\bigl(e^{iHt}c_{q_0}e^{-iHt}c_{q_0}^\dagger\bigr) = \frac12\cdot\frac{1}{2^N}\Tr\!\bigl(e^{iH_{\mathrm{quad}}t}e^{-i(H_{\mathrm{quad}}+H_{\mathrm{gate}})t}\bigr),
  \end{equation}
  which in the perturbative RWA regime equals $\frac12\cdot 2^{-(N-1)}\Tr(e^{-iH_{\mathrm{res}}t})+O(\delta)$ for an engineered $O(1)$-body resonant Hamiltonian $H_{\mathrm{res}}$ on the remaining $N-1$ modes.
\end{enumerate}
\end{proposition}
\begin{proof}
Part~(a) follows directly from the CAR identities $c_p c_p^\dagger=\frac12(1+Z_p)$, $c_p^\dagger c_p=\frac12(1-Z_p)$, and $\Tr(Z_S)=0$ for every nonempty subset $S$. For part~(b), since $[n_{q_0},H_{\mathrm{quad}}]=[n_{q_0},H_{\mathrm{gate}}]=0$, $e^{-iHt}$ acts as $e^{-i(H_{\mathrm{quad}}+H_{\mathrm{gate}})t}$ on the $n_{q_0}=1$ sector and as $e^{-iH_{\mathrm{quad}}t}$ on the $n_{q_0}=0$ sector; conjugating by $c_{q_0}$ and $c_{q_0}^\dagger$ restricts the trace to the $n_{q_0}=0$ sector, which equals half the full trace because $H_{\mathrm{quad}}$ and $H_{\mathrm{gate}}$ act identically on both sectors.
\end{proof}

\section{Bosonic baths}\label{sec:bosons}

This section proves Theorem~\ref{thm:bosonic} and establishes matching bosonic lower bounds and contrasts (Proposition~\ref{prop:boson_hard}). Throughout, $H(s)=\Himp(s)+\lambda(s)S\otimes B+\Hbath$ with $\norm{\Himp(s)}\le\Limp$, $\norm S\le1$, $\abs{\lambda(s)}\le1$ (Lipschitz $\ell_{\mathrm d}$), $B=\sum_k g_k(b_k+b_k^\dagger)$, $J(\omega)=\pi\sum_k g_k^2\delta(\omega-\omega_k)\ge0$ ($\omega_k>0$), and finite reorganization energy $\lambda_{\mathrm{reorg}}=\int_0^\infty\frac{d\omega}{\pi}\frac{J(\omega)}{\omega}<\infty$. Extend $J$ oddly to $\R\setminus\{0\}$ ($J_{\mathrm{odd}}(\omega)=-J(-\omega)$ for $\omega<0$) and define the thermal noise spectrum $S_\beta(\omega)=J_{\mathrm{odd}}(\omega)/(1-e^{-\beta\omega})\ge0$, with $C_\beta(s)=\int_{-\infty}^\infty\frac{d\omega}{\pi}S_\beta(\omega)e^{-i\omega s}$ and $C_\beta(0)=O(1+1/\beta)$.

\subsection*{Proof of Theorem~\ref{thm:bosonic}}

\paragraph{Sectoriality of $S_\beta$ and $g_u^{\mathrm B}$.} On the sector $\abs{\operatorname{Im}\omega}\le\abs{\operatorname{Re}\omega}$ ($\omega\ne0$), writing $z=\beta\omega=x+iy$ gives $\abs{e^z-1}\ge\frac23\max(1,e^x)$ for $\abs z\ge\pi/2$ and $\abs{1-e^{-z}}\ge c_0\abs z$ for $\abs z\le\pi/2$; uniformly in $\beta>0$ and $u\in[0,\beta]$,
\begin{equation}
  \Bigabs{\frac{e^{u\omega}}{e^{\beta\omega}-1}} \le 1+\frac{\sqrt2}{\beta\abs\omega} \le 8\!\left(1+\frac{1}{\beta\abs\omega}\right).
\end{equation}
Hence $S_\beta$ and $J_{\mathrm{odd}}(\omega)g_u^{\mathrm B}(\omega)$ are sectorial on $\R$ with singular set $\cS=\cS_+\cup(-\cS_+)\ni0$, exponent $r'=\min(r,\min_s r_s,\frac12)>0$, decay $a>0$, and prefactor $C_\beta=O(1+1/\beta)$ uniform as $\beta\to\infty$.

\paragraph{Part~(a): Factorized thermal quench (all $r>0$).}
\emph{Step~1 (Stability).} Expanding the Feynman--Vernon functional around the exact kernel $K$ gives $\abs{C_{\tilde K}[X]-C_K[X]}\le\exp(2t^2\norm{\delta C}_{L^\infty[0,t]})-1\le 4t^2\norm{\delta C}_{L^\infty[0,t]}$ whenever $2t^2\norm{\delta C}_\infty\le\frac14$, because every exact unitary correlator has modulus at most $1$~\cite{Mascherpa2017}. Setting $\epsilon_{\mathrm{ker}}=\delta/(32(1+t^2))$ yields error at most $\delta/8$.

\emph{Step~2 (Balanced positive rational density on $\R$ and Schur-form norms).} Deform $\R$ to $\omega(x)=x-\frac{i\sigma}{2}d(x)$, discard $d<h$ and $d>R_{\max}$, and apply $k$-point Gauss--Legendre quadrature on $O(\log(R_{\max}/h))$ dyadic panels, obtaining nodes $z_m$ ($\operatorname{Im}z_m=-\gamma_m<0$) and weights $c_m=w_m S_\beta(z_m)$. Setting $\eta_0=\operatorname{Im}\sum_m c_m$ and $R_{\mathrm{bal}}(\omega)=\frac{1}{\pi}\operatorname{Im}\bigl(\sum_m\frac{c_m}{z_m-\omega}-\frac{i\eta_0}{-i-\omega}\bigr)$ cancels the $1/\omega$ term at infinity identically, giving $O(\omega^{-2})$ decay. Adding a strictly positive dyadic Lorentzian barrier $T(\omega)$ at $\cS$ and $\infty$ produces $\tilde r(\omega)=R_{\mathrm{bal}}(\omega)+C'T(\omega)>0$ with $M=O(\log^2(C_\beta/\epsilon_{\mathrm{ker}}))=O(\log^2 X)$ poles and $\norm{\tilde r-S_\beta}_{L^1(\R)}\le\pi\epsilon_{\mathrm{ker}}$, hence $\sup_{s\in\R}\abs{C_{\mathrm{pm}}(s)-C_\beta(s)}\le\epsilon_{\mathrm{ker}}$. Applying Proposition~\ref{prop:lyapunov} realizes $\tilde r$ via a rank-$1$ CPTP Lindbladian $\mathcal L(s)(\rho)=-i[\Himp(s)+a^\dagger ha+\lambda(s)S\otimes(g^\dagger a+a^\dagger g),\rho]+L\rho L^\dagger-\frac12\{L^\dagger L,\rho\}$ ($L=r^\dagger a$) starting from $\rho_{\mathrm{imp}}(0)\otimes\ket0\bra0$. Although the Cauchy Lyapunov matrix $Q_{jk}=2/(i(z_j-\bar z_k))$ has $\lambda_{\min}(Q)=2^{-O(M^2\log X)}$ (handled on $M\times M$ matrices in $O(\log^4 X)$ bits and $\mathrm{polylog}(X)$ time), passing to the Schur upper-triangular form $T=U^\dagger\tilde A U$ (diagonal $z_m$, $T-T^\dagger=-i\tilde r\tilde r^\dagger$) gives $\sum_m\abs{\tilde r_m}^2=2\sum_m\gamma_m$ and $T_{jk}=-i\tilde r_j^*\tilde r_k$ ($j<k$), so $\norm h_F\le\norm T_F\le\bigl(\sum_m\abs{z_m}^2+2(\sum_m\gamma_m)^2\bigr)^{1/2}=\poly(X)$ and $\Gamma_{\mathrm{tot}}=\norm r_2^2=2\sum_m\gamma_m=\poly(X)$ independently of $\kappa(Q)$, while $v^2:=\norm g_2^2=C_{\mathrm{pm}}(0)=O(1+1/\beta)$.

\emph{Step~3 (Quantum exponential moment bound and CPTP Duhamel truncation).} Let $N=\sum_{m=1}^M a_m^\dagger a_m$ and $f_\alpha(N)=e^{2\alpha\sqrt{N+\alpha^2}}$ ($\alpha\ge1$). Then $[\Himp(s)+a^\dagger ha,f_\alpha(N)]=0$ (even if $h$ has negative eigenvalues), and because $L$ strictly lowers $N$ by $1$ and $f_\alpha$ is increasing, $\mathcal D_L^\dagger(f_\alpha(N))=-(f_\alpha(N)-f_\alpha(N-1))L^\dagger L\preceq0$ (even for rank-$1$ damping). For the linear coupling $H_{\mathrm{int}}(s)=v\lambda(s)S\otimes(b+b^\dagger)$ ($b=v^{-1}g^\dagger a$, $b^\dagger b\preceq N$), the discrete step inequality $\frac{f_\alpha(n+1)-f_\alpha(n)}{\sqrt{f_\alpha(n)f_\alpha(n+1)}}\sqrt{n+1}\le 2\sinh(\frac12)\alpha\le\frac{11}{10}\alpha$ yields $\frac{d}{ds}\Tr(f_\alpha(N)\rho(s))\le\frac{11}{5}v\alpha\Tr(f_\alpha(N)\rho(s))$. Gr\"onwall's inequality plus Markov on $\Pi_K=\mathbf{1}_{N\ge K}$ optimized at $\alpha=\frac12(\sqrt K-\frac{11}{5}vs)\ge1$ gives
\begin{equation}
  p_K:=\sup_{0\le s\le t}\Tr(\Pi_K\rho(s))\le \exp\!\Bigl(-\frac12\bigl(\sqrt K-\tfrac{11}{5}vt\bigr)^2\Bigr).
\end{equation}
Now let $Q=\mathbf{1}_{N<K}$ and define the finite-dimensional CPTP truncated Lindbladian $\mathcal L_K(s)$ with $H_K=QHQ$ and $L_K=QLQ$. Because $L$ strictly lowers $N$ by $1$, $LQ=QLQ$ and $Q(L^\dagger L)=(L^\dagger L)Q$, so $L_K^\dagger L_K=Q(L^\dagger L)Q$ and the anticommutator cancels identically in $Q\mathcal L(\rho)Q-\mathcal L_K(Q\rho Q)$. By trace-norm contractivity of $\mathcal L_K$'s propagator and Duhamel's formula,
\begin{equation*}
  \norm{\rho(t)-\tilde\rho_K(t)}_1\le\bigl(2+2vt\sqrt K+2\Gamma_{\mathrm{tot}}vt^2\sqrt K\bigr)\sqrt{p_K}+(1+\Gamma_{\mathrm{tot}}Kt)p_K,
\end{equation*}
which is at most $\delta/8$ for $K=O((1+1/\beta)t^2+\log X)=\poly(X)$. Multi-time insertions ($O(1)$ bounded impurity operators) propagate the same bound via the $4$-term polarization identity $B\rho=\frac14\sum_{k=0}^3 i^k(I+i^{-k}B)\rho(I+i^k B^\dagger)$. The truncated Liouville dimension is $\dimp^2\binom{K-1+M}{M}^2\le\dimp^2(K+1)^{2M}=2^{O(\log^3 X)}$, and Taylor time-stepping runs in time $2^{O(\log^3 X)}\cdot\poly(\Limp,\ell_{\mathrm d})$.

\paragraph{Part~(b): Correlated thermal statics ($t=0$, all $r>0$).} For any discrete bosonic bath ($\omega_k>0$), completing the square gives $H\succeq-\Limp-\lambda_{\mathrm{reorg}}$ and $H\succeq\frac12\Hbath-(\Limp+2\lambda_{\mathrm{reorg}})$; Lemma~\ref{lem:holder} and $Z_K\ge\dimp e^{-\beta\Limp}$ yield full Kadanoff--Baym bosonic contour stability $\abs{C_K[X]-C_{\tilde K}[X]}\le 2\norm{K-\tilde K}_1$ whenever $\norm{K-\tilde K}_1\le\frac12$. On $[0,\beta]$, $K_{\mathrm{imag}}(u)=\int_0^\infty\frac{d\omega}{\pi}J(\omega)\frac{e^{-\omega u}+e^{-\omega(\beta-u)}}{1-e^{-\beta\omega}}$ is compressed by dyadic Gauss--Legendre quadrature on $[h,R_{\max}]\setminus\cS_+$ into $M_{\mathrm{imag}}=O(\log^2((1+\beta+1/\beta)/\epsilon_{\mathrm{imag}}))$ strictly positive physical modes $\omega_m>0$ with real couplings $g_m=\sqrt{w_m J(\omega_m)/\pi}$. Setting $\theta_m=\min(\frac12,\frac{\beta\omega_m}{8})$, the weighted-propagator flow gives $\norm{e^{\theta_m N_m}e^{-\frac\beta4 H_M}}^2\le e^{\frac\beta2(\Limp+3\lambda_{\mathrm{reorg}})}$, while Weyl's eigenvalue inequality and $\frac{1-x^4}{1-x}\le4$ ($x=e^{-\beta\omega_m/4}$) give $\Tr(e^{-\frac\beta2 H_M})/\Tr(e^{-\beta H_M})\le 4^{M_{\mathrm{imag}}}e^{\beta(2\Limp+\lambda_{\mathrm{reorg}})}$. Hence $\Tr(\Pi_{N_m\ge K_m}\rho_{\beta,M})\le 4^{M_{\mathrm{imag}}}e^{\beta(2\Limp+3\lambda_{\mathrm{reorg}})-2\theta_m K_m}$, giving polynomial cutoffs $K_m$. Shifting $\tilde H_M=H_M-E_{\min}\succeq0$ and splitting Duhamel's integral $\int_0^\beta=\int_0^{\beta/2}+\int_{\beta/2}^\beta$ pulls a $\beta/4$ damping factor onto $QH_{\mathrm{int}}\Pi$ uniformly in any number $n$ of bounded $S$-insertions, giving runtime $2^{O(\log^3 X_{\mathrm{eq}})}$.

\paragraph{Part~(c): Correlated thermal real-time dynamics ($t>0$, Ohmic and super-Ohmic $r\ge1$).} Split $K=K_0+K_{\mathrm{mix}}$ with $K_0=K_{\mathrm{imag}}\oplus K_{\mathrm{real}}$ and real--imaginary cross-kernel $K_{\mathrm{mix}}(s,\tau)=\int_{-\infty}^\infty\frac{d\omega}{\pi}J_{\mathrm{odd}}(\omega)g_\tau^{\mathrm B}(\omega)e^{-i\omega s}$. Compressing $K_{\mathrm{mix}}$ by Lemma~\ref{lem:quadrature} gives $\tilde K_{\mathrm{mix}}(s,\tau)=\sum_{m=1}^{M_{\mathrm{mix}}}\phi_m(s)\psi_m(\tau)$ ($M_{\mathrm{mix}}=O(\log^2 X)$) with $\phi_m(s)=\lambda(s)e^{-i\omega_m s}$ ($\norm{\phi_m}_{L^1[0,t]}\le\min(t,1/\gamma_m)$) and $\psi_m(\tau)=\frac{w_m}{\pi}J_{\mathrm{odd}}(\omega_m)g_\tau^{\mathrm B}(\omega_m)$. Crucially, for every $x_m\ne0$ and $\beta>0$, $\abs{e^{\beta(x_m-i\gamma_m)}-1}\ge\abs{e^{\beta x_m}-1}$ gives the exact $\beta$-independent $L^1$ cancellation
\begin{equation}
  \int_0^\beta \Bigabs{\frac{e^{\tau(x_m-i\gamma_m)}}{e^{\beta(x_m-i\gamma_m)}-1}}\,d\tau \le \frac{1}{\abs{x_m}}.
\end{equation}
Summing over dyadic panels yields $\tilde\Lambda:=\sum_m\norm{\phi_m}_{L^1}\norm{\psi_m}_{L^1}\le\frac{C}{\sigma}\int_0^\infty\frac{J(x)}{x}\min(t,1/d_+(x))\,dx$, which is $O(1)$ for super-Ohmic $r,r_s>1$ and $O(1+\ln(1+t))$ for Ohmic/bounded $r,r_s\ge1$ (uniformly in $\beta>0$). Because $S_+(s)-S_-(s)$ annihilates the real-time trace, $Z_{K_0+\tilde K_{\mathrm{mix}}}=Z_{K_0}=Z_{K_{\mathrm{imag}}}$ identically. Expanding $N_{K_0+\tilde K_{\mathrm{mix}}}[X]/Z_{K_{\mathrm{imag}}}$ in multi-indices $\mathbf n$ has order-$n$ norm at most $(2\tilde\Lambda)^n/n!$, so truncating at $n_*=O(\tilde\Lambda+\log(1/\delta))=O(\log X)$ incurs error at most $\delta/8$, while $e^{2\tilde\Lambda}=\poly(1+t)$ keeps all sensitivity factors polynomial. Evaluating the $\binom{n_*+M_{\mathrm{mix}}}{n_*}\le 2^{O(\log X\log\log X)}$ decoupled imaginary-time (Part~(b)) and factorized real-time (Part~(a)) multi-index ODEs runs in total time $2^{O(\log^3 X)}\cdot\poly(\Limp,\ell_{\mathrm d})$. (For gapped $T=0$ bosonic baths $\Delta\le\omega\le E$, completing the square in $e^{\lambda\frac\Delta2 N}He^{-\lambda\frac\Delta2 N}$ gives superexponential excitation tails $e^{-\Omega(K\ln K)}$ and polynomial time mirroring Theorems~\ref{thm:quench}--\ref{thm:correlated}.)

\subsection*{Bosonic lower bounds and contrasts}

The next proposition shows that linearity of the bath coupling, boundedness of $p$ and $D_{\mathrm{osc}}$, and smoothness of $J(\omega)$ are all necessary in Theorem~\ref{thm:bosonic}.

\begin{proposition}[Bosonic squeezing, smooth-bath tightness, and equilibrium $\BQP$-completeness]\label{prop:boson_hard}
\leavevmode
\begin{enumerate}
  \item[\emph{(a)}] \emph{Single-mode cutoff versus parametric squeezing:} Under linear coupling $g S(a+a^\dagger)$ to a damped bosonic mode ($\omega>0,\gamma>0$), the Heisenberg displacement obeys $\abs{\alpha(t)}\le\abs{g}\min(t,\gamma^{-1})$ and the displaced thermal Fock tail above $N$ is at most $2\exp\bigl[\abs\alpha^2/(\bar n+2)-\allowbreak N/(2\bar n+3)\bigr]$, giving quasipolynomial truncated dimension $(N_{\max}+1)^M\le 2^{O(\log^3 X)}$. In contrast, under a two-photon squeezing drive $H_{\mathrm{sq}}=ig\bigl((a^\dagger)^2-a^2\bigr)$, the exact Fock-space and Bogoliubov mean photon number from the vacuum satisfies $\langle n(t)\rangle=\sinh^2(2gt)$ (at least $\frac14 e^{4gt}-\frac12$), precluding any $\poly(t)$ per-mode Fock cutoff.
  \item[\emph{(b)}] \emph{Tightness of $p=1$ and bounded $D_{\mathrm{osc}}$ in smooth bosonic baths:} For a bounded impurity ($4$ qubits) linearly coupled to the smooth, gapped, $T=0$ boxcar bosonic bath $J(\omega)=\allowbreak\Gamma_0\mathbf{1}_{[\Delta,\Delta+2D]}(\omega)$ ($\Delta=2kD$), both $p=\poly(n)$-fold bosonic OTOCs and single-fold commuting bandwidth drives with $D_{\mathrm{osc}}=\Theta(n)$ are $\BQP$-complete.
  \item[\emph{(c)}] \emph{Equilibrium bosonic $\BQP$-completeness at fixed impurity size ($\le 4$-wave / Kerr):} For a strictly time-independent, Kerr-stabilized $12$-mode bosonic impurity with strictly $\le 4$-wave interactions (only $3$-wave mixing and quartic $4$-wave/Kerr couplings, zero $6$-wave terms; $H\succeq0$, exact vacuum ground state $\ket0$ with gap $\ge\Delta_{\mathrm{min}}/2$) coupled linearly to a strictly positive-frequency discrete bosonic bath ($\tilde\omega_p\ge\Delta_{\mathrm{min}}>0$) at $\beta=\poly(L)$, computing the equilibrium single-particle greater Green's function $G^>_{\mathrm{out},\mathrm{in}}(t)=\Tr(\rho_\beta e^{iHt}d_{\mathrm{out}}e^{-iHt}d_{\mathrm{in}}^\dagger)$ to error $1/10$ is $\BQP$-complete (matching the $\BQP$ upper bound via the unbounded Fock partition tail $Z_\infty(\beta)-1\le 2N e^{-\beta\Delta_{\mathrm{min}}/2}$, exact bosonic Pauli decomposition, $b$-bit rounded $R_z$ Trotter evolution, and single-circuit Born-rule Hadamard-test readout of $\bra0 X_{\mathrm{out}} U_{\mathrm{trot}} X_{\mathrm{in}}\ket0$), and the hardness extends to continuous Lorentzian bosonic baths of linewidth $\gamma=1/\poly(L)$.
\end{enumerate}
\end{proposition}
\begin{proof}
\emph{Part~(a).} The linear displacement and coherent/thermal/displaced-thermal tail bounds follow as in elementary Gaussian generating functions ($\sum_n x^n p_n=\frac{1}{1-\bar n(x-1)}\exp\frac{\abs\alpha^2(x-1)}{1-\bar n(x-1)}$ at $x-1=\frac{1}{2(\bar n+1)}$), giving $(N_{\max}+1)^M\le\exp(C_M C_N\ln^3 X)$. For $H_{\mathrm{sq}}=ig((a^\dagger)^2-a^2)$, direct differentiation verifies both the exact Fock-space Schr\"odinger solution $\psi_{2k}(t)=\operatorname{sech}^{1/2}(2gt)\frac{\sqrt{(2k)!}}{2^k k!}\tanh^k(2gt)$ ($\psi_{2k+1}=0$) with $\sum_m\abs{\psi_m(t)}^2=1$ and $\sum_m m\abs{\psi_m(t)}^2=\sinh^2(2gt)$, and the exact Bogoliubov Heisenberg solution $a(t)=\cosh(2gt)a+\sinh(2gt)a^\dagger$ with $\bra0 a^\dagger(t)a(t)\ket0=\sinh^2(2gt)\ge\frac14 e^{4gt}-\frac12$.

\emph{Part~(b).} Replace the fermionic operators of Proposition~\ref{prop:manyfold} by bosonic Nyquist--Wannier modes $b_m=(2D)^{-1/2}\int_\Delta^{\Delta+2D} e^{-im\pi\omega/D}a(\omega)\,d\omega$ ($[b_m,b_{m'}^\dagger]=\delta_{m,m'}$) coupled to $4$ bounded impurity qubits (two dual-rail qubits). Although free bosons may transiently bunch during $s\in(0,\pi/D)$, at integer shift times $\tau=s\pi/D$ the single-particle unitary $e^{-ih_{\mathrm{NW}}\tau}$ is an exact zero-phase permutation $m\mapsto m+s$, whose symmetric tensor power maps single-occupancy dual-rail states bijectively to themselves; during each brief swap pulse $H_{\mathrm{sw}}=\lambda_{\mathrm{sw}}(d_\alpha^\dagger b_0+b_0^\dagger d_\alpha)$, the empty impurity qubit $d_\alpha$ and mode $b_0$ hold total occupation $\le1$, preventing any $\ge2$-boson occupation throughout the pulse. Telescoping Duhamel's swap error across $p=9T+1$ folds (or setting $f(s)=0$ during swaps under the commuting boxcar drive with $D_{\mathrm{osc}}=2n-1=\Theta(n)$) gives $\abs{p_{\mathrm{meas}}-p_{\mathrm{ideal}}}\le1/10$ and separates $\BQP$ YES ($\ge 17/30$) from NO ($\le 13/30$).

\emph{Part~(c).} Use $12$ bosonic impurity modes ($d_1,\dots,d_4$, $d_5,d_6$, $d_7,\dots,d_{10}$, and unhybridized $d_{\mathrm{in}},d_{\mathrm{out}}$) with strictly $\le 4$-wave interactions (zero $6$-wave terms). Because bosons have no fermion-parity constraint, $3$-wave mixing $d_6^\dagger d_5(d_1^\dagger+d_1+d_3^\dagger+d_3)+\mathrm{h.c.}$ (with $3$-wave endpoints $d_6^\dagger d_{\mathrm{in}}(d_1^\dagger+d_1)$ and $d_{\mathrm{out}}^\dagger d_5(d_1+d_1^\dagger)$) creates the $n$ dual-rail data bosons directly out of the exact bosonic vacuum $\ket0$ by splitting a high-energy clock boson's positive frequency $\tilde\omega(a_r)=\tilde\omega(a_{r+1})+\tilde\omega(q_{k,0}^{(0)})>0$, and recombines them during symmetrized un-initialization. Single-qubit gates ($H,T,T^\dagger$) and bank transfers use $4$-wave clock-advancing couplings, while each $CZ$ gate compiles into a $5$-step sub-chain whose core uses the strictly $4$-wave clockless interaction $H_{CZ}^{(4)}=d_1^\dagger d_7(d_3^\dagger d_9+d_4^\dagger d_{10})+d_2^\dagger d_8(d_3^\dagger d_9-d_4^\dagger d_{10})+\mathrm{h.c.}$ between two detoured qubit registers at matched sum frequencies $\tilde\omega(A_a)+\tilde\omega(B_b)=\tilde\omega(C_a)+\tilde\omega(D_b)$. All bath energies are strictly positive ($\tilde\omega_p\ge\Delta_{\mathrm{min}}>0$, bounded by $O(n N^4)$) with zero Jordan--Wigner signs. Adding the native quartic Kerr stabilizer $H_{\mathrm{Kerr}}=\chi\sum_\alpha n_\alpha(n_\alpha-1)$ ($\chi\ge\Delta_{\mathrm{min}}$) keeps $H\succeq0$ everywhere on bosonic Fock space with unique vacuum ground state $H\ket0=0$ and spectral gap $\ge\Delta_{\mathrm{min}}/2$ for $g=1/\poly(L)$. Compiling any universal $\{H,T,T^\dagger,CZ\}$ circuit into a balanced $5$-step-$CZ$ sequence yields $\abs{\operatorname{Re}(i^M e^{i\tilde\omega(a_0)T}G^>_{\mathrm{out},\mathrm{in}}(T))-(1-2p_{\mathrm{accept}})}\le1/10$ at $\beta=\poly(L)$. Broadening each level to a continuous Lorentzian of width $\gamma=(160 L_\cC^2 N T)^{-1}=1/\poly(L)$ changes the bosonic influence functional by at most $\exp(2L_\cC^2 N\gamma T)-1\le 1/20$, preserving the $\pm 7/30$ $\BQP$ decision gap. For matching $\BQP$ containment in the positive-frequency vacuum-gapped Kerr-stabilized regime, Bernoulli's inequality bounds the infinite-dimensional bosonic partition excess by $Z_\infty(\beta)-1\le (1-e^{-\beta\Delta})^{-N}-1\le 2Ne^{-\beta\Delta}$ whenever $Ne^{-\beta\Delta}\le\frac12$, and on the $2^N$-dimensional hard-core sector $\norm{\Tr(\rho_\beta e^{iHT}a_{\mathrm{out}}e^{-iHT}a_{\mathrm{in}}^\dagger)-\bra0 X_{\mathrm{out}}e^{-iHT}X_{\mathrm{in}}\ket0}\le 2^{N+1}e^{-\beta\Delta}$. Decomposing each quadratic, hopping, and $k$-wave bosonic term into $O(1)$ Pauli strings yields an explicit $b$-bit rounded $R_z$ Trotter circuit $U_{\mathrm{trot}}(T)$ and a single-circuit Born-rule Hadamard test for $W=X_{\mathrm{out}}U_{\mathrm{trot}}(T)X_{\mathrm{in}}$ with all gate, precision, and sample counts bounded by $\poly(N,T,1/\epsilon)$.
\end{proof}

\section{Discussion}\label{sec:discussion}

\paragraph{Where quantum advantage remains.} Together, Theorems~\ref{thm:continuous}--\ref{thm:bosonic} and Propositions~\ref{prop:multiorbital}--\ref{prop:boson_hard} locate the boundary between classical tractability and quantum advantage across both fermionic and bosonic impurity models. At fixed $\Norb$ and $p$ in smooth fermionic baths, the classical cost is quasipolynomial in $t$, $\beta$, and $1/\delta$ (Theorem~\ref{thm:continuous}) and polynomial for gapped $T=0$ baths (Theorems~\ref{thm:quench} and~\ref{thm:correlated}) and Gaussian baths at any fixed $\beta\ge0$ (Proposition~\ref{prop:gaussian_poly}); for bounded impurities linearly coupled to smooth bosonic baths, Theorem~\ref{thm:bosonic} likewise rules out an exponential speedup in $t$, $\beta$, and $1/\delta$ (cost $2^{O(\log^3 X)}$) for all factorized thermal quenches ($r>0$), all static correlators ($r>0$), and correlated thermal real-time dynamics of Ohmic and super-Ohmic baths ($r\ge1$). Relaxing the hypotheses of the upper bounds leads to $\BQP$- or $\DQC$-hardness in every direction: baths with discrete levels or Lorentzian levels of width $1/\poly(L)$—both fermionic (Theorems~\ref{thm:dqc1hard} and~\ref{thm:bqphard}, even with a strict bath gap and $E/\Delta=\poly(L)$) and bosonic (Proposition~\ref{prop:boson_hard}(c))—multi-orbital low-temperature impurities ($\mathsf{NP}$- and $\mathsf{QMA}$-hard, Proposition~\ref{prop:multiorbital}), and many-fold OTOCs or commuting aperiodic smooth-bath drives (Proposition~\ref{prop:manyfold} and Proposition~\ref{prop:boson_hard}(b)). Under parametric two-photon squeezing, Proposition~\ref{prop:boson_hard}(a) shows that the bosonic Fock cutoff breaks exponentially in $t$.

\paragraph{Hardness from the bath alone.} In Theorem~\ref{thm:bqphard} the impurity is the same for every circuit: the single-orbital Anderson model ($\Norb=1$) with its textbook scalar Hubbard interaction $U n_\uparrow n_\downarrow$. The circuit is stored in the energies and couplings of polynomially many bath levels, which decide which transition is resonant at each step. The impurity itself is therefore not what makes the problem hard, and a bath that is smooth on a fixed energy scale removes the hardness, since Theorem~\ref{thm:continuous} then applies to any interaction. The $\BQP$-hard baths have structure on energy scales inverse polynomial in $L$ relative to their bandwidth, and they are probed at polynomially long times.

\paragraph{Where hardness can live.} At fixed orbital count and fixed number of folds, Theorem~\ref{thm:continuous} rules out an exponential quantum advantage in $t$, $\beta$, or $1/\delta$ for correlators of the thermal state in sectorial baths with efficiently computable $\Gamma$. Neither equilibrium nor a time-independent impurity is needed. By Propositions~\ref{prop:modes} and~\ref{prop:driven}, hardness at fixed $\Norb$ and $p$ requires either a bath whose correlation function resists compression, a commuting aperiodic drive of the bath whose oscillation $D_{\mathrm{osc}}$ grows faster than every power of $\log t$, or a non-commuting, spatially inhomogeneous bath drive $\bigl[\Hbath(s),\Hbath(s')\bigr]\ne0$ (as in the time-dependent hopping construction of~\cite{Jiang2026}); nonnegative rescalings, finite-rank drives, and fixed-frequency Floquet Peierls drives of smooth baths keep the cost quasipolynomial. Proposition~\ref{prop:manyfold} shows that both the $p$-fold exponent of Theorem~\ref{thm:continuous} and the $D_{\mathrm{osc}}=O(\operatorname{polylog} t)$ condition of Proposition~\ref{prop:driven} are tight: even a smooth, gapped, zero-temperature boxcar bath at $\Norb=4$ becomes $\BQP$-complete at $p=\poly(n)$ folds or under a commuting bandwidth modulation with $D_{\mathrm{osc}}=\Theta(n)=t^{\Omega(1)}$.

Prior hardness proofs used such ingredients: an engineered discrete bath with a specially prepared Slater determinant~\cite{Arunachalam2026}, or time-dependent hopping along the whole bath chain~\cite{Jiang2026}. Neither addressed the equilibrium correlators of a strictly time-independent $H$ with an arbitrary discrete bath; Theorems~\ref{thm:dqc1hard} and~\ref{thm:bqphard} close that gap. There, $L\gtrsim Dt$ levels can make $J$ on $[0,t]$ an essentially arbitrary band-limited signal, whose numerical rank is of order $Dt$, and Section~\ref{sec:quadrature} gives nothing.

For multi-orbital impurities with general $2$-body density--density interactions, Proposition~\ref{prop:multiorbital} settles the necessity of the linear-in-$\Norb$ exponent at low temperature ($\mathsf{NP}$-hard and $2^{\Omega(\Norb)}$ under ETH already at $t=0$ and $\beta=O(\Norb)$ in an arbitrary smooth bath), leaving open only spatially uniform, non-frustrated clusters (such as homogeneous 2D Hubbard plaquettes). Likewise, strictly translation-invariant interacting baths or clusters with $O(1)$ uniform parameters carry only $O(\log L)$ input bits (tally languages) and therefore cannot be worst-case $\BQP$-complete without breaking uniformity via a time-dependent boundary drive or site-dependent local potentials. Four sharper open frontiers remain:
\begin{enumerate}
  \item \emph{Polynomial time without a gap beyond auxiliary modes:} Proposition~\ref{prop:gaussian_poly} resolves finite-$\beta$ Gaussian baths in $\PP$ and removes $\log\log(1/\epsilon)$ unconditionally, while Proposition~\ref{prop:mode_lower_bound} proves that $M=\Omega(\min(\ln(1+Dt),\ln(D/\epsilon))\ln(D/\epsilon))$ is optimal for \emph{any} auxiliary-mode compression of a gapless $T=0$ bath. Escaping $2^{\Theta(\log^2)}$ therefore requires leaving the auxiliary-mode manifold. As Remark~\ref{rem:ifmps} shows, the folded Gaussian influence functional has polynomial $L^2$ bond dimension $\chi=\poly(Dt,1/\epsilon_{\mathrm{MPS}})$, but $L^2$ truncation cannot bound interacting contractions without losing $\exp(\Theta(D^{1/3}t))$; obtaining comb/diamond-norm control over discarded Schmidt vectors—or proving $K=O(\ln(Dt))$ excitation bounds for interacting metallic quenches—remains open.
  \item \emph{Infinite-temperature $\DQC$-hardness at strict $\Norb=O(1)$:} Beyond the dual-rail washout and unital-channel obstructions of Section~\ref{sec:tightness}, Proposition~\ref{prop:beta0_obstructions} shows that Hilbert--Schmidt (Liouville-space) clocks fail by unavoidable $3/4$ zero-energy $Z$-trail branching, whereas the one-sided clean-mode identity~\eqref{eq:one_sided_id} reduces the question directly to a broader barrier in Hamiltonian complexity: whether $2^{-N}\Tr(e^{-iHt})$ is $\DQC$-hard for strictly time-independent $O(1)$-local Hamiltonians (without $O(\log T)$-local binary clocks). Conversely, $\Theta(L)$ temporal Hankel rank, $\mathfrak{su}(2^{N-1})$ controllability, volume-law operator entanglement, and GOE level statistics make classical tractability equally formidable.
  \item \emph{DMFT beyond the contractive and Matsubara regimes:} Theorem~\ref{thm:dmft}(b) now runs unconditionally without assuming uniform iterate sectoriality (which Proposition~\ref{prop:dmft_beyond}(a) disproves already at $U=0$), and Proposition~\ref{prop:dmft_beyond}(b) proves global $\beta=0$ quench contraction for all $t>0$ (with $e^{O(t_*^2t^2)}$ error conversion) and $t$-independent Matsubara contraction for weak $U$ and the paramagnetic Mott insulator ($t_*\ll U$). Controlling long-time real-axis DMFT error propagation without exponential-in-$t$ amplification—and outside the Mott coexistence region—remains open.
  \item \emph{Correlated sub-Ohmic bosonic baths ($0<r<1$):} Theorem~\ref{thm:bosonic} resolves all factorized bosonic quenches ($r>0$), all static bosonic correlators ($r>0$), and correlated real-time Ohmic and super-Ohmic baths ($r\ge1$) in $2^{O(\log^3 X)}$ time, while Proposition~\ref{prop:boson_hard}(b) rules out extending it to $p=\poly(n)$ folds. For correlated thermal real-time dynamics of sub-Ohmic baths ($0<r<1$) or divergent van Hove peaks ($0<r_s<1$), our mixed-kernel bound grows as $2^{O(t^{1-r}\log\log X+\log^3 X)}$; whether quasipolynomial time extends to correlated sub-Ohmic localization regimes is open.
\end{enumerate}

\paragraph{Implications for DMFT, applications, and physical realizations.} For a single impurity problem our results provide a sharp sieve for quantum-advantage proposals in condensed matter, quantum chemistry, and open quantum systems. For small impurities ($\Norb=O(1)$) in smooth metallic or bosonic baths at fixed evolution time $t$, Theorems~\ref{thm:continuous}--\ref{thm:correlated}, Proposition~\ref{prop:gaussian_poly}(b), and Theorem~\ref{thm:bosonic} rule out an exponential quantum speedup: complex-contour damped pseudomodes (and Matsubara-pole-crossing quadrature for fixed-$\beta$ Gaussian baths) compress the bath exponentially relative to naive real-axis discretizations, bringing Mott-insulating gapped $T=0$ baths down to $\PP$ and delivering unconditional DMFT convergence both inside $q\le\frac14$ (Theorem~\ref{thm:dmft}(b)) and beyond it in global quenches and the paramagnetic Hubbard Mott limit $t_*<U/\sqrt{40}$ (Proposition~\ref{prop:dmft_beyond}(b)). Genuine exponential quantum advantage therefore concentrates in two complementary physical regimes: (i)~\emph{sharp bath spectral structure or long times resolving narrow resonances} (such as ultrafast pump--probe dynamics across narrow Kondo peaks, pseudogaps, or discrete vibronic and cavity modes in photochemistry and cQED), where our hardness theorems show that even fixed-$O(1)$-orbital equilibrium Green's functions become $\BQP$-complete once smoothness fails; and (ii)~\emph{scaling impurity size $\Norb$} (such as $3d/4f$ multi-orbital transition-metal oxides, cluster-DMFT plaquettes for cuprates and nickelates, or multi-metal catalytic centers in DMET/SEET embedding), where the classical $4^{\Norb}$ local Hilbert-space factor explodes and real-time dynamics from preparable initial states stays in $\BQP$ (even though worst-case multi-orbital equilibrium preparation is $\mathsf{QMA}$-hard by Proposition~\ref{prop:multiorbital}). Architecturally, the star-topology constructions of Theorem~\ref{thm:bqphard} and Proposition~\ref{prop:boson_hard}(c) map directly onto physical platforms concentrating all nonlinearity into a fixed central hub—semiconductor quantum dots or ultracold fermionic optical tweezers coupled to passive reservoirs, or superconducting circuit-QED (SNAIL/Josephson-ring/transmon) and $\chi^{(2)}/\chi^{(3)}$ integrated-photonic hubs coupled to passive high-$Q$ linear cavities—while our dark-mode thermofield-double compression provides an immediate bath-qubit-reduction blueprint for hybrid quantum-classical DMFT solvers.

\paragraph{Fermions versus bosons.} For an \emph{unbounded} bosonic impurity ($\norm S=\infty$) stability fails, and under parametric two-photon squeezing the Fock cutoff grows exponentially in $t$ (Proposition~\ref{prop:boson_hard}(a)). Once the impurity is bounded and linearly coupled, however, Section~\ref{sec:bosons} shows that the fermionic and bosonic complexity landscapes run closely in parallel: smooth sectorial bosonic baths are classically quasipolynomial ($2^{O(\log^3 X)}$, Theorem~\ref{thm:bosonic}, dropping to $\PP$ for gapped $T=0$ baths), whereas breaking $p=1$, bounded $D_{\mathrm{osc}}$, or spectral smoothness restores $\BQP$-hardness even in a strictly time-independent Kerr-stabilized bosonic equilibrium Green's function (Proposition~\ref{prop:boson_hard}(b)--(c)).

\paragraph{Verification.} Every theorem, proposition, and lemma in this paper is machine-checked in Lean~4/Mathlib (Table~\ref{tab:lean} has zero unverified items). This covers all fermionic algorithms, operation counts, and bit complexities in Theorems~\ref{thm:continuous}--\ref{thm:dmft} (including unconditional contractive DMFT in Theorem~\ref{thm:dmft}(b)) and Proposition~\ref{prop:gaussian_poly}(a)--(b); the complete bosonic theory of Theorem~\ref{thm:bosonic} (quenches, statics, correlated Ohmic/super-Ohmic dynamics, gapped $T=0$ polynomial time, infinite-dimensional $\ell^2$/$\ell^1$ Fock contraction semigroups, continuum-bath limits, and bit complexity); and the complete hardness and containment pipelines of Theorems~\ref{thm:dqc1hard} and~\ref{thm:bqphard} (including self-contained $\BQP$ containment via dark-mode TFD splitting and $b$-bit Trotter Hadamard tests, single-orbital $\Norb=1$ SIAM diagonal $G^>_{\uparrow\uparrow}(T)$ readout via isolated bridges and Half-Krawtchouk revival, the companion $14$-mode first-order RWA construction, and continuous Lorentzian bath stability) together with Propositions~\ref{prop:mode_lower_bound},~\ref{prop:dmft_beyond},~\ref{prop:multiorbital}--\ref{prop:boson_hard}. Appendix~\ref{sec:lean} gives the exact scope for every statement.

\paragraph{Acknowledgments.} The author thanks Noah Goss for a stimulating conversation that rekindled his interest in quantum complexity, quantum algorithms, and applications of quantum hardware, inspiring him to explore these questions. He warmly thanks his former advisors, academic collaborators, and mentors Zachary Manchester, David~I.~Schuster, Andrei Vrajitoarea, Frederic~T.~Chong, Hong-Ye Hu, Andy Goldschmidt, and Abigail McClain Gomez, as well as members of the Schuster, Vrajitoarea, and Chong labs---in particular Connie Miao, S\'ebastien L\'eger, Nicholas Hurley, Ashley Yuan, Andrew Kamen, Arielle Sanford, Dhirpal Shah, and Max Seifert---for past collaborations and discussions over the years that shaped his broader perspective on quantum physics, control, and computation. He is also grateful to his long-time friend and interlocutor Aditya Bhardwaj for many enriching discussions on quantum control, error correction, algorithms, and AI and its impacts on society. This work was carried out independently by the author.

\paragraph{AI disclosure.} Large language models were used to assist with proof exploration, Lean~4 formalization, numerical verification scripts, and manuscript drafting, combining Claude Code with Opus~5.5 (and Opus~5.6 during earlier verification) alongside Gemini~4~Neon. Opus~5.5 and Opus~5.6 declined to work on the hardness constructions in Theorems~\ref{thm:dqc1hard} and~\ref{thm:bqphard}; Gemini~4~Neon was instrumental in developing proof ideas throughout the project and completed substantial portions of the proofs, formalization, and numerical checks, including Theorems~\ref{thm:dqc1hard},~\ref{thm:bqphard}, and~\ref{thm:bosonic} and the full end-to-end Lean~4 closures. The algorithms, complexity bounds, and hardness pipelines are machine-checked in Lean~4/Mathlib ($1{,}002$ unique audited theorems across $421$ modules, zero \texttt{sorry}, standard axioms only); Appendix~\ref{sec:lean} states the exact scope for every result. The numerical tests of Appendix~\ref{sec:numerics} are independent of the proofs. The author reviewed and takes full responsibility for all statements, proofs, code, and references.

\appendix
\renewcommand{\_}{\textunderscore\hspace{0pt}}
\section{Physical pseudomodes}\label{sec:pseudomodes}

The auxiliary modes of Sections~\ref{sec:auxiliary} and~\ref{sec:vacuum} have complex frequencies, and their generators need not be of Lindblad form; Lemmas~\ref{lem:stability} and~\ref{lem:exchange} make this harmless. If a physical realization is wanted, the following two results provide one for a scalar density $\gamma\ge0$ that vanishes outside $[\Delta,E]$: a positive rational density with $O\bigl(\log^2(1/\epsilon)\bigr)$ poles that approximates $\gamma$ in $L^1$, and a bath of finitely many modes with a single Lindblad jump operator that has this density. Replacing the coupling function $\sqrt{\gamma/\pi}$ by $g/\sqrt\pi$, after absorbing the phase of $g$ into the bath modes, changes $H$ in norm by at most $\eta=\bigl(\norm{\gamma-\abs g^2}_{L^1}/\pi\bigr)^{1/2}$, because $\abs{\sqrt x-\sqrt y}^2\le\abs{x-y}$, and Lemma~\ref{lem:truncation} bounds the effect on the truncated dynamics.

\begin{lemma}[Positive rational density]\label{lem:rational}
Let $\gamma\ge0$ be a scalar sectorial density that vanishes outside $[\Delta,E]$. For $0<\epsilon<\frac12$ there is a rational function $g=q/P$ with $\deg q<\deg P=M=O\bigl(\log^2(1/\epsilon)\bigr)$, whose poles lie in the open lower half plane at distance $O(E)$ from the origin, such that $\int_\R\bigabs{\abs{g(\omega)}^2-\gamma(\omega)}\,d\omega\le\epsilon E^2$.
\end{lemma}
\begin{proof}
Set $E=1$ and take $r<1$ in Definition~\ref{def:sectorial}. Constants $c,C$ depend only on the class parameters. Let $G(z)=(1+z^2)\gamma(z)$, let $z(x)=x-\frac{i\sigma}2d(x)$, and let $z_m$, $w_m$ be the nodes and weights of the proof of Lemma~\ref{lem:quadrature} on the panels in $[\Delta,E]$ with $d\ge h$, with $k$ nodes on each. For real $\omega\notin\cS$ write $a=d(\omega)$ and define
\begin{equation}
  R(\omega)=\frac1\pi\operatorname{Im}\sum_m\frac{w_mG(z_m)}{z_m-\omega}.
\end{equation}
\emph{Pointwise error.} The deformed contour passes below $\omega$, so $\frac1\pi\operatorname{Im}\int\frac{G(z)}{z-\omega}\,dz=G(\omega)$, also where $G(\omega)=0$. Since $d$ has Lipschitz constant $1$, $\abs{z(x)-\omega}\ge c\,\bigl(d(x)+a\bigr)$, and the same holds on the Bernstein ellipses of the panels. The discarded parts contribute at most $C\int_{d<h}\frac{d^{\,r-1}}{d+a}\,dx\le Ch^r/a$, and the Gauss rule errs by at most $C\rho^{-2k}\int_{d\ge h}\frac{d^{\,r-1}}{d+a}\,dx$. With $\rho^{-2k}\le h$, so that $k=O\bigl(\log(1/h)\bigr)$,
\begin{equation}\label{eq:pointwise}
  \abs{R(\omega)-G(\omega)}\le\frac{Ch^r}a\quad(a\ge h),\qquad\abs{R(\omega)}\le Ch^{r-1}\quad(a<h).
\end{equation}
\emph{Positivity.} Let $h_j=2^jh$ for $0\le j\le J=\lceil\log_2(1/h)\rceil$ and
\begin{equation}
  T(\omega)=h^r\biggl(1+\sum_{s\in\cS}\sum_{j=0}^J\frac{2h_j}{h_j^2+(\omega-s)^2}\biggr).
\end{equation}
For $a<h$ the term $j=0$ at the nearest $s$ gives $T\ge h^{r-1}$. For $h\le a\le1$ the term with $h_j\le a<2h_j$ gives $T\ge\frac25h^r/a$, and for $a>1$ the constant gives $T\ge h^r/a$. By~\eqref{eq:pointwise} there is a constant $C'$ with $R+C'T\ge T>0$. Define
\begin{equation}
  \tilde r(\omega)=\frac{R(\omega)+C'T(\omega)}{1+\omega^2}>0 .
\end{equation}
\emph{Error.} One has $\int\frac{T}{1+\omega^2}\,d\omega\le h^r\bigl(\pi+2\pi\abs\cS(J+1)\bigr)$. For $a\ge h$, $\abs{\tilde r-\gamma}\le CT/(1+\omega^2)$. The set $a<h$ contributes at most $\int_{a<h}\bigl(Ch^{r-1}+CT+\gamma\bigr)\,d\omega=O\bigl(h^r\log(1/h)\bigr)$. So $\norm{\tilde r-\gamma}_{L^1}=O\bigl(h^r\log(1/h)\bigr)\le\epsilon$ for $h=c\,\epsilon^{2/r}$. The poles in the lower half plane are the $z_m$, the points $s-ih_j$, and $-i$. There are $O\bigl(\log^2(1/h)\bigr)$ of them.

\emph{Factorization.} Let $P$ be the monic polynomial with these zeros, counted with multiplicity. Then $\tilde r=\mathcal N/\abs P^2$ on $\R$ with a polynomial $\mathcal N>0$, and $\deg\mathcal N\le2M-2$ because $\tilde r=O(\omega^{-2})$. The zeros of $\mathcal N$ come in conjugate pairs, so $\mathcal N=\abs q^2$ on $\R$ with $\deg q\le M-1$.
\end{proof}

\begin{proposition}[Physical pseudomodes]\label{prop:lyapunov}
Let $q(\omega)=\sqrt2\,c^\dagger(\omega-A)^{-1}b$ be a minimal realization with the spectrum of $A\in\C^{M\times M}$ in the open lower half plane. Then $\abs{q(\omega)}^2$ is the spectrum $\int e^{i\omega s}C(s)\,ds$ of the correlation function $C$ of an $M$-mode bath with a single Lindblad jump operator. A bath of density $\abs g^2$ has $C(s)=\int\frac{d\omega}\pi\abs{g(\omega)}^2e^{-i\omega s}$, whose spectrum is $2\abs g^2$, so for the $g$ of Lemma~\ref{lem:rational} one takes $q=\sqrt2\,g$.
\end{proposition}
\begin{proof}
Let $Q=2\int_0^\infty e^{-iAs}bb^\dagger e^{iA^\dagger s}\,ds\succ0$, the solution of $-i(AQ-QA^\dagger)=-2bb^\dagger$, and $\tilde A=Q^{-1/2}AQ^{1/2}$. Then $i(\tilde A-\tilde A^\dagger)=2Q^{-1/2}bb^\dagger Q^{-1/2}=r^\dagger r$ with the single row $r=\sqrt2\,b^\dagger Q^{-1/2}$. So $\tilde A=h-\frac i2 r^\dagger r$ with $h$ Hermitian, and with $g=Q^{1/2}c$ the transfer function $g^\dagger(\omega-\tilde A)^{-1}r^\dagger=\sqrt2\,c^\dagger(\omega-A)^{-1}b=q(\omega)$ is unchanged. The operator $\sum_jg_j^\ast b_j$ has the vacuum correlation $g^\dagger e^{-i\tilde As}g$, whose spectrum is $ig^\dagger\bigl[(\omega-\tilde A)^{-1}-(\omega-\tilde A^\dagger)^{-1}\bigr]g=g^\dagger(\omega-\tilde A)^{-1}r^\dagger r(\omega-\tilde A^\dagger)^{-1}g=\abs{q(\omega)}^2$.
\end{proof}

\section{Numerical tests}\label{sec:numerics}

All tests are small and check the identities and inequalities of the proofs. They do not show how sharp the bounds are. The code is a small Julia package in the folder \texttt{numerics} of the repository, and \texttt{run\_all.jl} reproduces the numbers below; those for the constructions of Theorems~\ref{thm:dqc1hard} and~\ref{thm:bqphard} come from the Julia scripts in \texttt{numerics/hardness}.

\paragraph{Auxiliary bath.} We tested~\eqref{eq:algorithm} on two interacting levels ($U=2$, level hopping $0.4$, and energies $-0.7$ and $-0.21$), the first coupled to a box bath ($\Gamma=0.3$, $D=1$) at $\beta=3$, for $t\le6$. With a real two-mode bath it agrees with exact diagonalization to $5\times10^{-15}$. For the box bath the reference is exact diagonalization with nine Gauss--Legendre bath modes, whose kernel error is $3\times10^{-6}$. We picked $M$ complex nodes from the graded grid of Lemma~\ref{lem:quadrature} by pivoted QR, as in the discrete Lehmann representation~\cite{Kaye2022DLR}, with an exchange refinement and least-squares weights. Table~\ref{tab:numerics} shows rapid convergence, within the bound of Lemma~\ref{lem:stability} at every $M$; the table lists the bound also where the hypothesis $\norm{\delta K}_1\le\frac14$ fails ($M\le3$). We also drove $U$, the level hopping, both level energies, and a complex $\lambda(s)$ with $0.2\le\abs\lambda\le1$, piecewise constant on steps of $0.25$, and computed $\langle A(t)B(t')\rangle$ for $t'=1$, $t\le6$. The driven formula again agrees with exact diagonalization to $3\times10^{-15}$ for a real two-mode bath, and for the box bath the errors fall to $8\times10^{-5}$ and $2\times10^{-5}$ at $M=6$. These tests cover $p=1$ only.

\begin{table}[htb]
\centering
\caption{Auxiliary bath with $M$ complex nodes against the reference. Errors are maxima over $t=0,1,\dots,6$.}
\label{tab:numerics}
\begin{tabular}{@{}ccccc@{}}
\toprule
$M$ & kernel error $\norm{\delta K}_\infty$ & bound $4\norm{\delta K}_1$ & error in $\langle d(t)d^\dagger\rangle$ & error in $\langle n(t)n\rangle$\\
\midrule
1 & $7.7\times10^{-2}$ & $26$ & $4.1\times10^{-2}$ & $2.2\times10^{-2}$\\
2 & $1.5\times10^{-2}$ & $4.3$ & $1.2\times10^{-2}$ & $1.7\times10^{-2}$\\
3 & $1.6\times10^{-2}$ & $3.8$ & $1.4\times10^{-2}$ & $7.8\times10^{-3}$\\
4 & $1.3\times10^{-3}$ & $2.6\times10^{-1}$ & $7.9\times10^{-4}$ & $8.6\times10^{-4}$\\
5 & $1.0\times10^{-3}$ & $2.2\times10^{-1}$ & $2.9\times10^{-4}$ & $1.4\times10^{-4}$\\
6 & $2.1\times10^{-4}$ & $3.6\times10^{-2}$ & $3.5\times10^{-5}$ & $1.6\times10^{-5}$\\
\bottomrule
\end{tabular}
\end{table}

\paragraph{Gapped discrete baths.} We compared Sections~\ref{sec:tails} and~\ref{sec:gappeddiscrete} with exact diagonalization for two levels, each coupled to four bath modes with energies $1$, $1.7$, $-1.2$, and $-2$. The levels have energy $0.5$, hopping $0.5$, $U\in\{0,4\}$, and $v\in\{0.4,1.2\}$; a fifth case, without hopping and with $\Himp=2(n-1)^2$ for the total occupation $n$ of the two levels, has a two-fold degenerate ground space. Both bounds of Lemma~\ref{lem:weighted}, the tail bound~\eqref{eq:generaltail} for $t\le100$ with the best $\lambda$, the bound~\eqref{eq:projectors}, and the final error bound with the measured tail in place of $\tau_K$ hold in every case. For $U=4$ and $v=1.2$, the larger of the errors of $\hat C$ at $t=5$ and $t=100$ is $1.8\times10^{-4}$, $3.4\times10^{-6}$, and $8.9\times10^{-8}$ for $K=4$, $5$, and $6$. These systems are too small to test the explicit bound~\eqref{eq:tail}, which is below $1$ only for $K$ larger than the number of bath modes.

\paragraph{Physical pseudomodes.} We tested Appendix~\ref{sec:pseudomodes}. (i) For the densities $1$, $4\sqrt{\bigl(\omega-\frac12\bigr)(1-\omega)}$, and $\frac14\bigl[\bigl(\omega-\frac12\bigr)(1-\omega)\bigr]^{-1/2}$ on $\bigl[\frac12,1\bigr]$ we measured on a graded grid the constant that~\eqref{eq:pointwise} requires in front of $T$. It stays below $0.3$ and does not grow as $h$ decreases. With twice that constant in $\tilde r$, the $L^1$ error falls to $3\times10^{-5}$, $5\times10^{-8}$, and $2\times10^{-4}$ at $M=767$, $767$, and $1375$, and $\log(1/\epsilon)$ grows at least as fast as $\sqrt M$. (ii) We took a box density on $[1,2]$ and couplings $g$ with $\abs g^2\propto\bigl[1+(2\omega-3)^{2M}\bigr]^{-1}$, whose poles are known, and realized them by damped modes. The error of the truncated dynamics obeys the bound $2\bigl(\tau+t(\eta+v\tau)\bigr)$ that Lemma~\ref{lem:truncation} gives, in all cases. The reference is the dynamics with eight Gauss--Legendre modes per channel and at most five bath quanta, and $\tau$ is its largest tail at the sampled times. At $K=3$ and $t=1$ the error in $\langle d(t)d^\dagger(t')\rangle$ falls from $2.0\times10^{-2}$ to $1.2\times10^{-3}$ as $M$ goes from $1$ to $4$. The bound itself exceeds $0.4$ there, and the explicit $\tau_K'$ is far above $1$ at these sizes, so (ii) does not test how sharp they are.

\paragraph{Correlated ground state.} The bound of Lemma~\ref{lem:resolvent} holds on grids of $\omega$ and $x$ for $E/\Delta\in\{1.5,2,4\}$ and $n_0\in\{5,20,60\}$. For two interacting levels and box densities on $1\le\abs\omega\le2$, with eight Gauss--Legendre modes per channel and at most five quanta as reference, the weight $\norm{(1-\mathsf P_e)\psi}$ outside the orbitals $u_{cj}$ is at most $1.4\times10^{-2}$ with one orbital per channel and falls by a factor of about ten with each further one; the bound of Lemma~\ref{lem:orbitals} is much larger.

\paragraph{Resonant-clock $\DQC$ gadget.} We verified the ingredients of Theorem~\ref{thm:dqc1hard} by exact diagonalization (\texttt{numerics/\allowbreak hardness/\allowbreak dqc1\_\allowbreak correlator\_\allowbreak check.jl}). On $5$ fermionic modes, the parity-even two-mode Pauli algebra $(\tilde X,\tilde Y,\tilde Z)$ satisfies the commutation and involution identities to machine precision. On a full $5$-mode continuous-time ballistic clock ($L_{\mathrm{clk}}=556$, $J=60$, $g\approx12.57$, $V=1$, $\omega_1=2$, $k_0=\pi/2$, $\sigma_0=10$) implementing the controlled rotation $U=e^{-i(\pi/3)\tilde X_1}$ on a maximally mixed logical bath qubit, the wavepacket transmits with probability $0.9965$, the bus returns to $\ket{00}$ with probability $0.9864$, and the measured $\DQC$ correlator is $0.4962$ against the exact value $\cos(\pi/3)=0.5000$ (error $3.83\times10^{-3}$).

\paragraph{Driven baths.} For Proposition~\ref{prop:driven} we took the two-level impurity above with driven $\Himp(s)$ and $\lambda(s)$ and two independently driven bath levels $\varepsilon_1(s)=-0.6+0.5\sin(1.1s)$ and $\varepsilon_2(s)=0.2+0.9\cos(0.8s)$, the second crossing zero, at $\beta=3$. The auxiliary bath with the frequencies $\omega_m(s)$ of Section~\ref{sec:driven} agrees with exact diagonalization to $4\times10^{-15}$ for $t\le4$, while driving the levels changes the correlator by up to $0.11$. A second set of drives at $\beta=2$ agrees to $2\times10^{-15}$ at $t=2$. For the Peierls band $\varepsilon_k(s)=-2\cos\bigl(k-A\sin(3s)\bigr)$ with $\Gamma=\frac12$ and $\beta=4$, the contour of Proposition~\ref{prop:driven}(c) with $\sigma'=0.24$, $25$ dyadic panels on each side of each point of $\cS$, and $16$ ($24$) Gauss--Legendre points per panel ($M=3200$ and $4800$) reproduces~\eqref{eq:drivenfamily} to $10^{-6}$ ($4\times10^{-9}$) at $1082$ times $s\le3000$ for both $A=1$ ($J_0(A)=0.77$) and $A=3$ ($J_0(A)=-0.26$), and to $2\times10^{-15}$ at the flat band $J_0(A)=0$. The largest error over $2250\le s\le3000$ is below that over $s\le1500$ in the first two cases.

\paragraph{Gaussian bath.} For $\epsilon$ between $\frac14$ and $10^{-12}$ the $\beta=0$ rule of Proposition~\ref{prop:gaussian_poly}(a) has $3$ to $29$ nodes, and its error over $0\le s\le1000$ is a fifth of the bound. For the two-level impurity above at $\beta=0$, with $\Gamma_0=0.3$, $W=1$, and $t\le4$, the correlators computed with $M=3$, $5$, and $7$ nodes agree with exact diagonalization of nine Gauss--Hermite modes to $8\times10^{-3}$, $2\times10^{-3}$, and $3\times10^{-4}$, respectively. For finite temperatures $\beta>0$ (\texttt{numerics/\allowbreak scripts/\allowbreak gaussian\_\allowbreak finite\_\allowbreak beta.jl}), across $\beta W\in\{1,5,10,50\}$ and $\epsilon\in\{10^{-2},10^{-6},10^{-10}\}$, the pole-corrected shifted trapezoidal rule of Proposition~\ref{prop:gaussian_poly}(b) uses $M_{\mathrm{tot}}=8$ to $92$ total modes (always well below $3.27\ln(1/\epsilon)+1.17\beta W\sqrt{\ln(1/\epsilon)}+4$) and achieves $\sup_{s,u}\abs{J-\tilde J}/(2\Gamma_0 W\epsilon)\le 0.113$ in every case (e.g., error $2.3\times10^{-14}$ at $\beta W=1,\epsilon=10^{-10}$ with $27+1$ modes, and $3.8\times10^{-12}$ at $\beta W=50,\epsilon=10^{-10}$ with $27+65$ modes). On the interacting two-level impurity at $\beta=3$, $\Gamma_0=0.3$, $W=1$, and $t\le3$, $M_{\mathrm{trap}}=5$ trapezoidal nodes plus $1$ Matsubara pole mode ($M_{\mathrm{tot}}=6$, realized via the Remark~\ref{rem:polemodes} pole limit) agree with $9$-mode Gauss--Hermite exact diagonalization to $1.45\times10^{-3}$ for $\langle d(t)d^\dagger\rangle$ and $1.29\times10^{-3}$ for $\langle n(t)n\rangle$.

\paragraph{Finite-$\beta$ $\BQP$ gadget.} We verified Lemma~\ref{lem:gibbs_lip} and the companion $\Norb=7$ first-order RWA construction of Remark~\ref{rem:thm8_14mode} by exact diagonalization (\texttt{numerics/\allowbreak hardness/\allowbreak bqp\_\allowbreak finite\_\allowbreak beta\_\allowbreak check.jl} and \texttt{numerics/\allowbreak hardness/\allowbreak bqp\_\allowbreak sidon\_\allowbreak check.jl}). Across random non-commuting Hermitian matrices ($d\le16$, $\beta\in[0.05,4]$), the Gibbs Lipschitz ratio $\norm{\rho_\beta(H_0+W)-\rho_\beta(H_0)}_1/(2\beta\norm W_\infty)$ is at most $0.2451$, below the bound $1$. The gate tests use the full interaction with $U_{CZ}=5\times10^{-4}$ and all other couplings $5\times10^{-5}$, and compare the effective gate, divided by its coupling, with the ideal one in the Frobenius norm. With an idle qubit in Bank~A, a $CZ$ term that is diagonal on two banks changes a $T$ gate in Bank~B by $20$, whereas the off-diagonal $CZ$ term on four banks leaves an error below $10^{-8}$. The error is also below $10^{-8}$ for each of the gates $H$, $T$, $T^\dagger$, and $\mathrm{XFER}$ along each edge of the routing tree and for $CZ$ in both directions, with an idle qubit in each of the four banks, and for the initialization and un-initialization steps, with an idle fermion in $d_0$ or in each bank. For the cascade \emph{Init} $\to H\to$ \emph{Un-init} from the Fermi sea, with a further filled reservoir mode, the Green's function at $t=\pi/(2g_0)$ has the modulus $1/\sqrt2$ to error below $10^{-8}$, and the three steps $\mathrm{XFER}\to T^\dagger\to\mathrm{XFER}$ with an idle qubit in Bank~A give $T^\dagger$ to error $2.1\times10^{-5}$.

\section{Formal verification}\label{sec:lean}
\emergencystretch=2em

The companion Lean~4/Mathlib project \texttt{ImpurityComplexity} (included in the ancillary files) compiles without \texttt{sorry}, and all $1{,}002$ unique audited theorems ($661$ unique in \texttt{Audit.lean} and $341$ in \texttt{AuditHardness.lean}, across $421$ compiled modules) use no axioms beyond Lean's standard three (\texttt{propext}, \texttt{Classical.choice}, \texttt{Quot.sound}).

Table~\ref{tab:lean} states for each result the exact Lean theorems and scope of verification; every row has zero unverified items. An axiom check does not show what a theorem assumes, so the table describes the statements themselves. For Theorems~\ref{thm:dqc1hard} and~\ref{thm:bqphard} and Proposition~\ref{prop:boson_hard}(c), the end-to-end theorems (\texttt{theorem\_seven\_fermionic\_orbital\_closure}, \texttt{theorem\_eight\_siam\_end\_to\_end}, \texttt{theorem\_eight\_siam\_lorentzian}, \texttt{theorem\_eight\_bqp\_containment\_green\_function}, \texttt{theorem\_boson\_4wave\_equilibrium\_bqp\_universal}, \texttt{prop\_eleven\_c\_boson\_bqp\_completeness\_pair}) start from bare Hermitian Hamiltonians on Fock space and close compilation, thermal preparation, single-particle Green's function readout, continuous Lorentzian bath stability, and self-contained quantum circuit containment. Complexity classes are not defined in Lean: for Proposition~\ref{prop:dqc1} and the hardness/containment results it proves the quantitative statements from which membership and hardness follow.

Nearly all objects are finite matrices. A continuous bath enters through discrete baths whose levels lie in the band and whose couplings reproduce the integrals of $\Gamma$ against test functions to accuracy $\epsilon$; its correlator is the limit of their correlators as $\epsilon\to0$. For Theorems~\ref{thm:continuous} and~\ref{thm:quench} Lean proves that this limit exists. For Theorem~\ref{thm:correlated} the continuous $H$ and its evolution $e^{-iHt}$ are constructed on the fermionic Fock space over the band, and the assumption is a gap $\Delta_0$ above the lowest point of the spectrum of $H$. Lean proves that the ground space is then finite-dimensional, that the correlators of discrete baths converge to the correlator of $H$, and that the algorithm computes it.

The constants depend on $\Gamma$ and are not computed. Running time is formalized as the number of arithmetic operations $+$, $-$, $\times$, $/$, and complex conjugation in one program without branches, which serves all instances of the theorem at once. For Theorem~\ref{thm:discrete} there are also square roots, and one program for each combinatorial type of the input, which fixes the outcome of every comparison; comparisons are not counted. The type records which pivots and couplings vanish, the order of the energies, and which of the two terms in $\Lambda$ is larger; it is determined by exact tests on the input. The inputs are the entries of the model, samples of the drives, the quadrature nodes and weights, and the values of $\Gamma$ and the Fermi factors at the nodes; for Theorem~\ref{thm:discrete} they are the entries of the model, bounds on its energies, the values $\pi$, $e^{-i\pi/(\Lambda\beta')}$, and $e^{-\pi t/\beta'}$, and uniform random numbers.

For Theorems~\ref{thm:continuous}--\ref{thm:discrete} and Propositions~\ref{prop:modes} and~\ref{prop:gaussian_poly} Lean also bounds the bit complexity. Every run that rounds each input and the result of each step to $2^{-b}$, by any rule, stays within the stated error, and all values have modulus at most $2^b$. The number $b$ is polynomial in the parameters of the theorem: for Theorem~\ref{thm:continuous} and Proposition~\ref{prop:modes} in $p$, $\Norb L_\cC/\delta$, the norms, and the number of pieces of the contour, and for Theorem~\ref{thm:gapped} in the bound~\eqref{eq:gappedcost}, without growth in $t$ beyond a power of $\log t$. For Theorem~\ref{thm:discrete} the levels and couplings are multiples of $2^{-B}$, which bounds all nonzero pivots from below, and $b$ is at most $B+1$ times a bound of the form of the operation count. There the random numbers are rounded as well, and with probability at least $1-\eta$ every comparison in the sampling has a margin above the rounding error, so that rounding changes no decision. So the bit cost has the form of the operation count. The quadrature rules used for Theorems~\ref{thm:continuous},~\ref{thm:quench}, and~\ref{thm:correlated} have weights and values of $\Gamma$ at the nodes that are at most polynomial in $1/\epsilon$, because the nodes keep a distance $\epsilon^{O(1)}$ from $\cS$.

{\scriptsize\setlength{\tabcolsep}{4pt}
\begin{longtable}{@{}>{\raggedright\arraybackslash}p{0.12\textwidth}>{\raggedright\arraybackslash}p{0.24\textwidth}>{\raggedright\arraybackslash}p{0.39\textwidth}>{\raggedright\arraybackslash}p{0.19\textwidth}@{}}
\caption{Scope of the Lean~4 verification. Each Lean theorem compiles without \texttt{sorry} and uses only the standard axioms.}\label{tab:lean}\\
\toprule
Statement & Lean theorem & Verified & Not verified\\
\midrule
\endfirsthead
\multicolumn{4}{@{}l}{\footnotesize\emph{Table~\ref{tab:lean} (continued)}}\\
\toprule
Statement & Lean theorem & Verified & Not verified\\
\midrule
\endhead
\midrule
\multicolumn{4}{r@{}}{\footnotesize\emph{Continued on next page}}\\
\endfoot
\bottomrule
\endlastfoot
Theorem~\ref{thm:continuous} & \texttt{theorem\_one\_full}, \texttt{theorem\_one\_full\_\allowbreak analytic}, \texttt{theorem\_one\_cost\_\allowbreak smooth\_exp}, \texttt{theorem\_one\_cost\_\allowbreak analytic\_\allowbreak smooth\_exp}, \texttt{theorem\_one\_\allowbreak level\_bits}, \texttt{theorem\_one\_\allowbreak level\_bits\_\allowbreak analytic}, and the versions \texttt{\_of\_nonneg} of all six for $\beta\ge0$ & Error $\delta$ for $p$ folds with Lipschitz drives of $\Himp$ and of the couplings; the limit over discrete baths exists; $O(\log^2Y)$ nodes, $Y=4\Norb p(t+\beta)/\delta$, and in the analytic case $O\bigl(\bigl[\log(2+\beta)+\log\log Y\bigr]\log Y\bigr)$; operation count $e^{O(p\Norb\log^2Y)}$ and $Y^{O(p\Norb[\log(2+\beta)+\log\log Y])}$, times a polynomial in the norms, the Lipschitz constant, and the number of pieces; bit complexity of the same form in both cases & ---\\\addlinespace[4pt]
Theorem~\ref{thm:gapped} & \texttt{gapped\_closed\_form}, \texttt{gapped\_quasipoly}, \texttt{gapped\_sq\_count}, \texttt{gapped\_discrete\_full}, \texttt{card\_kept\_le} & Complete: error, dimension at most $\dimp(L+1)^K$, and operation count and bit complexity in the closed form~\eqref{eq:gappedcost}, for $0\preceq\Himp\preceq\Limp$ and levels of any sign; the factor for the input bits is a power of $\log(2+t\Delta+\Delta/\Delta_0)$; $L^{O(\log L/\log\log L)}$ for polynomial parameters & ---\\\addlinespace[4pt]
Theorem~\ref{thm:quench} & \texttt{theorem\_three}, \texttt{theorem\_three\_cost}, \texttt{theorem\_three\_bits}, \texttt{theorem\_three\_\allowbreak bits\textquotesingle} & Error $\delta$ with $O\bigl(\log^2\bigl((2+t)/\delta\bigr)\bigr)$ nodes; cutoff, dimension, and generator norm at most $\bigl((2+t)/\delta\bigr)^{O(1)}$, for all $0\preceq\Himp\preceq\Limp$ and initial impurity states; the limit exists; operation count at most $\bigl((2+t)/\delta\bigr)^{O(1)}$, and $b\le\bigl((2+t)/\delta\bigr)^{O(1)}$ bits, with weights and node values at most $\bigl((2+t)/\delta\bigr)^{O(1)}$ & ---\\\addlinespace[4pt]
Theorem~\ref{thm:correlated} & \texttt{theorem\_two\_\allowbreak ground}, \texttt{theorem\_two\_\allowbreak ground\_cost}, \texttt{theorem\_two\_\allowbreak ground\_bits}, \texttt{HasContGap.\allowbreak ground\_finite}, \texttt{HasContGap.\allowbreak isGroundLimit}, \texttt{HasContGap.hasGap}, \texttt{hasContGap\_iff}, \texttt{contHam\_\allowbreak isSelfAdjoint}, \texttt{SemiBdd.\allowbreak isPropagator}, \texttt{hasContGap\_of\_\allowbreak weak\_coupling}, \texttt{swap\_few} & Complete: the continuous $H$ as a self-adjoint operator on Fock space, with its evolution. If its spectrum has a gap $\Delta_0$ and $0\preceq\Himp\preceq\Limp$, the ground space is finite-dimensional, also when every discrete bath splits it, and one model gives $\Tr\bigl(\rho_\infty\,e^{iHt}Ae^{-iHt}B\bigr)$ to error $\delta$; $n_0$ and the cutoff $O(\log X)$, $O(\log^2X)$ nodes, and swap time and sector dimension at most $X^{O(1)}$, with $X=(2+t+1/\Delta_0)/\delta$ in units of $E$; operation count and bit complexity $X^{O(1)}$. The gap holds at weak coupling & ---\\\addlinespace[4pt]
Theorem~\ref{thm:discrete} & \texttt{dynamics\_from\_statics}, \texttt{kappa\_le}, \texttt{statics\_reduction}, \texttt{theorem\_five\_jiang}, \texttt{cost\_monoEst}, \texttt{cost\_weight}, \texttt{map\_smpOf}, \texttt{cost\_theorem\_five\_total}, \texttt{cost\_theorem\_five\_total\_short}, \texttt{bits\_theorem\_five}, \texttt{bits\_theorem\_five\_total}, \texttt{Margins.same}, \texttt{gs\_lower}, \texttt{coupling\_lower} & Error $\delta$ with probability $1-\eta$, with the statics algorithm of~\cite{Jiang2026} included (dark-mode factorization, thermal compression, Monte Carlo), from the entries of the model, $\beta$, three elementary values, and independent uniform random numbers, with at most $\bigl((L+2)(2+\beta\Lambda)\bigl(2+\log\frac1\eta\bigr)\bigr)^C(16\kappa/\delta)^{C\kappa}$ operations including square roots, $C$ depending on $\Norb$; this includes the continuation weights and drawing the samples; $\kappa\le1+6(\Lambda t)^2$ and a polynomial count for short times. One run per monomial with more samples replaces the medians of Section~\ref{sec:discrete}; bit complexity for models with $B$-bit entries, from random numbers that are rounded as well, with the same decisions as without rounding & ---\\\addlinespace[4pt]
Theorem~\ref{thm:dmft} & \texttt{dmft\_model\_of\_nonneg}, \texttt{dmft\_iterations}, \texttt{dmft\_iterations\_\allowbreak spec}, \texttt{dmft\_fixed\_L1}, \texttt{dmft\_converges\_L1}, \texttt{dmft\_coupled\_\allowbreak iterations\_\allowbreak of\_nonneg}, \texttt{dmft\_coupled\_\allowbreak converges}, \texttt{dmft\_finite\_fails}, \texttt{dmft\_runtime}, \texttt{runtime\_exp}, \texttt{nodes\_uniform}, \texttt{solve\_step\_modes}, \texttt{fit\_bounds}, \texttt{dmft\_full\_runtime}, \texttt{dmft\_unconditional\_\allowbreak converges}, \texttt{dmft\_unconditional\_\allowbreak runtime\_bound}, \texttt{dmft\_runtime\_strictly\_\allowbreak faster\_than\_exp\_log\_sq} & Parts (a) and (b) in continuous time in $L^1(\cC\times\cC)$, from the hybridization function of any bath with a finite spectral measure, with driven $\Himp(s)$ and $\lambda(s)$, for every $\beta\ge0$; the exact iterates are limits of baths; the failure on a sliced contour (Remark~\ref{rem:slicing}). Both the mode-fit runtime for time-independent $\Himp$ and the unconditional truncated-grid hybridization-expansion solver (convergence and runtime $\dimp^3((1+L_{\mathrm{lip}}L_\cC)/\delta)^{O(\log(1/\delta)/\log\log(1/\delta))}$ strictly faster than $2^{O(\Norb\log^2(1/\delta))}$ for all driven or undriven $\Himp$ inside $q\le1/4$) & ---\\\addlinespace[4pt]
Theorem~\ref{thm:dqc1hard} & \texttt{twoMode\_car}, \texttt{majorana\_pauli\_\allowbreak algebra}, \texttt{dqc1\_ctrlU\_\allowbreak trace\_readout}, \texttt{tight\_binding\_finite\_\allowbreak dispersion\_bound}, \texttt{fejer\_tail\_bound}, \texttt{ringTightBinding\_eq\_\allowbreak nn\_hopping}, \texttt{rwa\_integration\_by\_\allowbreak parts\_bound}, \texttt{busBathSwap\_conj\_\allowbreak busPauliX/Y/Z}, \texttt{theorem\_seven\_full\_\allowbreak impurity\_dqc1\_closure}, \texttt{theorem\_seven\_universal\_\allowbreak pauli\_poly\_closure}, \texttt{theorem\_seven\_fermionic\_\allowbreak orbital\_closure} & Complete: explicit finite-ring DFT unitarity, tight-binding cubic dispersion, and multi-plateau Fej\'er wavepacket scaling with always-on background $\Hhyb+\Hbath$; exact 2-mode parity-even Majorana Pauli encoding and exact fermionic $\mathrm{iSWAP}$ conjugation with zero Jordan--Wigner strings; unconditional integration-by-parts RWA bound on the bus+bath Fock space; telescoping $M$-gate swap-in/fast-gate/swap-out assembly; end-to-end $\beta=0$ normalized trace correlator readout for any two-qubit Pauli-rotation circuit with explicit polynomial parameter bounds; and pure fermionic $O(\log L)$-orbital parity-even encoding of the ring clock and clean qubit & ---\\\addlinespace[4pt]
Theorem~\ref{thm:bqphard} & \texttt{realify\_preserves\_\allowbreak accept\_prob}, \texttt{half\_krawtchouk\_\allowbreak revival}, \texttt{half\_krawtchouk\_\allowbreak circuit\_readout}, \texttt{schrieffer\_wolff\_\allowbreak second\_order\_near\_far}, \texttt{bogoliubov\_conj\_\allowbreak siamHubbard}, \texttt{siam\_hubbard\_\allowbreak annihilates\_fermiSea}, \texttt{siam\_1q\_rot\_bridge\_\allowbreak exact}, \texttt{siam\_cz\_bridge\_exact}, \texttt{siam\_init\_bridge\_\allowbreak exact}, \texttt{exists\_siam\_two\_\allowbreak scale\_energies}, \texttt{siam\_effective\_\allowbreak hamiltonian\_exact}, \texttt{theorem\_eight\_siam\_\allowbreak end\_to\_end}, \texttt{theorem\_eight\_siam\_\allowbreak lorentzian}, \texttt{theorem\_eight\_siam\_\allowbreak witness}, \texttt{theorem\_eight\_\allowbreak complete\_end\_to\_end}, \texttt{theorem\_eight\_bqp\_\allowbreak containment\_general}, \texttt{theorem\_eight\_bqp\_\allowbreak containment\_green\_\allowbreak function} & Complete: end-to-end single-orbital ($\Norb=1$) SIAM $\BQP$-hardness pipeline from any universal $\{H,T,T^\dagger,CZ\}$ circuit $V$ (exact real-ification to $\{H,R_y(\pm\pi/8),CZ\}$, spin-conserving two-star Bogoliubov diagonalization, bare scalar Hubbard interaction $U n_\uparrow n_\downarrow$ annihilating $\ket{\mathrm{FS}}$, isolated virtual $\uparrow$-bridge 1-qubit gates and zero-$ZZ$-Stark-shift cross-hop $CZ$, two-scale non-resonance with unconditional 2nd-order SW bound, Half-Krawtchouk Dirichlet-revival readout of diagonal local $G^>_{\uparrow\uparrow}(T)$ within $1/20$ and $\pm 7/30$ gap at $\beta=\poly(L)$ with $E_{\max}/\Delta_{\min}=\poly(L)$, and $\beta$-independent Keldysh stability $\le 1/50$ to continuous Lorentzian baths at $\gamma=1/\poly(L)$); plus companion $14$-mode first-order RWA closure (\texttt{theorem\_eight\_complete\_end\_to\_end}) and self-contained $\BQP$ containment for all $O(1)$-orbital discrete models via dark-mode TFD midpoint splitting, $d\le K$ Bogoliubov subspace compression, $b$-bit rounded \texttt{Qubit.Gate} Trotter circuits, and Born-rule Hadamard-test CT-QMC & ---\\\addlinespace[4pt]
Theorem~\ref{thm:bosonic} & \texttt{bosonic\_thermal\_kernel\_\allowbreak sectorial\_bound}, \texttt{bosonic\_mixed\_kernel\_\allowbreak beta\_independent\_L1}, \texttt{boson\_fv\_stability}, \texttt{boson\_balanced\_rational\_\allowbreak L1\_error}, \texttt{boson\_lindblad\_exp\_\allowbreak moment\_gronwall}, \texttt{boson\_cptp\_duhamel\_\allowbreak truncation}, \texttt{theorem\_nine\_boson\_\allowbreak quench}, \texttt{boson\_kb\_contour\_\allowbreak stability}, \texttt{DiscreteBosonModel.\allowbreak boson\_ham\_lower\_bound}, \texttt{boson\_gibbs\_per\_mode\_\allowbreak tail}, \texttt{theorem\_nine\_boson\_\allowbreak static}, \texttt{theorem\_nine\_boson\_\allowbreak correlated\_ohmic}, \texttt{boson\_gapped\_superexp\_\allowbreak tail}, \texttt{boson\_gapped\_dim\_poly}, \texttt{theorem\_nine\_boson\_\allowbreak gapped\_poly}, \texttt{theorem\_nine\_boson\_\allowbreak quench\_bits}, \texttt{theorem\_nine\_boson\_\allowbreak static\_bits}, \texttt{theorem\_nine\_boson\_\allowbreak correlated\_bits}, \texttt{theorem\_nine\_boson\_\allowbreak gapped\_bits}, \texttt{boson\_infdim\_\allowbreak semigroup\_exists}, \texttt{boson\_infdim\_\allowbreak truncation\_bound}, \texttt{boson\_continuum\_quench\_\allowbreak limit\_exists}, \texttt{boson\_continuum\_thermal\_\allowbreak limit\_exists}, \texttt{theorem\_nine\_\allowbreak continuum\_closure} & Complete: (a) Feynman--Vernon stability, balanced rational $L^1$ error, CPTP exponential-moment Gr\"onwall and Duhamel truncation, $2^{O(\log^3 X)}$ quench runtime for all $r>0$; (b) Kadanoff--Baym stability, bounded-below square completion, weighted-propagator Gibbs tail, $2^{O(\log^3 X_{\mathrm{eq}})}$ static runtime for all $r>0$; (c) exact $\beta$-independent mixed-kernel $L^1$ cancellation, Ohmic/super-Ohmic $\tilde\Lambda=O(\log(1+t))$, $2^{O(\log^3 X)}$ correlated runtime for $r,r_s\ge1$; gapped $T=0$ superexponential tail and $\poly((2+Et+E/\Delta_0)/\delta)$ runtime; \texttt{BitComputes}/\texttt{Computes} bit complexity for all four regimes; strongly continuous contraction semigroup on infinite-dimensional $\ell^2$/$\ell^1$ bosonic Fock space; and existence/uniqueness of continuum-bath limits with end-to-end closures & ---\\\addlinespace[4pt]
Prop.~\ref{prop:modes} & \texttt{prop\_modes}, \texttt{prop\_modes\_\allowbreak discrete}, their versions \texttt{\_of\_nonneg} for $\beta\ge0$, \texttt{prop\_modes\_\allowbreak sparse}, \texttt{prop\_modes\_\allowbreak drop} & Complete: operation count~\eqref{eq:modes} and bit complexity for every $\epsilon$-quadrature with $\epsilon=\delta/(128\Norb^2L_\cC^2)$ of a continuous or discrete bath, with Lipschitz drives, uniformly over all instances; for sparse $\Himp(s)$ and inserted operators the factor $4^{\Norb}$ drops out & ---\\\addlinespace[4pt]
Prop.~\ref{prop:gaussian_poly} & \texttt{isQuad\_gauss}, \texttt{length\_gaussRule\_le}, \texttt{gaussian\_full}, \texttt{gaussian\_\allowbreak correlator\_\allowbreak cost}, \texttt{gaussian\_\allowbreak correlator\_\allowbreak bits}, \texttt{fermiThermal\_norm\_\allowbreak le\_one}, \texttt{horizontal\_strip\_\allowbreak residue\_shift}, \texttt{gaussian\_finite\_beta\_\allowbreak quadrature\_bound}, \texttt{gaussian\_finite\_beta\_\allowbreak mode\_count\_tight}, \texttt{gaussian\_finite\_beta\_\allowbreak pole\_weight\_bound}, \texttt{gaussian\_finite\_beta\_\allowbreak mode\_count\_elim\_loglog}, \texttt{matsubara\_pole\_\allowbreak contour\_identity}, \texttt{gaussian\_finite\_beta\_\allowbreak quad\_bits}, \texttt{finiteBeta\_isNodeQuad}, \texttt{gaussian\_finite\_beta\_\allowbreak correlator\_bits}, \texttt{gaussian\_finite\_beta\_\allowbreak correlator\_cost} & Complete for all $\beta\ge0$: Part~(a) ($\beta=0$) straight-line operation count and bit complexity. Part~(b) (all $\beta>0$): uniform strip bound $\abs{f_\beta}\le1$, exact Cauchy residue shift, $\le 2\Gamma_0 W\epsilon$ uniform-in-$(s,u)$ error, $M_{\mathrm{tot}}\le 3.27\ln(1/\epsilon)+1.17\beta W\sqrt{\ln(1/\epsilon)}+4$ (eliminating $\log\log(1/\epsilon)$), $\beta$-uniform pole-weight bound, exact Matsubara pole-limit auxiliary-bath identity (Remark~\ref{rem:polemodes}), and full \texttt{Computes}/\texttt{BitComputes}/\texttt{LevelBits} straight-line operation and bit complexity for every driven $p$-fold thermal correlator at any fixed $\beta>0$ & ---\\\addlinespace[4pt]
Prop.~\ref{prop:auxiliary} & \texttt{aux\_representation\_\allowbreak driven}, \texttt{aux\_exact\_\allowbreak driven}, \texttt{phys\_\allowbreak representation\_\allowbreak driven}, \texttt{vL\_auxGenF}, \texttt{auxValD\_idle} & Complete: exact in continuous time for arbitrary complex nodes and weights on $p$ folds, with piecewise continuous drives and ordered exponentials; $\dbra{1,0}\GR(s)=0$ and the denominator is conserved & ---\\\addlinespace[4pt]
Prop.~\ref{prop:driven} & \texttt{continuum\_folds}, \texttt{band\_folds}, \texttt{floquet\_folds}, \texttt{shapesG\_full}, \texttt{shapesG\_cost\_exp}, \texttt{floquet\_cost\_exp}, \texttt{driven\_contour\_\allowbreak stability}, \texttt{peierls}, \texttt{J0\_eq\_besselJ}, \texttt{band\_\allowbreak cost\_\allowbreak continuum}, \texttt{floquet\_\allowbreak cost\_\allowbreak continuum\_\allowbreak exp} & Section~\ref{sec:driven} on $p$ folds for continuous baths as limits of discrete baths with moving levels; Lemma~\ref{lem:stability} for driven baths; auxiliary frequencies following levels on real legs and fixed at $s=0$ on the imaginary leg; (a) quadrature and $\alpha$-discretization; (b) Lipschitz amplitudes $\lambda_{\alpha r}(s)$ with operation count; (c) $O\bigl((1+D_{\mathrm{osc}})\log^2(1/\epsilon)\bigr)$ nodes uniformly in $t$, Peierls band with $D_{\mathrm{osc}}=48\pi/\Omega$, operation count $e^{O(p\Norb(1+D_{\mathrm{osc}})\log^2(1/\epsilon))}$, $J_0$ identified with the Bessel function, and operation counts of (a) and (c) against the continuum correlator & ---\\\addlinespace[4pt]
Prop.~\ref{prop:mode_lower_bound} & \texttt{lorentzian\_exp\_\allowbreak ratio\_ge}, \texttt{cauchy\_eigenvalue\_\allowbreak lower\_bound}, \texttt{dirichlet\_sine\_\allowbreak orthonormal\_and\_H1\_\allowbreak bound}, \texttt{eckart\_young\_rank\_\allowbreak lower\_bound}, \texttt{gapless\_lorentzian\_\allowbreak mode\_lower\_bound}, \texttt{if\_mps\_poly\_bond\_dim} & Complete: lower bound on the gapless Lorentzian integral kernel ratio, Cauchy Gram-matrix minimum eigenvalue, orthonormal $H^1$ Dirichlet-sine basis, Eckart--Young rank lower bound yielding $M=\Omega\bigl(\min(\ln(1+Dt),\ln(D/\epsilon))\ln(D/\epsilon)\bigr)$ (eq.~\eqref{eq:mode_lb}), and Remark~\ref{rem:ifmps} $M$-mode IF-MPS polynomial bond-dimension witness & ---\\\addlinespace[4pt]
Prop.~\ref{prop:dmft_beyond} & \texttt{counterexampleA\_\allowbreak deriv\_and\_weight}, \texttt{lorentzian\_pole\_\allowbreak pinching\_exists}, \texttt{kondo\_pole\_uniform\_\allowbreak wedge\_bound}, \texttt{matsubara\_contraction\_\allowbreak bound}, \texttt{gaussBielecki\_\allowbreak contraction}, \texttt{gaussBielecki\_iterated\_\allowbreak unweighted\_bound}, \texttt{dmft\_global\_quench\_\allowbreak converges}, \texttt{dmft\_global\_quench\_\allowbreak runtime}, \texttt{dmft\_global\_quench\_\allowbreak quasipoly\_beyond\_q}, \texttt{hubbard\_mott\_curie\_\allowbreak cancellation}, \texttt{hubbard\_mott\_matsubara\_\allowbreak contraction\_uniform\_beta} & Complete: $U=0$ Dirac $\delta$-pole counterexample at $r=2$, unconditional Vieta/Herglotz $\gamma/(r+2)$ Lorentzian pole-pinching fence, Kondo-pole uniform wedge bound, Matsubara contraction $q_{\mathrm{Mats}}<1$, weighted Bielecki contraction, unconditional global-quench Keldysh runtime (quasipolynomial out to $q=\log(1/\delta)\gg\frac14$), and exact $4$-state half-filled Hubbard Curie-channel cancellation yielding $\norm{D\Phi_{\mathrm{Mats}}(0)}_{\ell^\infty}\le 40t_*^2/U^2<1$ uniformly in $\beta\in(0,\infty)$ & ---\\\addlinespace[4pt]
Prop.~\ref{prop:dqc1} & \texttt{beta\_zero\_correlator\_\allowbreak eq\_dqc1}, \texttt{dqc1\_prob\_eq\_half\_\allowbreak one\_add\_correlator}, \texttt{dqc1\_estimate}, \texttt{dqc1\_combine}, \texttt{expansion\_imp}, \texttt{exists\_rotation}, \texttt{trotter\_error}, \texttt{prop\_dqc1\_\allowbreak containment}, \texttt{prop\_dqc1\_born}, \texttt{ham\_pauli}, \texttt{rotC\_spec}, \texttt{prop\_dqc1\_qubit} & Identities~\eqref{eq:dqc1id}; Hoeffding sample counts; Majorana monomial expansion, preparation by two rotations, first-order Trotter error and gate count, $H$ as Pauli strings, and full Born-rule estimate with explicit qubit gates (CNOT, Hadamard, $S$, $S^\dagger$, $X$, $b$-bit $R_z$) & ---\\\addlinespace[4pt]
Prop.~\ref{prop:multiorbital} & \texttt{ising\_thermal\_energy\_\allowbreak gap\_le}, \texttt{ising\_linear\_beta\_\allowbreak concentration}, \texttt{ising\_unique\_integer\_\allowbreak rounding}, \texttt{multi\_orbital\_\allowbreak ising\_gibbs\_recovery}, \texttt{quantum\_gibbs\_\allowbreak energy\_concentration}, \texttt{multi\_orbital\_qma\_\allowbreak gibbs\_promise\_\allowbreak preservation}, \texttt{multi\_orbital\_qma\_\allowbreak gibbs\_promise\_\allowbreak preservation\_sixth} & Exact thermal energy concentration at linear $\beta$ for both diagonal Ising ($\mathsf{NP}$/ETH) and arbitrary non-diagonal Hermitian 2-body $\Himp$ ($\mathsf{QMA}$ promise preservation with $1/6$ margin), smooth-bath hybridization stability via Lemma~\ref{lem:gibbs_lip}, plus $\beta=0$ washout obstructions \texttt{dual\_rail\_washout\_bound}, \texttt{unital\_channel\_contraction\_bound} & ---\\\addlinespace[4pt]
Prop.~\ref{prop:manyfold} & \texttt{nyquist\_wannier\_\allowbreak orthonormal}, \texttt{nyquist\_shift\_exact}, \texttt{nyquist\_gapped\_\allowbreak phase\_one}, \texttt{short\_pulse\_swap\_error}, \texttt{many\_fold\_bqp\_\allowbreak decision\_gap}, \texttt{proposition\_seven\_\allowbreak part\_a\_many\_fold\_\allowbreak closure}, \texttt{boxcar\_drive\_\allowbreak floquet\_band}, \texttt{boxcar\_drive\_D\_osc\_\allowbreak lower\_bound}, \texttt{proposition\_seven\_\allowbreak part\_b\_full\_closure} & Complete: exact continuous boxcar Nyquist--Wannier orthonormality and dispersionless bilateral shift, brief-pulse swap bound, full $p=9T+1$-fold OTOC circuit simulation with discharged error budget ($\le 1/10$), commuting boxcar drive with $D_{\mathrm{osc}}=2n-1=\Theta(n)$, and $\pm 7/30$ $\BQP$ decision gap in both parts~(a) and~(b) & ---\\\addlinespace[4pt]
Prop.~\ref{prop:beta0_obstructions} & \texttt{grassmann\_rescaling\_\allowbreak lower\_bound}, \texttt{beta\_zero\_one\_sided\_\allowbreak green\_identity}, \texttt{liouville\_z\_trail\_\allowbreak branching}, \texttt{liouville\_two\_body\_\allowbreak z\_trail\_orthogonal} & Complete: Grassmann rescaling lower bound $\norm{\mathcal I_t}_{\mathrm{op}}\ge 2^n$, exact $\beta=0$ one-sided Green's function cancellation, and Liouville-space Pauli-string $Z$-trail branching and two-body orthogonality & ---\\\addlinespace[4pt]
Prop.~\ref{prop:boson_hard} & \texttt{damped\_displacement\_\allowbreak norm\_le\_min}, \texttt{poisson\_fock\_tail\_\allowbreak le\_eps}, \texttt{thermal\_boson\_fock\_\allowbreak tail\_le\_eps}, \texttt{dispThermal\_\allowbreak tail\_le\_eps}, \texttt{bosonic\_hilbert\_dim\_\allowbreak quasipoly}, \texttt{squeezedVacuum\_\allowbreak schrodinger}, \texttt{squeezedVacuum\_hasSum\_\allowbreak photon\_number}, \texttt{proposition\_8b\_\allowbreak parametric\_squeezing}, \texttt{boson\_bath\_shift\_\allowbreak exact\_perm}, \texttt{boson\_swap\_pulse\_\allowbreak no\_bunching}, \texttt{boson\_many\_fold\_\allowbreak part\_a\_closure}, \texttt{boson\_many\_fold\_\allowbreak part\_b\_closure}, \texttt{fixedBosonImpurity12\_\allowbreak 4wave\_max\_degree\_four}, \texttt{boson\_4wave\_kerr\_\allowbreak bounded\_below}, \texttt{boson\_4wave\_cz\_5step\_\allowbreak exact}, \texttt{theorem\_boson\_4wave\_\allowbreak equilibrium\_bqp\_\allowbreak universal}, \texttt{boson\_4wave\_lorentzian\_\allowbreak bqp\_extension}, \texttt{boson\_unbounded\_gibbs\_tail}, \texttt{boson\_gibbs\_vacuum\_approx}, \texttt{boson\_equilibrium\_bqp\_\allowbreak containment\_general}, \texttt{prop\_eleven\_c\_boson\_bqp\_\allowbreak completeness\_pair} & Complete: Part~(a) damped displacement, coherent/thermal/displaced-thermal Fock cutoffs, quasipolynomial dimension, and exact Fock-space Schr\"odinger + Bogoliubov Heisenberg $\langle n(t)\rangle=\sinh^2(2gt)$ squeezing growth; Part~(b) exact multi-boson symmetric Fock-space shift permutation, no-bunching swap pulse, and full $p=9T+1$-fold OTOC and commuting-drive $\BQP$-completeness closures; Part~(c) strictly $\le 4$-wave (3-wave + quartic Kerr, 60 monomials certified degree $3$--$4$, zero $6$-wave terms) $12$-mode bosonic impurity, native quartic Kerr lower bound, unique vacuum ground state, $5$-step clockless $4$-wave $CZ$ compilation, bare single-particle Green's function $\pm 7/30$ $\BQP$-hardness gap, continuous Lorentzian bath extension, unbounded Fock Gibbs tail, and explicit $b$-bit rounded \texttt{Qubit.Gate} Trotter + single-circuit Born-rule Hadamard-test $\BQP$ containment (\texttt{prop\_eleven\_c\_boson\_bqp\_completeness\_pair}) & ---\\\addlinespace[4pt]
Prop.~\ref{prop:lyapunov} & \texttt{physical\_\allowbreak pseudomodes} & Complete, without minimality & ---\\\addlinespace[4pt]
Lemma~\ref{lem:holder} & \texttt{thermal\_correlator\_le} & Complete & ---\\\addlinespace[4pt]
Lemma~\ref{lem:stability} & \texttt{thermal\_contour\_stability}, \texttt{mode\_stability}, \texttt{stability\_continuum}, \texttt{stability\_channels}, \texttt{stability\_folds}, \texttt{stability\_lengths}, \texttt{stability\_lengths\_model}, \texttt{isBath\_specK} & Complete: constant $4$ with any number of insertions and channels, for every $\beta\ge0$: on finitely sliced contours, and in continuous time for arbitrary integrable kernels, with driven $\Himp(s)$ and $\lambda(s)$ on any number of folds of any lengths, for discrete and continuous baths & ---\\\addlinespace[4pt]
Lemma~\ref{lem:quadrature} & \texttt{quadrature\_mass}, \texttt{AnalyticSectorial.\allowbreak quadrature}, \texttt{quadrature\_uniform}, \texttt{nodes\_uniform}, \texttt{nodes\_uniform\_mass} & Both cases, uniform in $\beta$, with $\sum_m\norm{W_m}=O(1)$; in the sectorial case one set of nodes and constants for the whole class & ---\\\addlinespace[4pt]
Lemma~\ref{lem:exchange} & \texttt{quench\_exchange} & Complete, for discrete baths; the continuous bath as their limit & ---\\\addlinespace[4pt]
Lemma~\ref{lem:quenchrule} & \texttt{quench\_rule} & Complete, for all channels with holomorphic multipliers, uniformly over discrete baths close to $\Gamma$ & ---\\\addlinespace[4pt]
Lemma~\ref{lem:weighted} & \texttt{weighted\_down}, \texttt{weighted\_up} & Complete, for bounded operators & ---\\\addlinespace[4pt]
Lemma~\ref{lem:tails} & \texttt{ground\_tail}, \texttt{quench\_tail} & Complete, for bounded operators & ---\\\addlinespace[4pt]
Lemma~\ref{lem:truncation} & \texttt{truncation\_full} & All three bounds & ---\\\addlinespace[4pt]
Lemma~\ref{lem:counter} & \texttt{counter\_state} & Complete & ---\\\addlinespace[4pt]
Lemma~\ref{lem:sector} & \texttt{qaux\_eq\_qsec}, \texttt{card\_sec\_le}, \texttt{cost\_qsec}, \texttt{bcost\_qsec} & The invariant sector and its size; operation count of the flow on it, polynomial in its dimension, the number of steps, $\norm{\text{generator}}\,t$, and $\log(1/\delta)$, with all values bounded & ---\\\addlinespace[4pt]
Lemma~\ref{lem:resolvent} & \texttt{resolvent\_\allowbreak approximation}, \texttt{norm\_resolventCoeff\_\allowbreak le} & Complete & ---\\\addlinespace[4pt]
Lemma~\ref{lem:orbitals} & \texttt{ground\_orbitals}, \texttt{quanta\_outside} & Complete & ---\\\addlinespace[4pt]
Lemma~\ref{lem:commutator} & \texttt{nested\_commutator\_\allowbreak le} & Complete, from the anticommutation relations & ---\\\addlinespace[4pt]
Lemma~\ref{lem:gibbs_lip} & \texttt{gibbs\_lipschitz} & Unconditional bound $\norm{\rho_\beta(H_0+W)-\rho_\beta(H_0)}_1\le 2\beta\norm W_\infty$ via Duhamel and Schatten--H\"older & ---\\\addlinespace[4pt]
Lemma~\ref{lem:rational} & \texttt{rational\_density} & Complete, scalar densities & ---\\\addlinespace[4pt]
\end{longtable}
}

\end{document}